\documentclass[12pt]{article}

\usepackage{newtxtext,newtxmath}

\usepackage{graphicx}

\usepackage[letterpaper,margin=1in]{geometry}

\renewenvironment{abstract}
	{\quotation}
	{\endquotation}

\date{}

\makeatletter
\renewcommand{\fnum@figure}{\textbf{Figure \thefigure}}
\renewcommand{\fnum@table}{\textbf{Table \thetable}}
\makeatother

\usepackage{scicite}

\usepackage{url}

\usepackage[svgnames]{xcolor}
\usepackage{orcidlink}
\usepackage{booktabs}
\usepackage{adjustbox}

\def\scititle{
	Understanding spectral behaviors of blazars at optical window in a unified manner
}
\title{\bfseries \boldmath \scititle}

\author{
	Yunguo~Jiang$^{1,2\ast\orcidlink{0000-0003-2679-0445}}$,
	Chenli~Ma$^{2}$,
	Xu~Chen$^{1,2\ast}$\and
	\small$^{1}$Shandong Key Laboratory of Space Environment and Exploration Technology, Institute of Space Sciences,
    \and\small Shandong University, Weihai, 264209, China.
	\and\small$^{2}$School of Space Science and Technology, Shandong University, Weihai, 264209, China.\and
	\small$^\ast$Email: jiangyg@sdu.edu.cn, chenxu@sdu.edu.cn 
}

\begin{document} 

\maketitle

\begin{abstract} \bfseries \boldmath
\noindent In the center of active galactic nuclei (AGNs), supermassive black holes accrete materials, and a small fraction of them power relativistic jets \cite{1995PASP..107..803U}.  When the jet is oriented towards the earth, AGNs are named as blazars which have high variable emission across all electromagnetic bands. At the optical observing window, spectral behaviors of blazars are rich and diverse \cite{2011PASJ...63..639I,2022ApJS..259...49Z}. After decades of study, these variation mechanism for the blazar population is still not quantitatively reproduced. In this work, we  present a unified theoretical frame that quantitatively reproduce the observed long-term spectral behaviors for a sample with 21 well known blazars. We identify an optical variation sequence in blazars, where the spectral behavior transitions from redder-when-brighter (RWB) to bluer-when-brighter (BWB) as the source changes from the low-synchrotron-peaked (LSP) to the high-synchrotron-peaked (HSP) targets. 
On long-term timescales, optical variability could be universally explained by the intrinsic mechanism (shift of peak frequency, mostly common in the shock in jet model). While, the extrinsic mechanism (Doppler boosting, mainly considered in the twisted jet model) plays a role  for blazars except HSP targets.  Our work paves the way to reveal the diverse spectral variations across the blazar population.

One-Sentence Summary: This work provides an analytical frame to synthesize the spectrum with multiple components, and reveals the variation mechanism of the optical spectral behaviors of blazars. 
\end{abstract}

\subsection*{Introduction}
\noindent
Individual blazars show diverse optical spectral behaviors (how the spectral index varies with the brightness), including the redder-when-brighter (RWB), bluer-when-brighter (BWB), and complex (combining RWB and BWB, achromatic, or other abnormals) trends\cite{2011PASJ...63..639I,2022ApJS..259...49Z}. At the optical observing window, substructures of AGNs, including the relativistic jet, accretion disk, broad line region, and host galaxy,  could contribute to the observed flux \cite{2017FrASS...4...35P}. So, to quantitatively understand these spectral behaviors, a fundamental theoretical question is how to synthesize two fundamental components with specified spectra. Since the optical observing window is narrow compared to the whole broadband energy range, the power-law function ($F_\nu \propto\nu^\alpha$) is a proper proxy. Based on this proxy, the synthesized spectral index can be derived (Equation \ref{eq:1} in Materials and Method) and continuously interpolates between two given spectral indices of the corresponding components by tuning the flux ratio. This formula also provides a theoretical framework to study spectral behaviors in other narrow observing windows. 

We now address the fundamental questions of what the two components are and how they vary.  Given that the jet emission characterizes the broadband spectral energy distribution (SED) and variability of blazars, we identify one fundamental component as the synchrotron emission from the jet. This emission has a log-parabolic spectra\cite{2010ApJ...716...30A,2014ApJ...788..179C}, which arises naturally  from the statistical particle acceleration mechanism\cite{2004A&A...413..489M}. The advantage of using the log-parabola spectrum is that, by tuning the Doppler factor ($\delta$) and the peak frequency ($\nu'_p$) in the comoving frame, it enables us to investigate the geometrical\cite{2004A&A...419..913O,2017Natur.552..374R} and intrinsic variation mechanism\cite{1985ApJ...298..114M,2010ApJ...711..445B,2014ApJ...780...87M}, respectively (see Methods). 
While transient events of external origin (e.g., tidal disruption events in AGNs) may also induce exceptional variations, they are beyond the scope of this work. The other component represents a less variable background emission, which can be inferred from the line features in the spectroscopic data (see Methods). 
Broad lines typically indicate the existence of accretion disk, whose spectrum constitutes the big blue bump (BBB) in the SED of normal AGNs. The absorption lines, evident in some targets, characterize the host galaxy (HG) \cite{2017Galax...5....1A}.  We therefore attribute the BBB and HG components as the 'blue background' (BB) and 'red background' (RB), respectively.   

\subsection*{Result and Discussion}

\begin{figure}
\centering
\includegraphics[width=\linewidth]{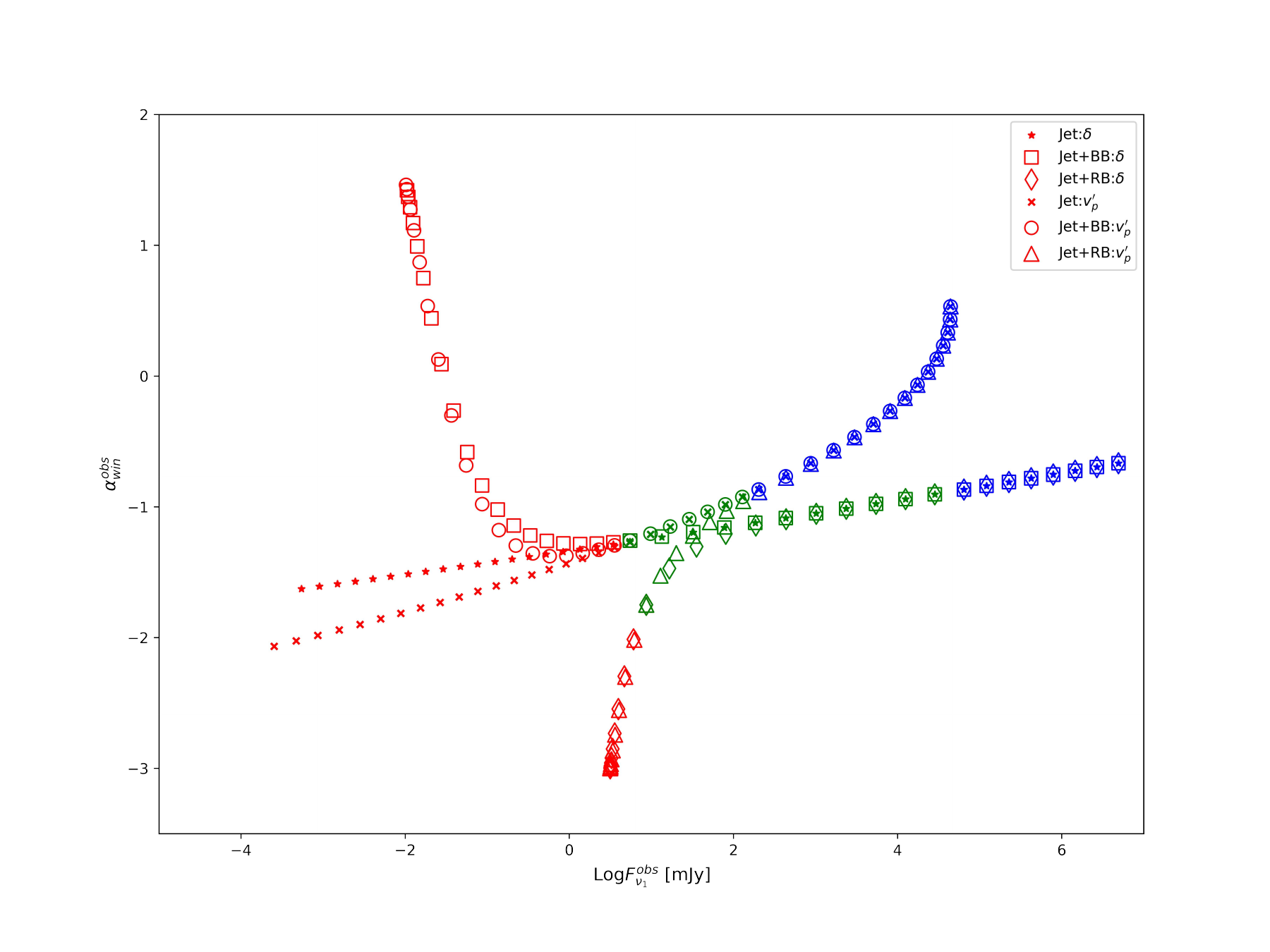}
\caption{{\bf Theoretical prediction for spectral behaviors in six cases}. The star, square, and diamond signs mark the cases of jet, jet plus BB, and jet plus RB with variable $\delta$, respectively. The cross, circle, and triangle signs mark the cases of jet, jet plus BB, and jet plus RB with variable $\nu_p^\prime$, respectively. The red, green, and blue colors represent the LSP, ISP and HSP regime, respectively.  For the optical observing window, we set $\log \nu_1 {\rm [Hz]}=14.67$, $\nu_2/\nu_1 = 1.26$ (roughly frequency ratio of $V/R$). In this plot, the BB component is described by $F_{\nu_1}^{BB}=0.01$ mJy and $\alpha_0=1.5$, while the RB component is described by ${F}_{\nu_1}^{RB}={10}^{0.5}$ mJy and $\alpha_0=-3$. Parameters of the jet component are set as $F_{\nu^\prime,12}^\prime=0.01$ mJy, $m = 3$, $n = 0.5$, and $b = 0.2$. For the modulation of $\delta$ ($\log \delta$ varying from 0.1 to 2.5), we set  $\log{\nu_p^\prime}$[Hz]$=13$. While for the modulation of $\nu_p^\prime$ ($\log{\nu_p^\prime}$ varying from 11 to 17.5), we set $\delta$ = 10.}
\label{fig:Model}
\end{figure}

 \noindent In Fig. \ref{fig:Model}, we numerically demonstrate the spectral behaviors for six cases obtained by cross-matching three background conditions (BB, RB, and no background) with two types of variables ($\delta$ and $\nu_p^\prime$). The observed peak frequency $\nu_p={\delta \nu}_p^\prime$ and the background component  completely characterize the spectral behaviors. This plot indicates that blazars without the background (BL Lac objects) show the BWB trend in both modulation types, and the variation in $\delta$ leads to a flatter slope than variation in $\nu_p^\prime$ (see Method).  Low-synchrotron-peaked (LSP; $\log\nu_p[\mathrm{Hz}] < 14$) blazars with a BB component—which are predominantly flat-spectrum radio quasars (FSRQs)—initially show an RWB trend due to the BB. The trend transition appears when the jet-to-background flux ratio exceeds rooughly tenfold. As the jet emission becomes dominant, blazars of the intermediate-synchrotron-peaked (ISP; $14 < \log\nu_p[\mathrm{Hz}] < 15$) or even high-synchrotron-peaked (HSP; $15 < \log\nu_p[\mathrm{Hz}]$) display a BWB trend \cite{2015ApJ...810...14A}.
 In the following, we will show that the variation behaviors indicated in Fig. \ref{fig:Model}
 could faithfully represent the observed spectral variation behavior for well-known blazars. Our analysis provides a unified theoretical framework to explain the diversity of spectral behaviors across the blazar population. 

We make use of spectroscopic data from the public archive of the Steward Observatory \cite{2009arXiv0912.3621S} to exhibit the observed optical spectral behaviors for 23 targets. The spectral indices and fluxes are retrieved with consideration to escape the contamination of lines features, and represent the continuum (see Data reduction).  The target 3C 273, the first identified cosmic quasar, has a bright accretion disk dominating the jet \cite{2020ApJ...897...18L}.  It’s optical brightness varies modestly, and is a typical AGN with high accretion activity.  At low state, the spectral behaviors of OJ 248 and PKS 1510-089 are similar to 3C 273, with variable line features indicating strong accretion activity, and turns to RWB trend when flux rises.  In principle, a disentangle of disk and jet component (based on the analytical two-component model) can help to perform the reverberation mapping (RM) to blazars \cite{2026ApJ...997..258D}.  PKS 1222+216 and B2 1633+382 show the monotonic RWB trend, and have no significant disk activity from the plot. Then, 3C 454.3 show the evident disk activity at low flux, and the trend transition from the RWB to the BWB.  CTA 102 is the most variable target in our sample, whose flux varies in three order of magnitudes.  The trend transition is most evident, and the free parameters of log-parabola spectra are well-constrained \cite{2025ApJ...990...82M} (see Table \ref{Tab:1}). However, even with CTA 102, we could not distinguish two variation mechanism via the spectral behavior. The time resolved SED fitting reveals that both geometric and intrinsic variables may contribute to the variability \cite{2022MNRAS.517.2757S}.  The aforementioned six FSRQ targets all have the line features in the spectra, and their RWB trend can be naturally explained by tuning the flux ratio of jet over disk, but insensitive to the variation modulation. 

Now, we discuss targets (including both LSP and ISP targets) whose spectral behavior show the evident variation trend transition from RWB to BWB. The plot of Ton 599 shows the smoothly trend transition in morphology, and its data is less scattered. At first glance, AO 0235+164 and S5 0716+714 exhibit the achromatic behavior with relative scattering data. However, the lower bound of the data with evident curved edge indicates the existence of the trend transition.  AO 0235+164, traditionally classified as the BL Lac, show the evident broad MgII line at certain epochs, revealing its FSRQ characteristic \cite{2020ApJ...902...41W}. Using the spectroscopic data, Feng et al. revealed that the shift of $\nu_p$ can explain the BWB chromatism of S5 0716+714, which is consistent with our fitting\cite{2020ApJ...902...42F}. 3C 279 and PMNJ 2345-1555 shows the RWB at the extremely low flux state, and changes to the BWB at high flux state.  These targets may represent blazars in the transitional stage, which evolves from the FSRQ to BL Lac objects\cite{2011MNRAS.414.2674G,2025A&A...700A.260O}. 

\begin{figure}[htbp]
\centering
\includegraphics[width=0.32\textwidth]{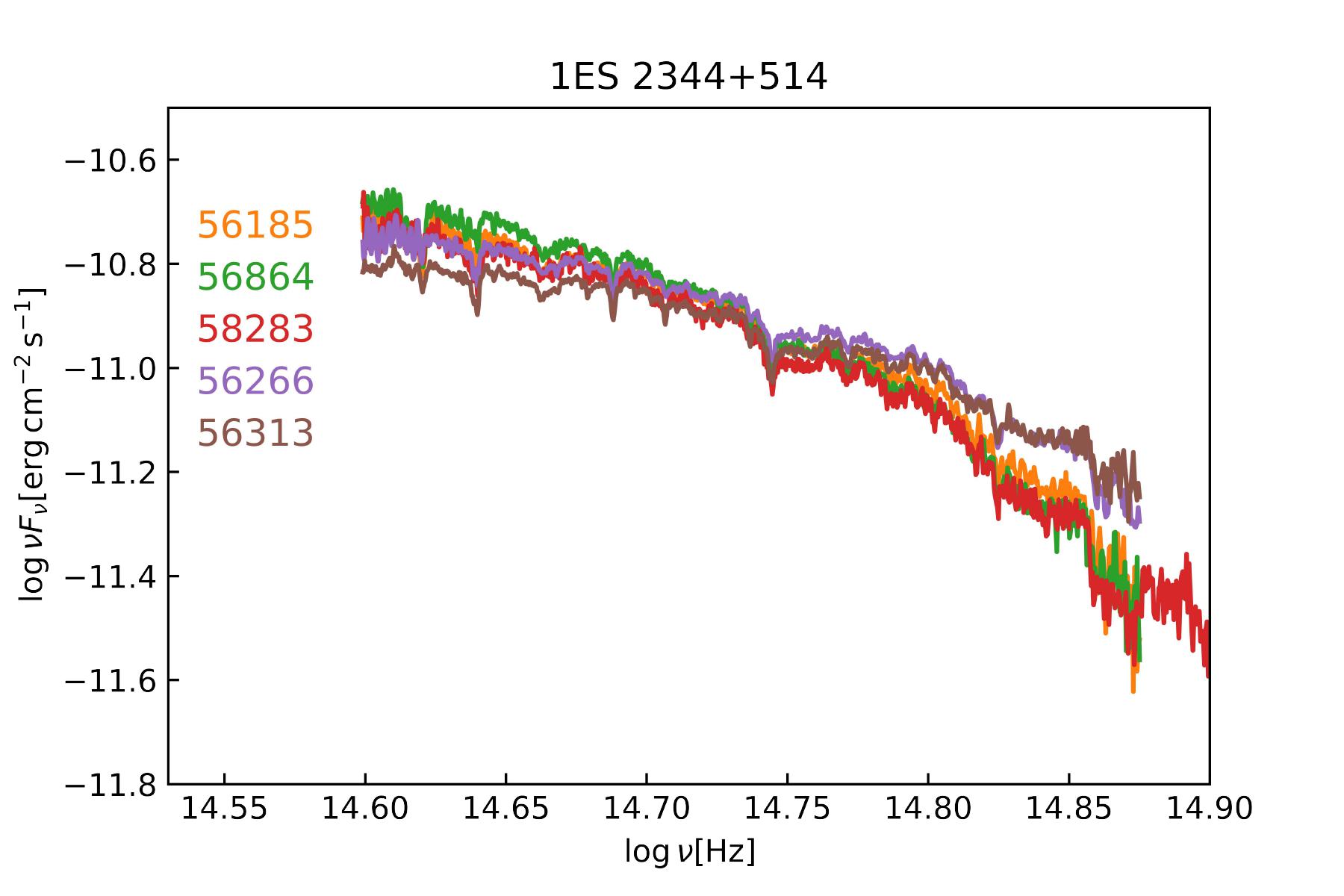}
\includegraphics[width=0.32\textwidth]{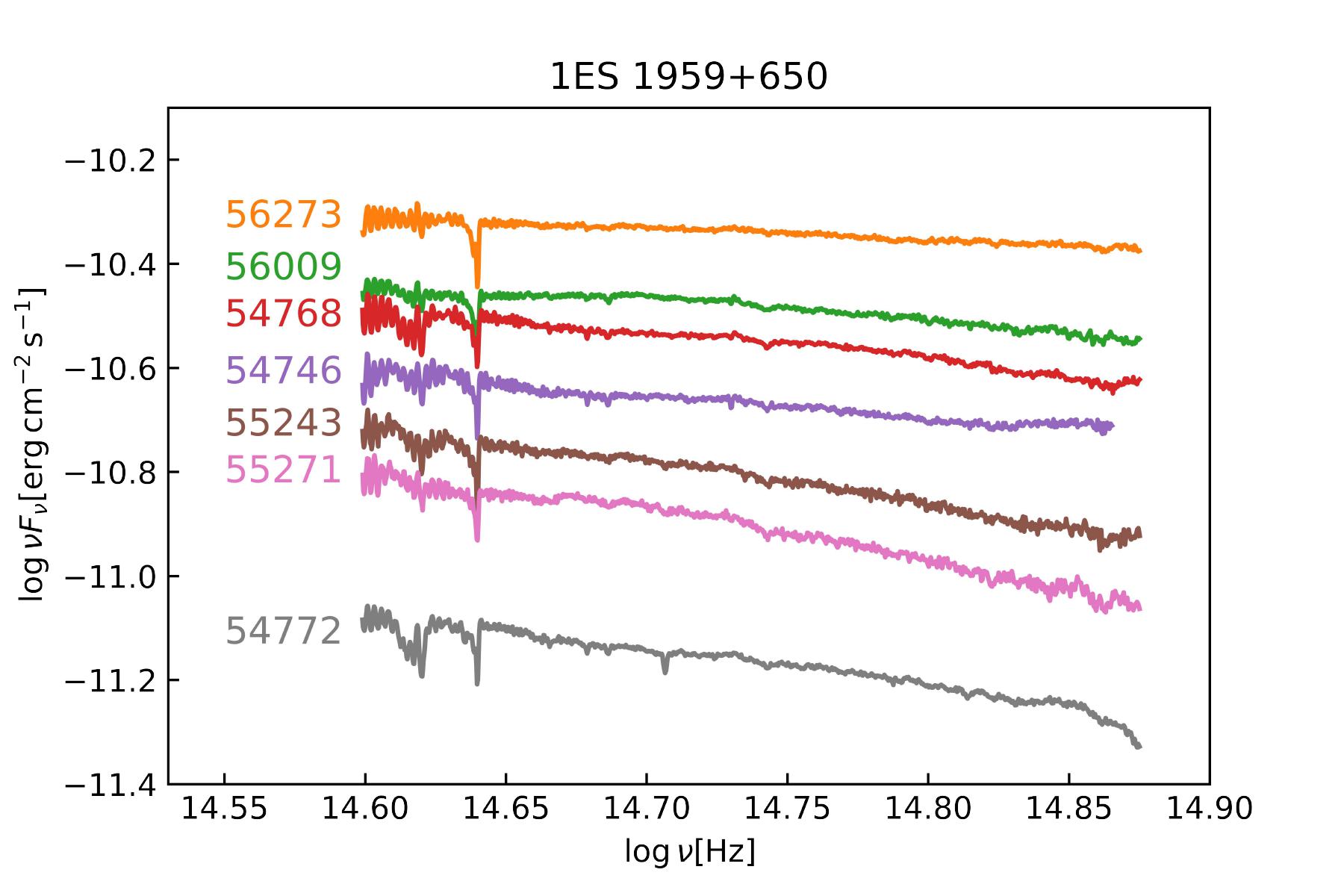}
\includegraphics[width=0.32\textwidth]{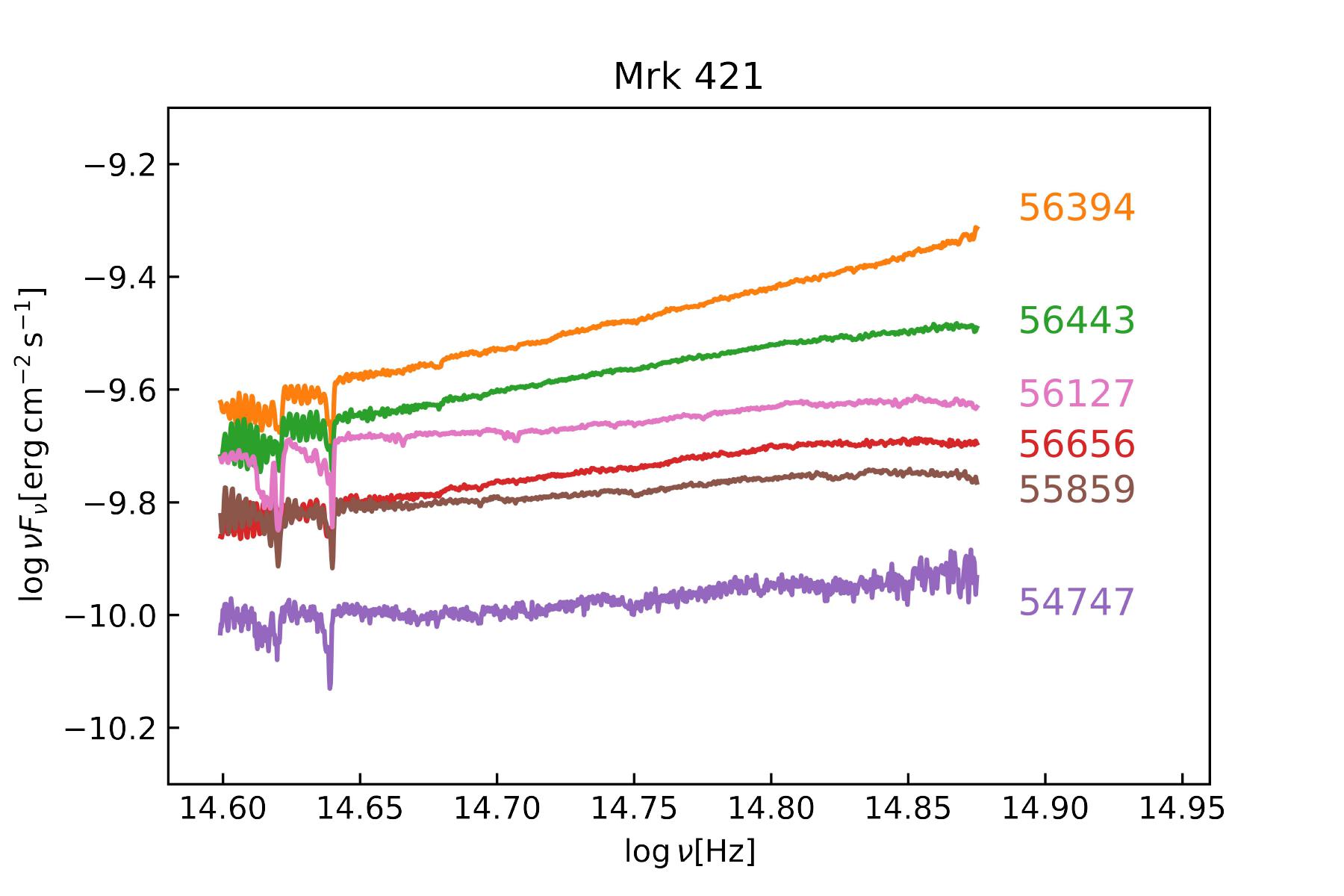}
\caption{Plots of time resolved spectra. The color of MJD days agrees with that of lines of the spectra. }
\label{fig:timeresolve}
\end{figure}

We also find that four targets, including PKS 0736+017, OJ 287, 3C 66A, and PKS 2155-304, show the dominant BWB trend plus erratic behaviors, which can not be explained by the variation of single jet component.
PKS 0736+017 is an FSRQ whose broad lines vary significantly \cite{2022MNRAS.516.2671P}. Its chromatism could be naturally understood if the disk component varies, leading to the variation trend including both RWB and BWB. The episodic activity of accretion could be identified by the varied blue bumps in time-resolved spectra data (see Fig. \ref{fig:timeresolve}), which helps to perform the RM for this target \cite{2026ApJ...997..258D}.
OJ 287 is a BL Lac object widely believed to be a supermassive black hole binary (SMBHB) system \cite{1988ApJ...325..628S}. Its spectral behavior shows a likely trend transition, and the scattered points may be possibly due to the activity of the secondary blackhole \cite{2024ApJ...968L..17V}. 
The chromatism of  3C 66A indicates the BWB trend on the whole, and the scattered data deviated from our model prediction requires more variation modes.  The long-term photometric monitoring data also show two baseline flux, corresponding to the two distinct clusters in our plot \cite{2021MNRAS.507.3653M}. The emergent absorption lines in the spectrum also indicates that the abnormal activities are probably caused by the bended jet with multiple-zone emissions.
PKS 2155-304 is an HSP targets, whose chromatism also shows the triangle morphology with BWB as the major behavior. From the time resolved spectroscopic data, we also notice that there is a variable blue bump in many epochs, which was thought to be a varied thermal component \cite{2019MNRAS.482.4798L}.

The W Com and the proto BL Lacertae objects show clearly the BWB trend, and the modulation of $\nu_p$ performs better than that of $\delta$ in explaining the slopes. The spectral behavior of short-term flares for W Com exhibited that the slopes evolve with flux, revealing the energy-dependent acceleration process of radiative particles \cite{2024ApJ...966...65W}.  The multiple wavelength SED plots show that proto BL Lacertae changes from ISP to HSP in many epochs via the shift of $\nu_p$ \cite{2025MNRAS.536.1251W} . 
For the HSP targets, Mrk 421 and 1ES 1959+650 show the evident BWB trend which could also be modeled by the modulation of $\nu_p$. The tilted tail of the spectral pattern for Mrk 421 could also be predicted by the log-parabolic model.  The flux of Mrk 501 and 1ES 2344+514 vary insignificantly, and show the BWB trend with large slopes, which is due to the giant red bump contributed from the host galaxy, as identified from the absorption lines \cite{2017Galax...5....1A}.  

\begin{figure} 
\centering
\includegraphics[width=0.8\textwidth]{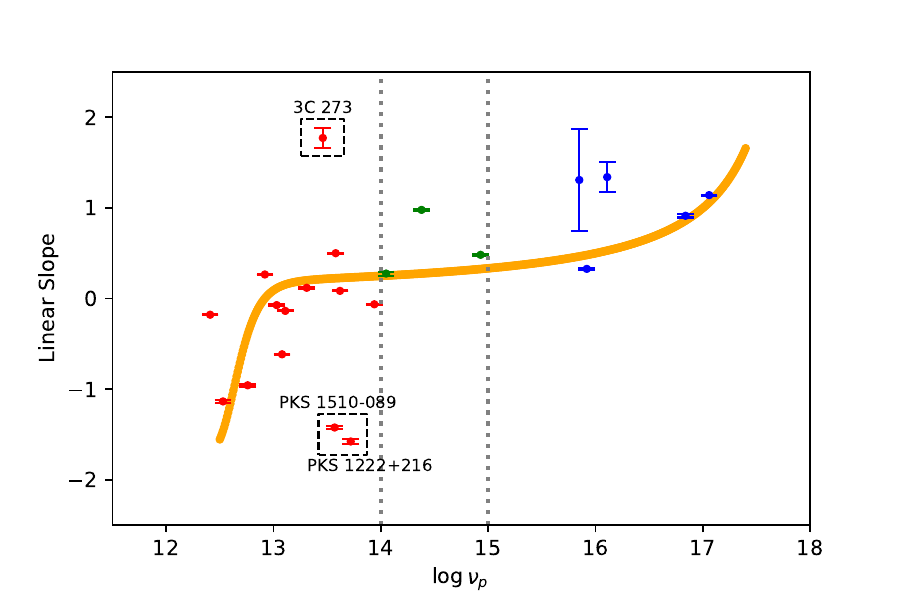}
\caption{{\bf The linear slopes versus $\log \nu_p$}. The data are adopted from Table \ref{Tab:1}. The orange solid line denotes the prediction of Equation \ref{eq:slope} with $b=0.6$, $\nu=10^{14.67}$ Hz, $\nu_2/\nu_1=1.26$, $\log F_{\nu',12}^{Syn}=-1$, $\log F_{\nu_1}^{Disk}=-3$  and $\alpha_0=1$.} \label{fig:vpslope}
\end{figure}

Finally, we plot slopes of linear fitting  versus  $\log \nu_p$ for the sample in Fig. \ref{fig:vpslope}. Roughly, the linear slopes increases as the target changing from LSP to HSP. Such correlation could also be quantitatively modeled by shift of $\nu_p$ with proper given parameters.  
The outliers include 3C 273, PKS 1510-089 and PKS 1222+216. 3C 273 has no ignorable jet emission, while  PKS 1510-089 and PKS 1222+216 have strong disk activity as seen from the time-resolved spectra in Fig. \ref{fig:timeresolve}. Thus, the spectral behavior of blazars strongly depends on the peak frequency of synchrotron emission  and the activity of accretion. 

In summary, the spectral behaviors of our limited sample smoothly evolve from RWB to BWB as the target changing from FSRQ to BL Lac, or roughly from LSP to HSP. This could be defined as the ‘optical variation sequence’ for the total population of blazars.  Combining with the blazar sequence, i.e., the luminosity of the synchrotron component decreases as $\nu_p$ increasing, the accretion rate and the intrinsic energy transfer in jet control the luminosity and the spectral variations. At long-term (decade of years) timescale, as in this study, the variation of jet component at optical window could  be universally explained by the shift of synchrotron peak frequency, which normally are attributed to particle accelerations in the shock in jet model. The Doppler boosting could also be the variation mode for LSP and ISP targets, but is not favored for the variability of HSP targets. It is also quite possible that both shock and Doppler boosting work together to cause the variations of LSP and ISP blazars.  The ISP targets show some erratic spectral behaviors, which could be the indicator of  disk activity, or other unknown transit events. This work provides a universal frame to understand the diverse spectral variation phenomena of blazars.

\subsection*{Materials and Methods}
\subsubsection*{\bf Theoretical frame}

\noindent Principally, the observed specific flux contains radiation from both the jet and the background component, i.e., $F_\nu^{obs}=F_\nu^J+F_\nu^B$. We assume that the background component (including one or several ingredients) has a relative invariant single power-law spectrum, which reads $F_\nu^B=F_{\nu_0}^B\left({\nu}/{\nu_0}\right)^{\alpha_0}$, where $\alpha_0$  is a constant and  $\nu_0$ is the frequency for reference. 

Now we consider a narrow observing window in the range $\nu_1 < \nu < \nu_2$. At this window, the specific flux $F_\nu^J$ is also of power law, i.e., $F_\nu^J\propto\nu^{\alpha_\nu^J}$. The synthesized spectral index of $F_\nu^{obs}$ spectrum can be derived as
\begin{equation} \label{eq:1}
\alpha_{win}^{obs}=\frac{d\log{\left({F_{\nu_2}^{obs}}/{F_{\nu_1}^{obs}}\right)}}{d\log{\left({\nu_2}/{\nu_1}\right)}}\approx\alpha_0+\left(\alpha_{\nu_1}^J-\alpha_0\right)\frac{\left({\nu_2}/{\nu_1}\right)^{\alpha_{\nu_1}^J-\alpha_0}\left({F_{\nu_1}^J}/{F_{\nu_1}^B}\right)}{{1+\left({\nu_2}/{\nu_1}\right)}^{\alpha_{\nu_1}^J-\alpha_0}\left({F_{\nu_1}^J}/{F_{\nu_1}^B}\right)}.
\end{equation}
In the derivation, we take a reasonable approximation $F_{\nu_2}^J / F_{\nu_1}^J \approx (\nu_2/\nu_1)^{\alpha_{\nu_1}^J}$, since $\alpha_\nu^J$ is nearly constant when $\nu_1$ is close to $\nu_2$. This is especially suitable for the optical observing window, and can be applied to other narrow windows. Equation \ref{eq:1} reveals that $\alpha_{win}^{obs}$ varies from $\alpha_0$ to $\alpha_{\nu_1}^J$, when $F_\nu^J $ gradually increases from negligible to dominating over $F_\nu^B$. Based on Equation \ref{eq:1}, the synthesized spectral index for three components can also be given by iteration. 

We take the convention that variables in the comoving frame are marked with prime. By Doppler boosting, the specific flux of jet at an observing frequency $\nu$ is given as $F_\nu^J=\delta^m F_{\nu^\prime}^\prime$, where $\delta$ is the Doppler factor \cite{1995PASP..107..803U}. For continuous emission jet, $m$ takes 2. For discrete blobs, $m$ takes 3. Other values of $m$ are  also possible \cite{1995PASP..107..803U,1985ApJ...298..114M}. The log-parabolic spectrum reads 
\begin{equation}  \label{eq:2}
\log{F_\nu^J}=m\log{\delta}+\log{\left(F_{\nu_p^\prime}^\prime\right)}-\log{\left(\frac{\nu}{\nu_p}\right)}-b\left[\log{\left(\frac{\nu}{\nu_p}\right)}\right]^2,
\end{equation}
where $\nu_p=\delta\nu_p^\prime$ is the peak frequency in the observer frame, and $b$ denotes the curvature. The spectral index of $F_\nu^J$ is derived as
\begin{equation} \label{eq:3}
\alpha_\nu^J\equiv\frac{d\log{F_\nu^J}}{d\log{\nu}}=-1-2b\log{\left(\frac{\nu}{\nu_p}\right)}.	
    \end{equation}
So, $\alpha_\nu^J$ linearly depends on the logarithmic distance between the observing frequency $\nu$ and the peak frequency  $\nu_p$ . 
One merit of Equation \ref{eq:2} is that one can study two kinds of popular favored variation mechanism by tuning parameters directly. The first mechanism concerns the bulk motion of emitting zone in jet, namely the ‘geometrical mechanism’ (GM), where the relativistic beaming effect can significantly enhancing the brightness of blazars\cite{2017Natur.552..374R}.  The second mechanism considers the intrinsic dynamical processes of radiative particles, namely the ‘intrinsic mechanism’ (IM), triggered either by shock\cite{1985ApJ...298..114M} or by turbulence in jet\cite{2014ApJ...780...87M}.   
We vary the Doppler factor $\delta$ to faithfully represent the GM, and vary the peak frequency $\nu_p^\prime$ to realize the IM. The variation of $\delta$ may originate from the change of viewing angle between the moving direction of the emitting blob and the light of sight, while the variation of $\nu_p^\prime$ is mainly due to the evolution of radiative particles. The curvature $b$  could also be energy dependent, since the Fokker–Planck equation tells that the spectra of radiative particles depend on the competition among the injection, acceleration, cooling, and escaping processes. 

To do numerically, a non-trivial question is what is the relation between  $F_{\nu_p^\prime}^\prime$ and $\nu_p^\prime$. Generally, we can adopt the empirical relation $F_{\nu_p^\prime}^\prime \propto \nu_p^{\prime n}$, where the index $n$ depends on radiation processes. For the synchrotron radiation, since $\nu_p^\prime \propto \gamma_{p}^2 B^\prime$ and $F_{\nu_p^\prime}^\prime \propto N'_0\gamma_p B^{\prime 2}$, one takes $n=1/2$ with the assumption that $\gamma_p$ is the primary variable \cite{2025ApJ...983..128D}.
 In this way, some other variation mechanisms could also be took account by adapting $n$ with detailed models. We also set the curvature $b$ to be constant in the numerical study.

 Due to the curvature of SED, the observed flux density $F_{\nu_1}^{obs}$ depends on $\delta$ and $\nu_p^\prime$ nonlinearly. The $\alpha_{win}^{obs}$ versus $\log{F_{\nu_1}^{obs}}$ in the modulation of both $\delta$ and $\nu_p^\prime$ are plotted in Fig. \ref{fig:Model}. We found that the spectral behavior indeed depends on the peak frequency and the background components. The following items answer the variation mechanism for various spectral behaviors: 

 \begin{itemize}
\item In cases of the jet dominated or no background (BL Lacs), there are only BWB trends for both variation mechanism (including $\delta$ and $\nu_p^\prime$). The BWB trend modulated by $\delta$ has a slope analytically expressed as $\left[{2}/{b}+\log{\left({\nu_1}/{\nu_p}\right)}\right]^{-1}$ smaller than the slope $\left[{\left(1+n\right)}/{2b}+\log{\left({\nu_1}/{\nu_p}\right)}\right]^{-1} $ in modulation of $\nu_p^\prime$ in the  $\alpha_{win}^{obs}$ versus $\log{F_{\nu_1}^{obs}} $ plane. 
\item The RWB trends happens only for LSP with BB (i.e., FSRQs), almost regardless the varying mechanism. The RWB trend gradually changes to the BWB trend as the peak frequency shifting from the LSP range to the ISP range, and the broken point corresponds to the flux ratio of  ${F_{\nu_1}^J}/{F_{\nu_1}^B}\sim 10$.  
\item Starting with a dominant RB component, there is a BWB trend with large slope for LSP. As the jet component gradually tunes up, the trend coincides with the jet dominated or without background cases. 
 \end{itemize}
	 
Based on these theoretical predictions, we can explain the RWB, BWB, achromatic, and complex spectral behaviors for various subclasses of blazars. For FSRQs,
the presence of BB component induces the RWB trend normally. At some flaring states, the jet component can dominate over the BB, and the BWB trend occurs continuously. This can help to explain some trend transition behavior for FSRQs. For ISP BL Lacs, the variation of $\delta$ will lead a relatively small slope about 0.1 for $b=0.2$ and $\log{({\nu_1}/{\nu_p})} \sim 0$ , which approaches the chromatic behavior. When the ISP BL Lacs varies primarily on $\nu_p^\prime$, the slope is about 0.4, indicating evident BWB trend. For HSP BL Lacs without any backgrounds, the modulation of $\delta$ still leads a weak BWB trend, while the modulation of  $\nu_p^\prime $ leads a evident BWB trend with larger slope. These predictions provide a unified scenario to interpret the spectral behavior and variation mechanism for all blazar targets. 

Based on the analytical Equation \ref{eq:1} to \ref{eq:3}, for the case of $\nu_p$ modulation with the BB component, one can derive how the slopes in the plane of $\alpha_{win}^{obs}$ versus $\log F_{\nu_1}^{obs}$ depends on the peak frequency $\nu_p$ analytically. The formula reads
\begin{equation}   \label{eq:slope}
    Slope=\frac{d\alpha^{obs}_{win}}{d\log{F^{obs}_{\nu_1}}}=\frac{\left(\frac{\nu_2}{\nu_1}\right)^{\alpha_1^{Syn}-\alpha_0}\left(\frac{F_{\nu_1}^{Syn}}{F_{\nu_1}^{Disk}}+1\right)}{\left[\left(\frac{\nu_2}{\nu_1}\right)^{\alpha_1^{Syn}-\alpha_0}\frac{F_{\nu_1}^{Syn}}{F_{\nu_1}^{Disk}}+1\right]}\left[\frac{\alpha_1^{Syn}-\alpha_0}{\left(\frac{\nu_2}{\nu_1}\right)^{\alpha_1^{Syn}-\alpha_0}\frac{F_{\nu_1}^{Syn}}{F_{\nu_1}^{Disk}}+1}+\frac{1}{\frac{m+1}{2b}+\log{\frac{\nu}{\nu_p}}}\right].
\end{equation}
The prediction of this equation explains the correlation between linear slopes and $\log \nu_p$ as in Figure \ref{fig:vpslope}.


\subsubsection*{\bf Data reduction}

\noindent We retrieved the optical spectroscopy data of blazar sources from the public archive of the Steward Observatory \cite{2009arXiv0912.3621S}. The spectra without calibration to the $V$-band magnitudes via differential spectrophotometry are not considered. To study the long-term spectral behaviors, we ignore two targets (3C 345 and H1426+428) with data less than 50 epochs and monitored less than 5 cycles. The target 3C 273 is a quasar with accretion disk emission dominating over the jet as indicated by the reverberation mapping (RM) measurement \cite{2019ApJ...876...49Z}.  Its variation behavior is mainly related to the accretion activity, and is a bench mark target of high variability AGN. Finally, we collect 21 targets including 11 BL Lacs and 10 FSRQs. The Galactic interstellar extinction and reddening of all spectra were corrected by the procedure given in Cardelli et al. (1989)\cite{Cardelli_1989}, and $E(B-V)$ of sources refer to the NASA/IPAC Extragalactic Database.

To manifest the variation behaviors, we reduce the one-dimensional spectra to obtain the pair of the optical spectral index $\alpha_{win}^{obs}$ and the specific flux density $F_{\nu}$. We extract the $F_{\lambda}$ at 5100 \AA\ and translate it to $F_{\nu}$ ($\nu=10^{14.67}$ Hz) to represent the continuum. Most targets have line free window at this wavelength, except 3C 454.3, which shows a wing of broad line. We choose a nearby line free window at 4980 \AA\ to obtain $F_{\nu}$ for this target. To obtain  $\alpha_{win}^{obs}$, we represent the data in the $\log \nu F_{\nu} \sim \log \nu $ plane, and manually select six frequencies from the time integrated spectrum. These six frequencies are in the line (either emission or absorption) free regime, and the fluxes at them are of local minimum. We take the slope of the linear fitting result as $\alpha_{win}^{obs}$  for each spectrum. We also abandon the air absorption window at 6800$\sim$7500 \AA\ for analysis. The spectral behavior for each target are collected and plotted in the plane of  $\alpha_{win}^{obs}$ versus $\log F_{\nu}$  in Fig. \ref{fig:allSV}.  In each plot, we use the linear relation to fit all the data. The slopes of linear fitting are summarized in Table \ref{Tab:1}, and plotted against $\log \nu_p$ in Fig. \ref{fig:vpslope}.

To make clear whether there is a background component and what is it, one has to visualize the line features. Acosta-Pulido et al. (2017) have classified spectral pattern of blazars into three types, which are the FSRQ type with prominent broad lines (BLs), the BL Lacs type with weak or no lines (NLs), and the host galaxy type with prominent absorption lines (the characteristic of stellar population emission, AbL) \cite{2017Galax...5....1A}. 
The broad emission lines originate from the illumination of accretion disk, which contributes a big blue bump (BBB) in the SED. Here we name it as the blue background (BB) component, and use the BLs to mark it. The host galaxy type, mostly of the HSP blazars, has evident absorption lines in the optical spectrum. The historical literatures indeed showed that there is an infrared bump in the broadband SED of these type \cite{2022ApJS..260...47C}. The infrared bump  can be extended to the optical band, and provides a red background (RB) component. Thus, we use the AbL to identify the RB component.  
We plot the time-resolved spectra for each target of the sample in Fig.\ref{fig:timeresolve}. The epochs are selected to show the spectra evolving from the low to the high flux levels. The line features and the inferred background component are summarized in Table \ref{Tab:1}. 

The BLs are evident in 12 targets, including 3C 273 and AO 0235+164. Two HSP targets including Mrk 501 and 1ES 2344+514 have AbLs evidently. We did not find any line features in 7 BL Lac objects. The target 1ES 1959+650 may possiblely have AbLs but not prominent. Based on these line features, we infer the background component for all of the sample.

\subsubsection*{\bf The MCMC procedure}

\begin{figure}[htbp]
\centering
\includegraphics[width=0.32\textwidth]{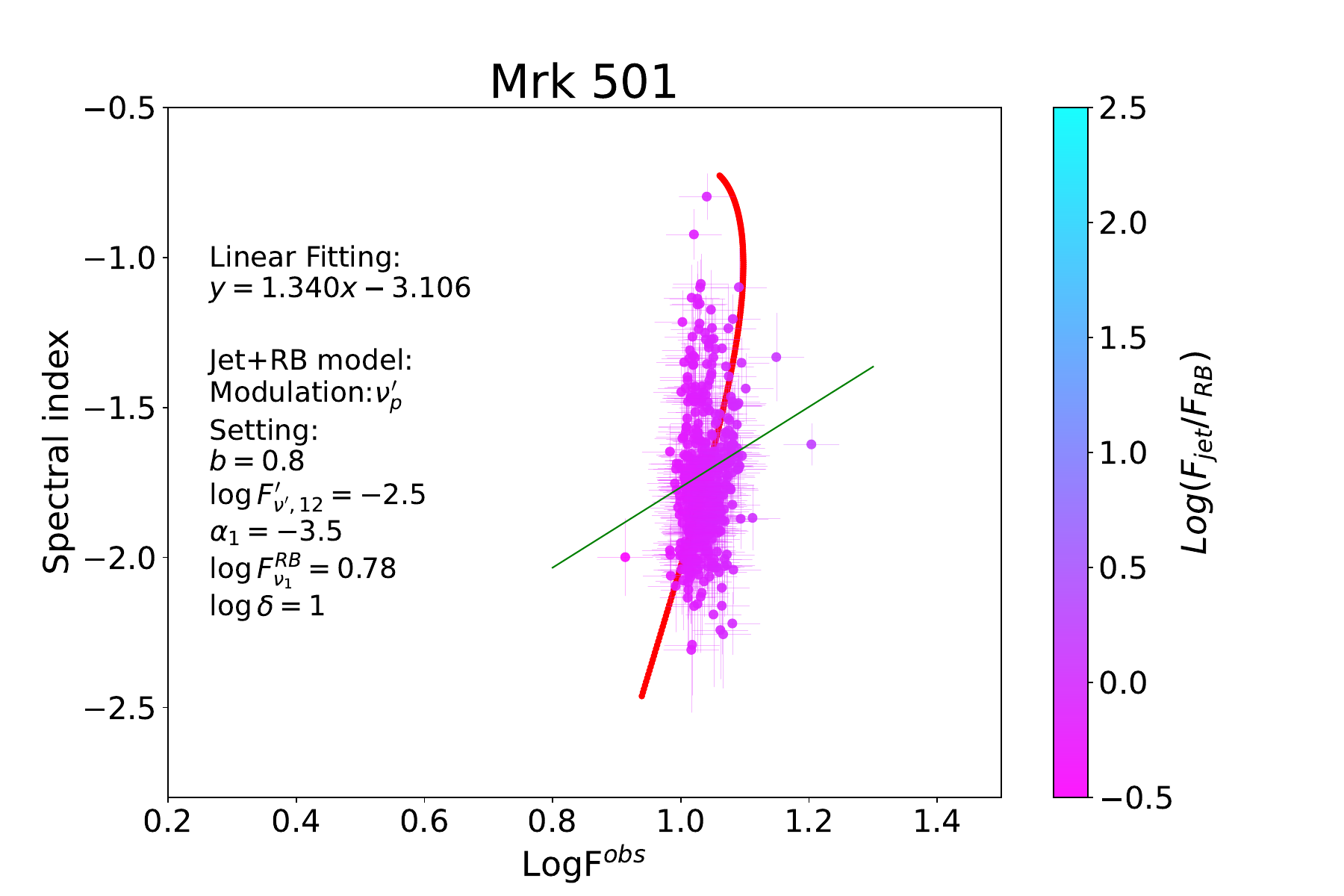}
\includegraphics[width=0.32\textwidth]{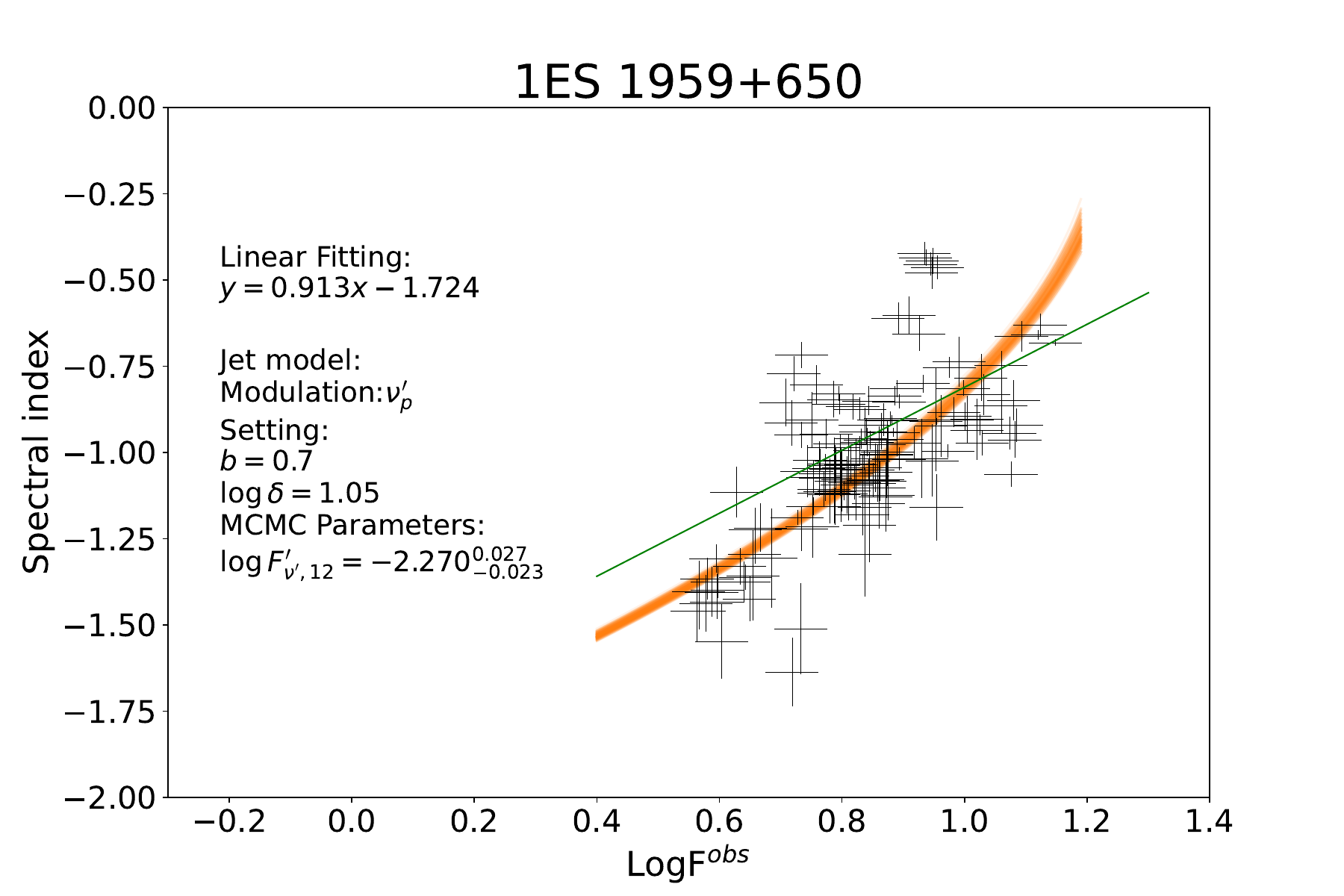}
\includegraphics[width=0.32\textwidth]{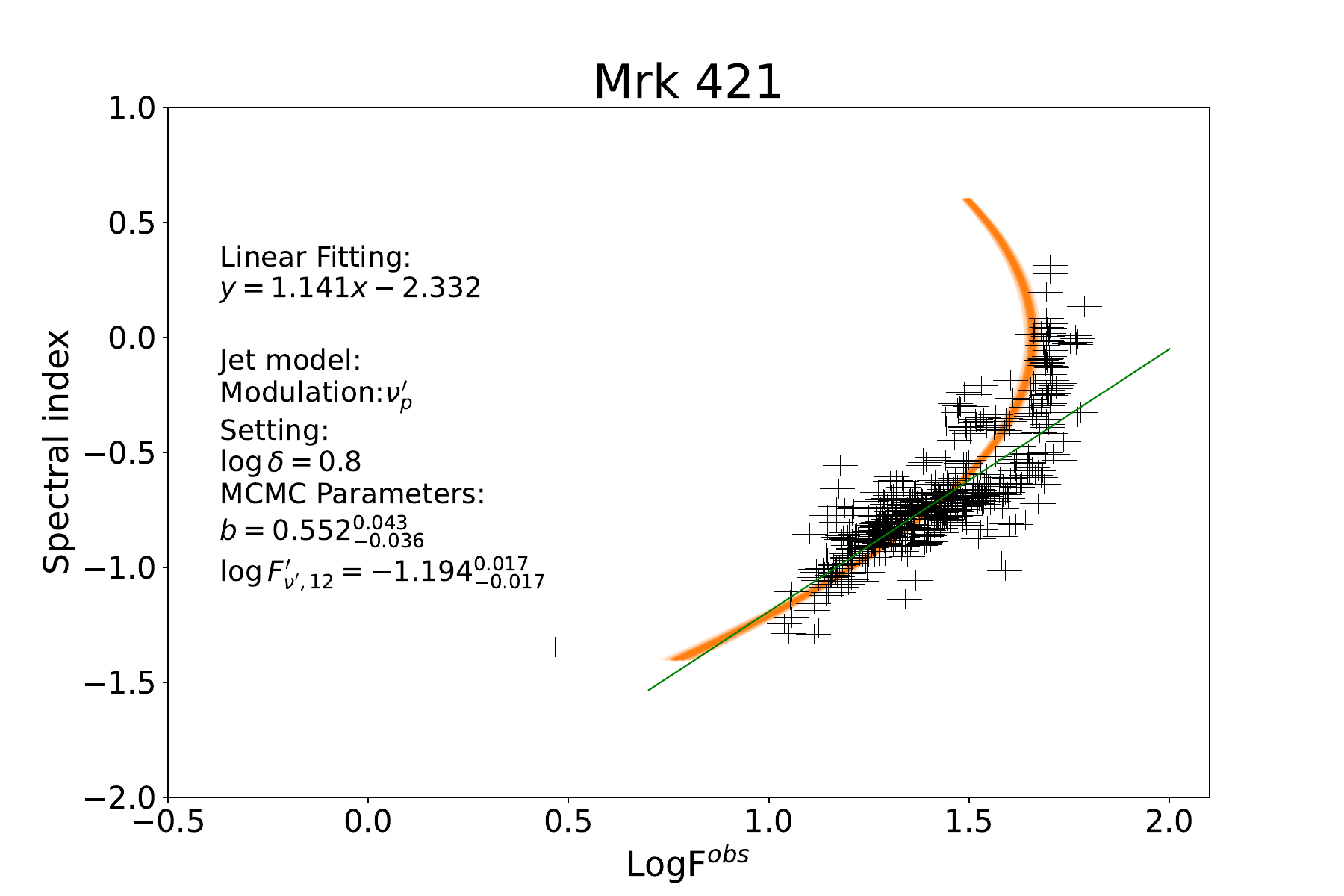}
\caption{The spectral behaviors and models fitting for the sample. The green solid line denotes the linear fitting. The red solid line denote best fitted result of analytical model. The orange lines indicate the best fitted results of MCMC procedure. The fitting parameters for both the linear and non-linear models are given in the blank side. }
\label{fig:allSV}
\end{figure}

\noindent From the plot in Figure \ref{fig:allSV}, the linear fitting is not proper for variation trend transition targets like CTA 102. Thus, we use the  theoretical frame to reproduce the non-linear trend  quantitatively. Based on the analytical formula Equations 1$\sim$4, we have limited parameters including $b$, $\delta$, $\nu'_p$, $\alpha_0$, $F^{J}_{\nu'_1}$ and $F^{XB}_{\nu'_1}$ in the two components model. Such analytical model could be set in the Markov Chain Monte Carlo (MCMC) procedure via the PYTHON module {\it emcee}.

The MCMC procedure is not valid for several special cases. First, the two components model can not be applied for targets (including PKS 0736+017, PKS 2155-304, and 3C 66A) with complex variations (triangle in morphology), which are possible due to two or more variation components at the long-term scale. Also, the MCMC procedure does not converge, when some input parameters are very sensitive and has a quite limited range. This happens for two HSP targets Mrk 501 and 1ES 2344+514, which have evident AbLs in the spectroscopic data, demonstrating the presence of the strong host galaxy (RB component).  For these five targets, we fit the data with the analytical model by hand.

We perform the MCMC procedure for the remaining 16 targets, and present the fitting results in the blank side of each plot for the convenience of the reader. 
For all targets, we set $\log\nu_1=14.67$ (central frequency of optical window),  $\nu_2/\nu_1=1.26 $ ($\nu_2$ is the frequency of 5100 \AA), $n=1/2$ (the synchrotron radiation), and $m=3$ (discrete blobs). The MCMC procedure is completed by two steps. In the first step, we fit the data with the analytical two-component model manually, and run the code $\it{SciPy.optimize}$ to obtain the best fitted estimates, which are set as centers for the initial ranges of input parameters. In the second step, the MCMC is performed and the  fitted parameters with uncertainty are obtained. Due to the sensitivity of some parameters, the MCMC procedure may not be convergent. For instance, for 3C 454.3, if the variation mode is the Doppler factor, the MCMC procedure is not convergent. To save it, we fix  $F^{J}_{\nu'_1}$ as constant, and performs the MCMC again. Such operation iterates until the MCMC converges. 
In Figure \ref{fig:allSV}, we present the  fitting results of $\nu'_p$ modulation. The modulation of $\nu'_p$ could explain  fully or partly  the variation trend of targets for the sample. It works especially well for the two HSP targets 1ES 1959+650 and Mrk 421.

\begin{figure}[htbp]
\centering
\includegraphics[width=0.32\textwidth]{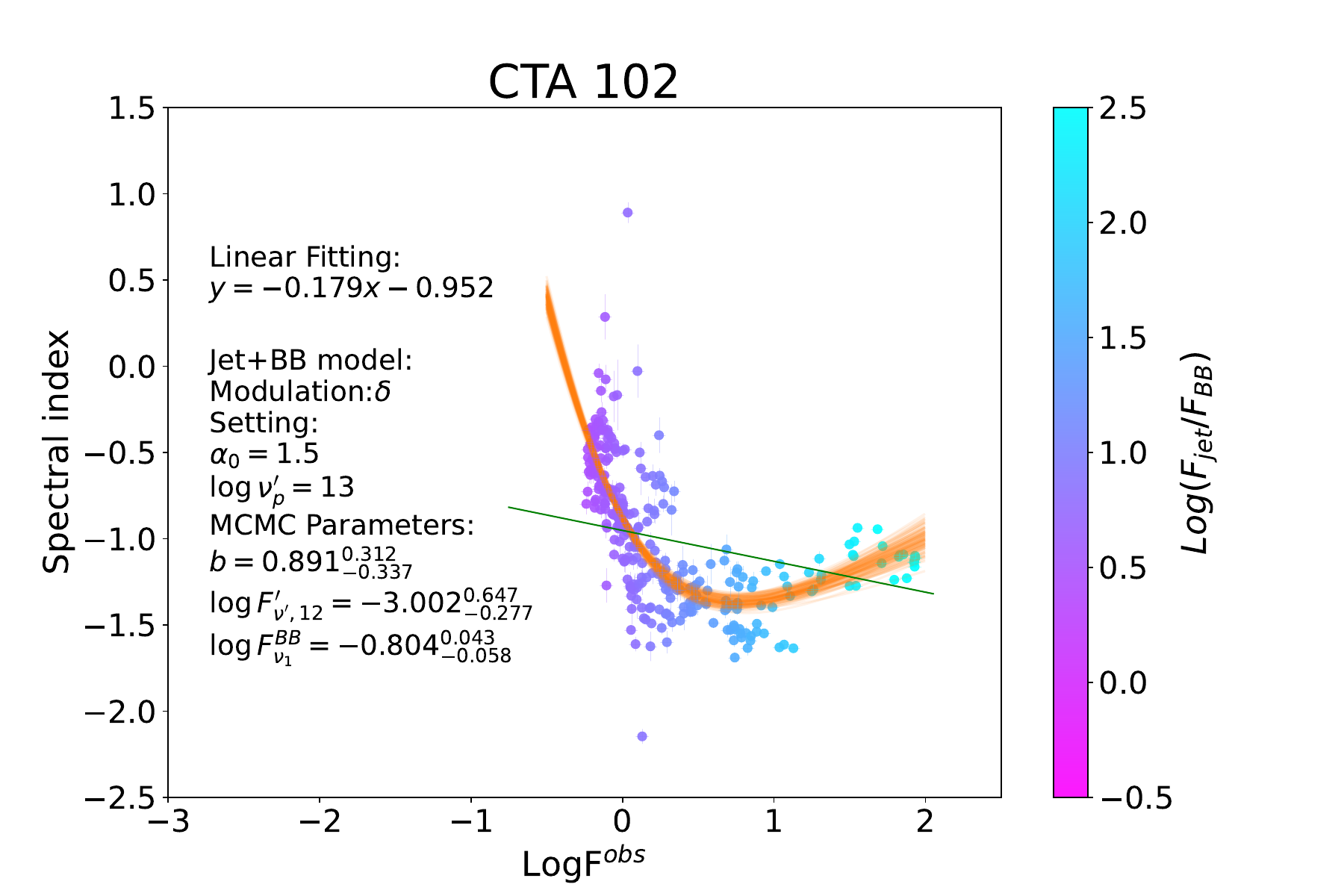}
\includegraphics[width=0.32\textwidth]{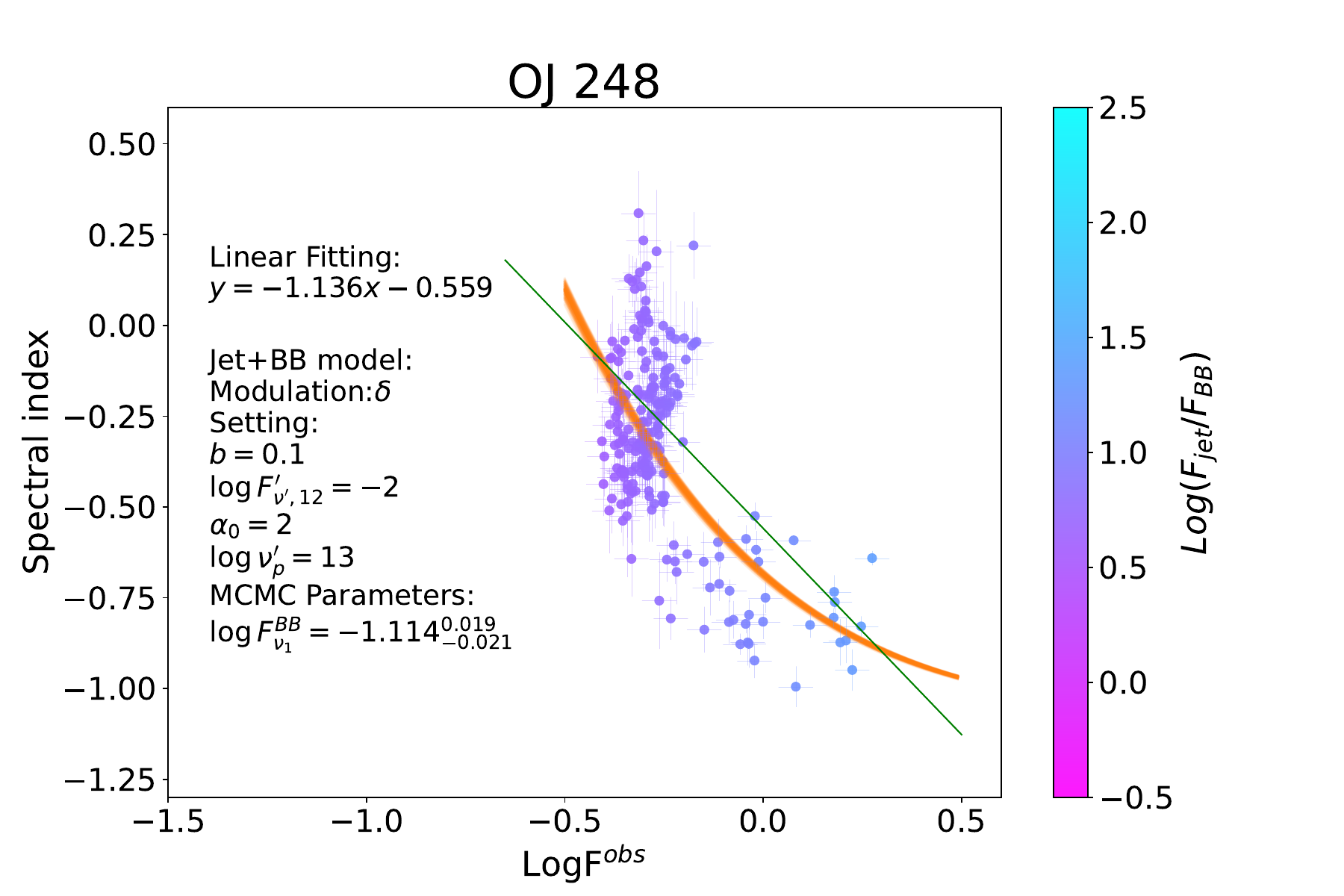}
\includegraphics[width=0.32\textwidth]{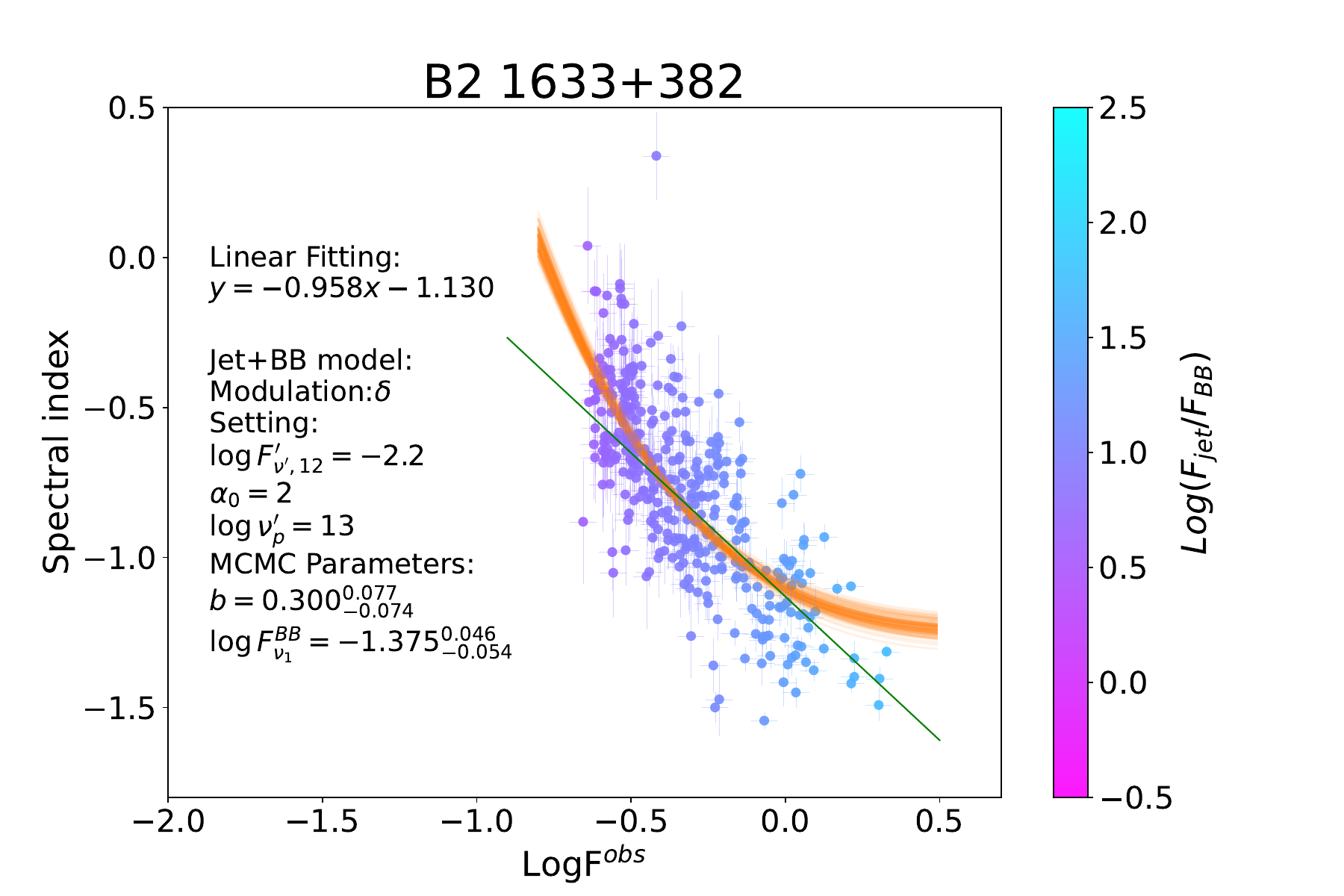}
\includegraphics[width=0.32\textwidth]{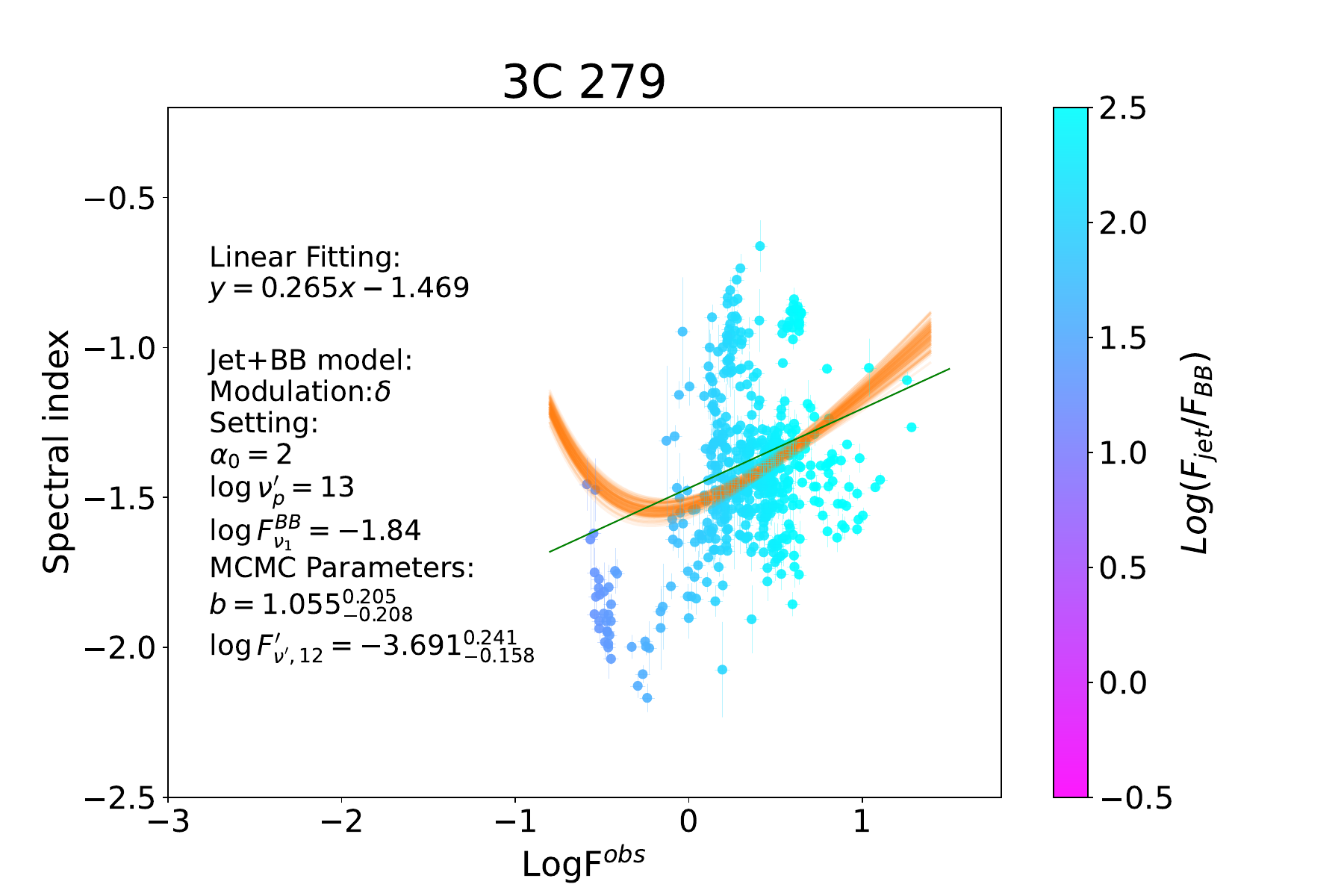}
\includegraphics[width=0.32\textwidth]{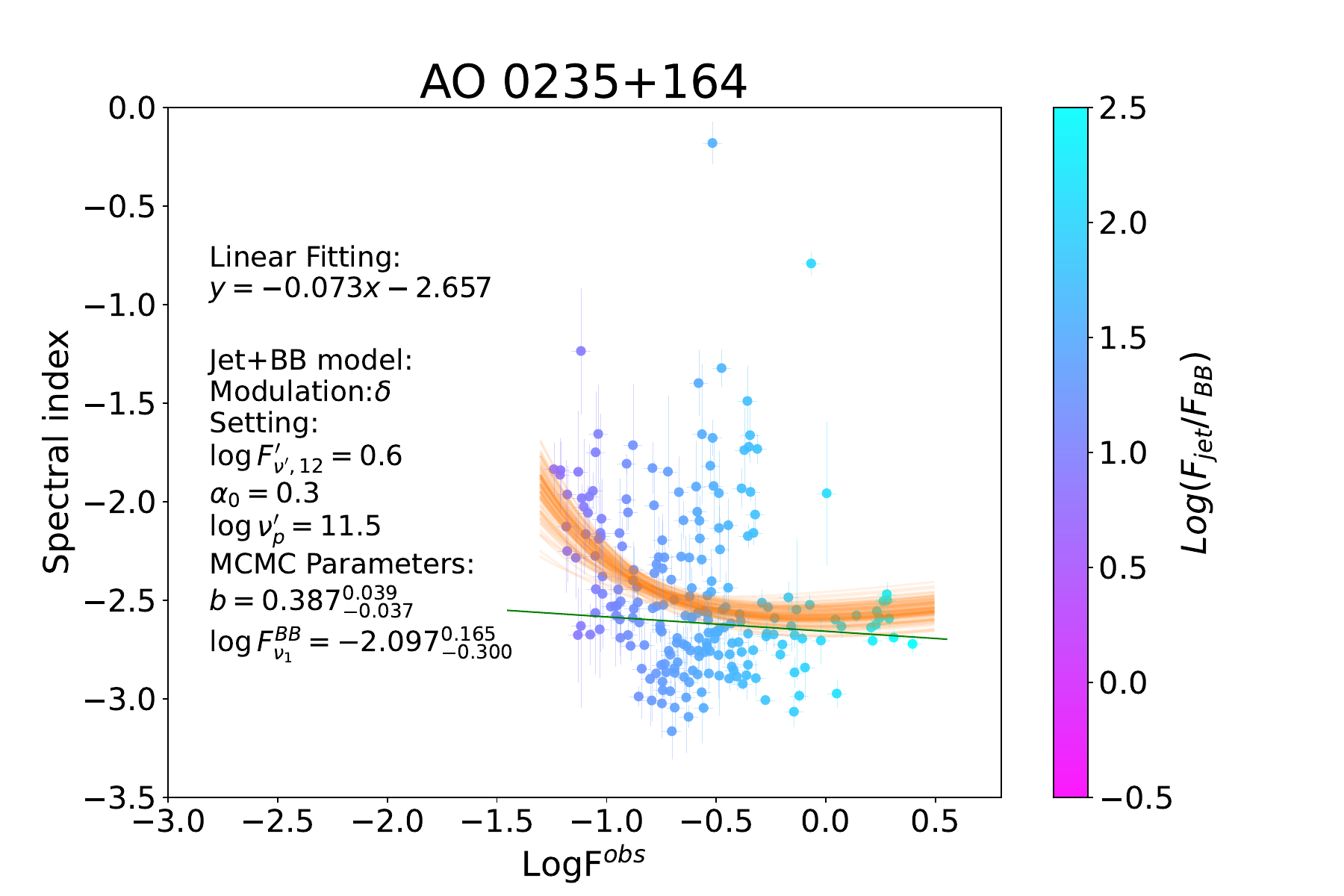}
\includegraphics[width=0.32\textwidth]{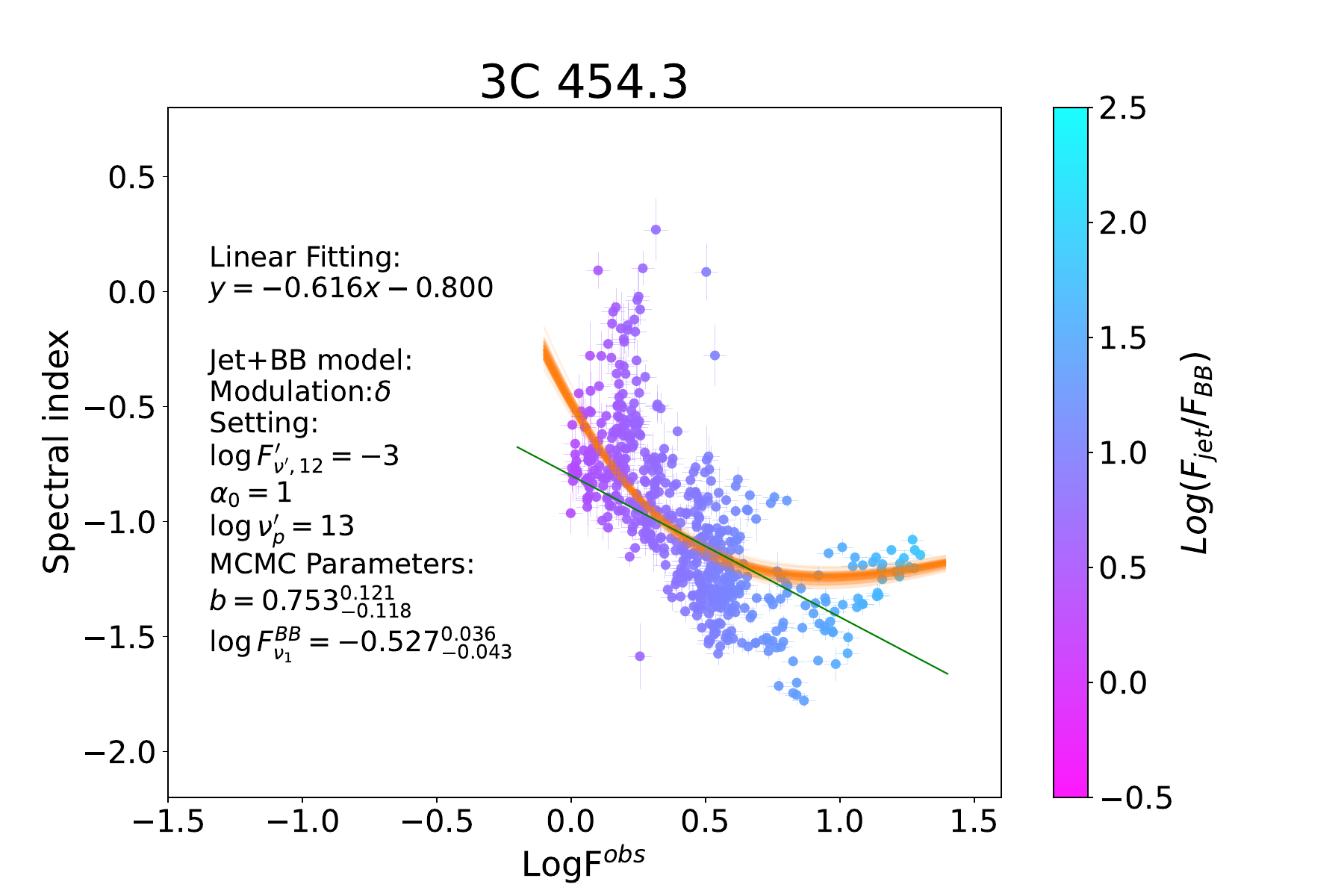}
\includegraphics[width=0.32\textwidth]{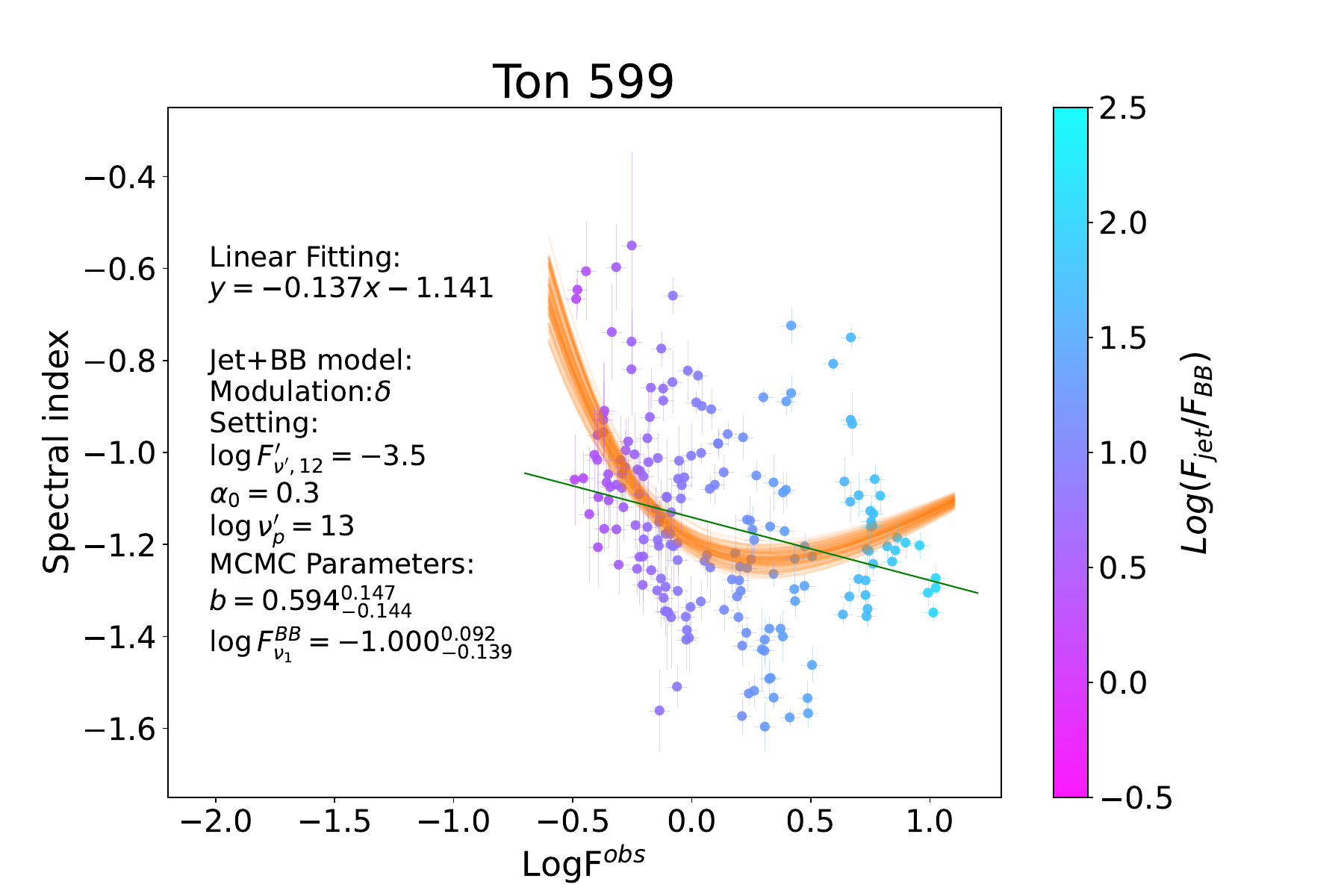}
\includegraphics[width=0.32\textwidth]{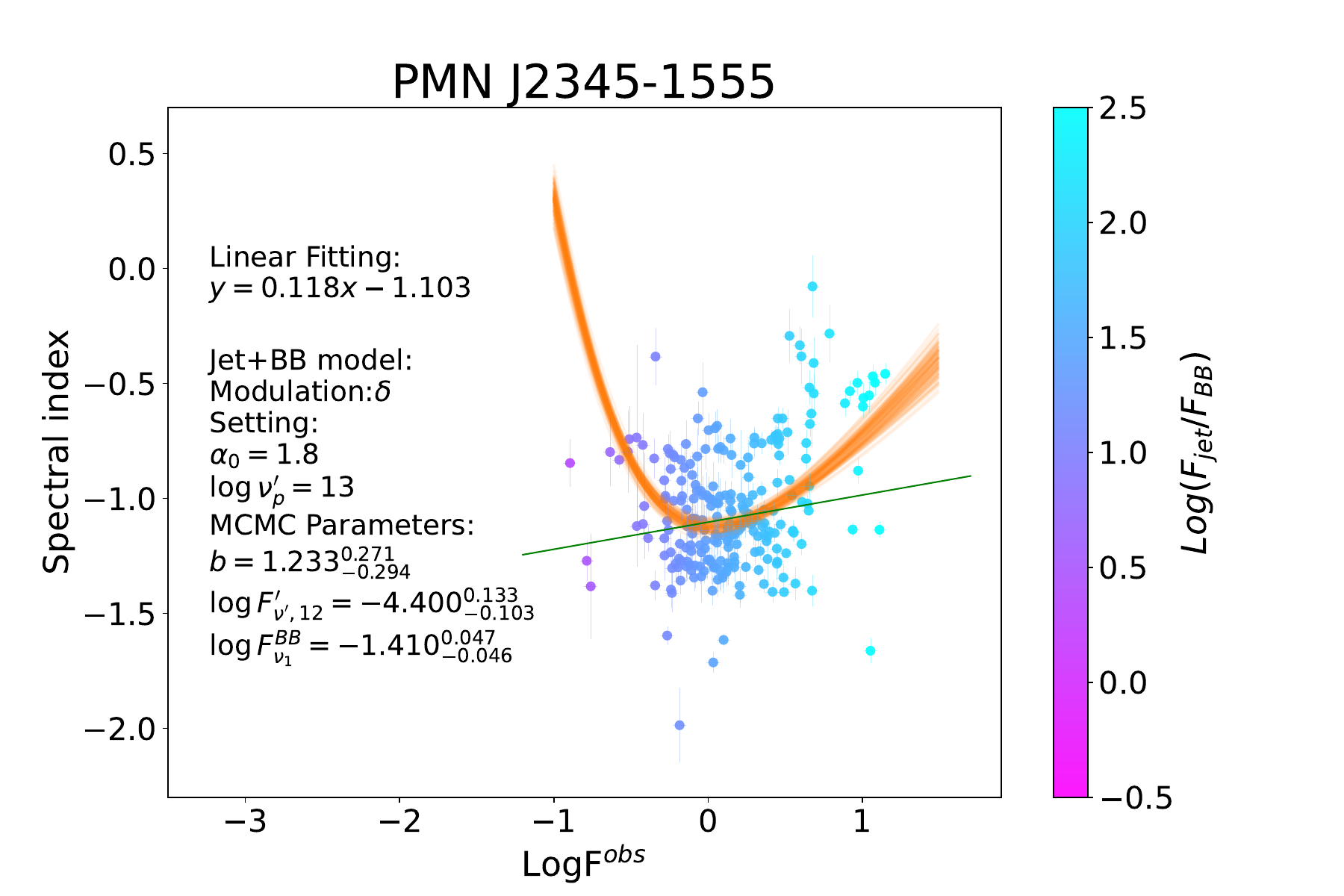}
\includegraphics[width=0.32\textwidth]{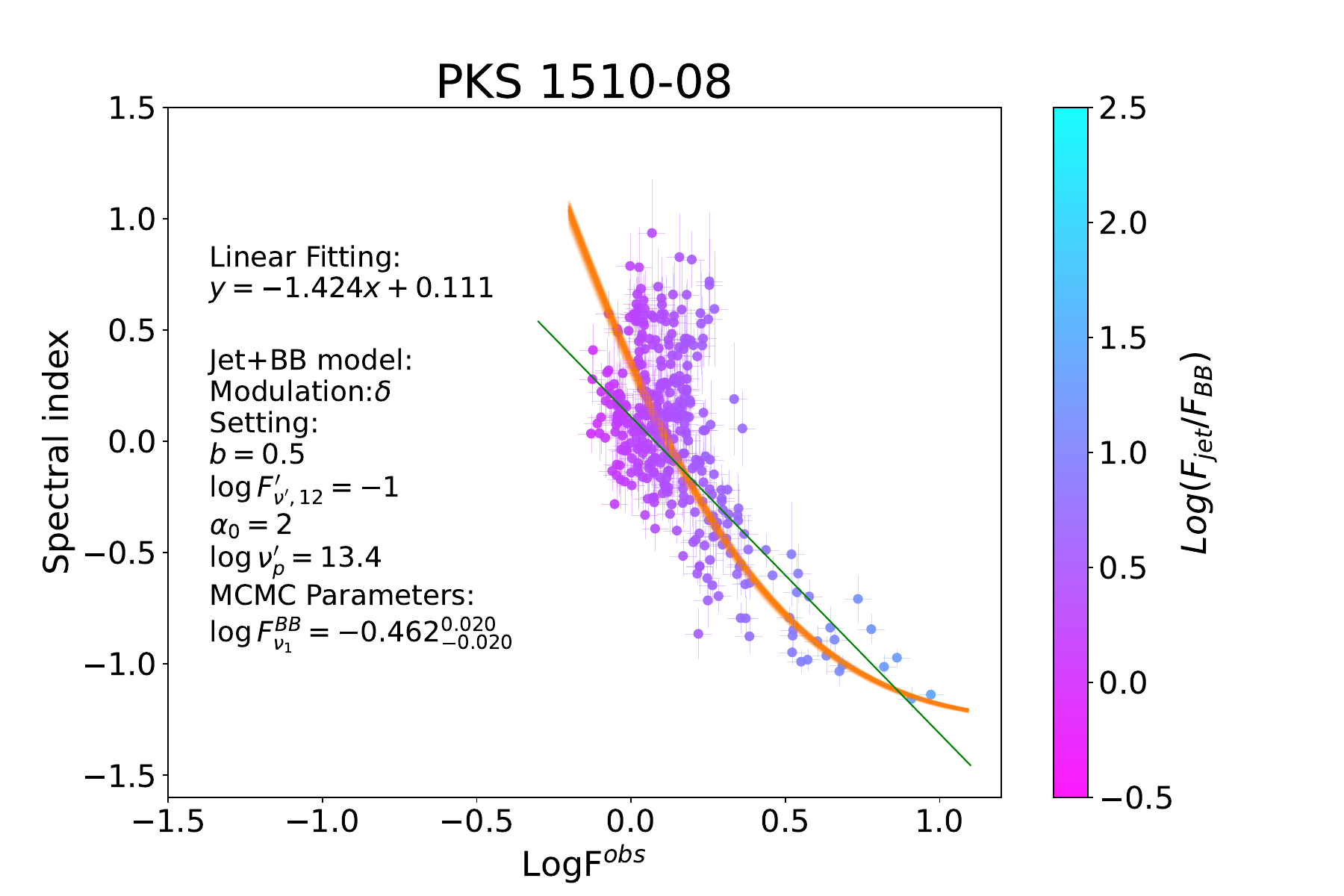}
\includegraphics[width=0.32\textwidth]{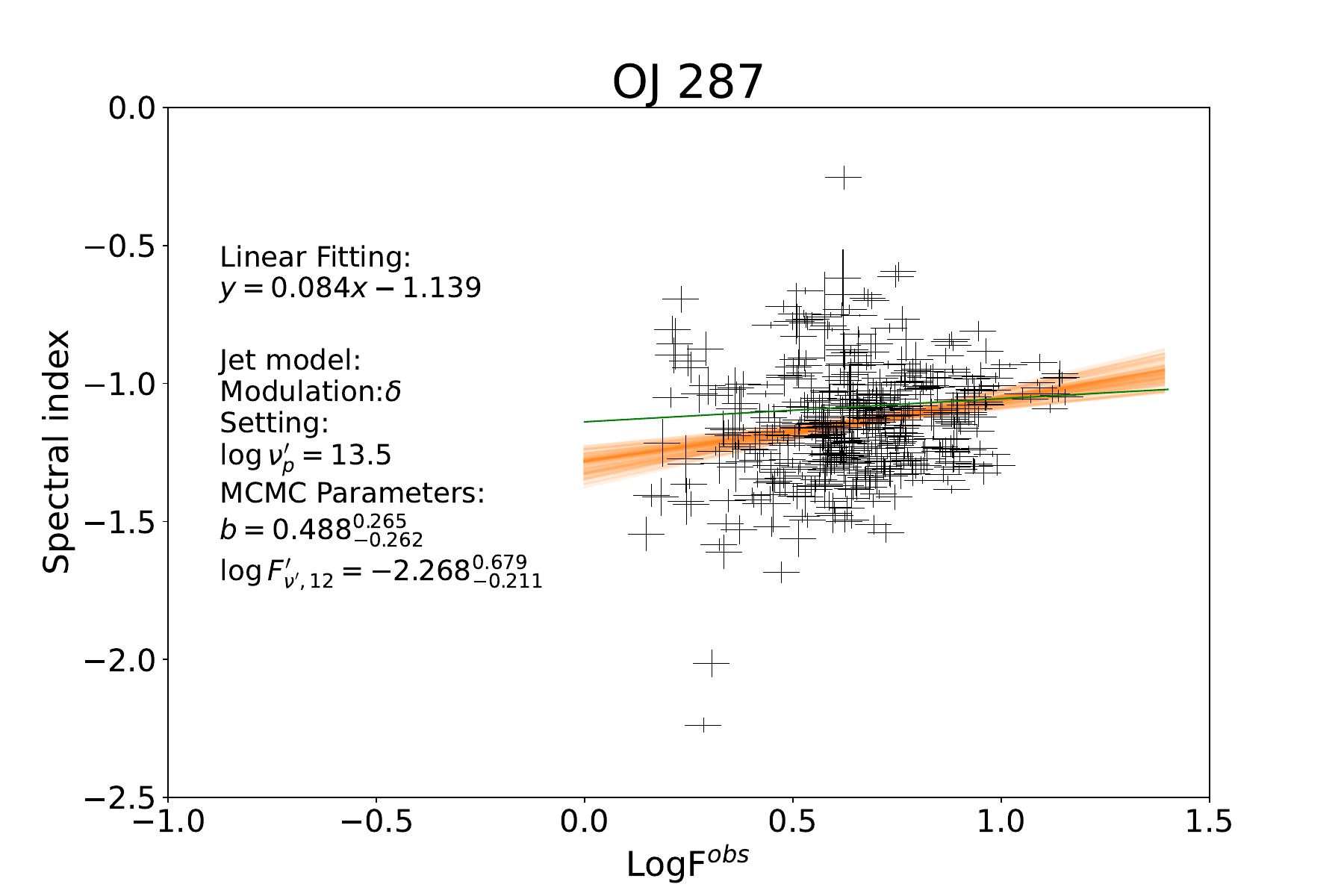}
\includegraphics[width=0.32\textwidth]{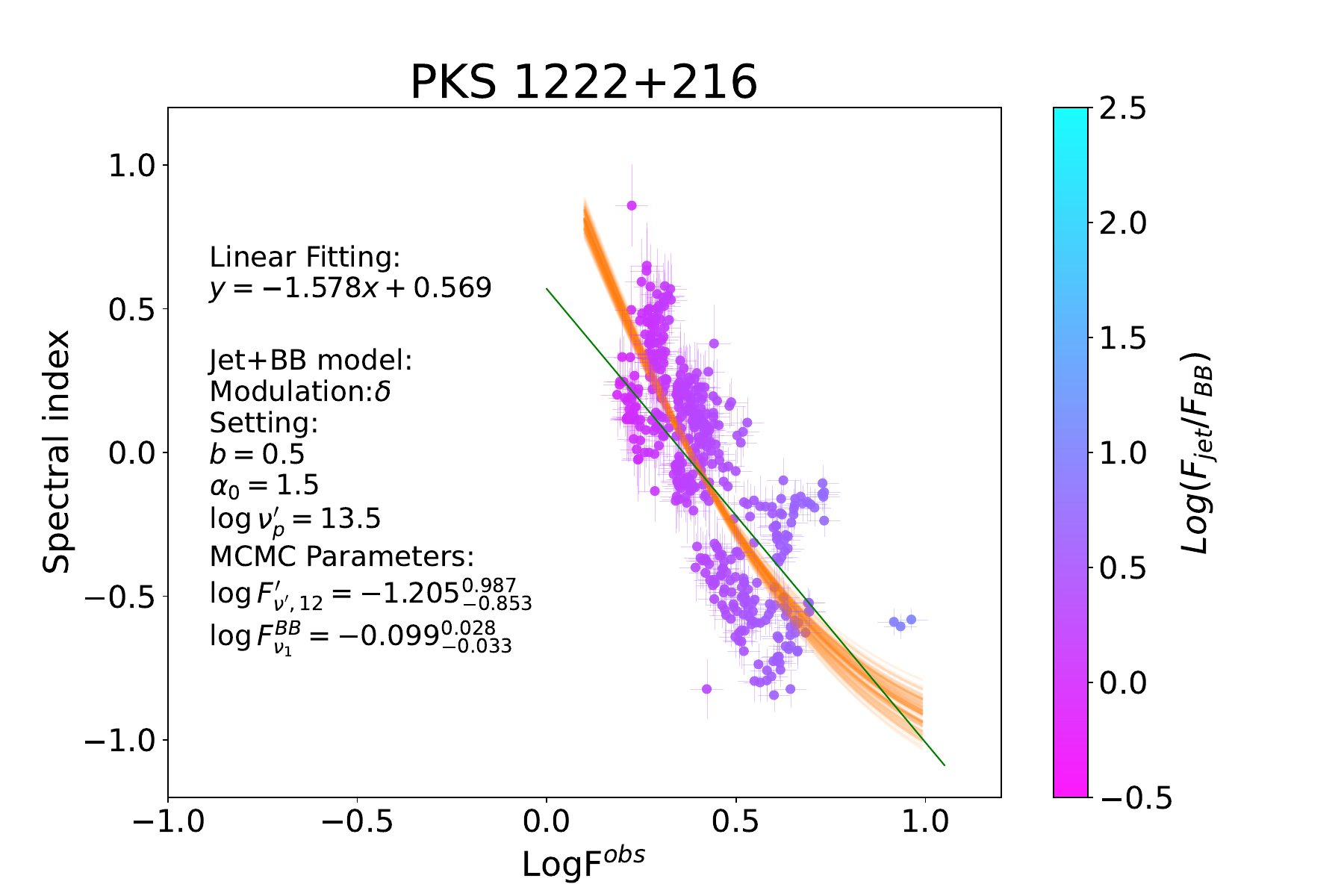}
\includegraphics[width=0.32\textwidth]{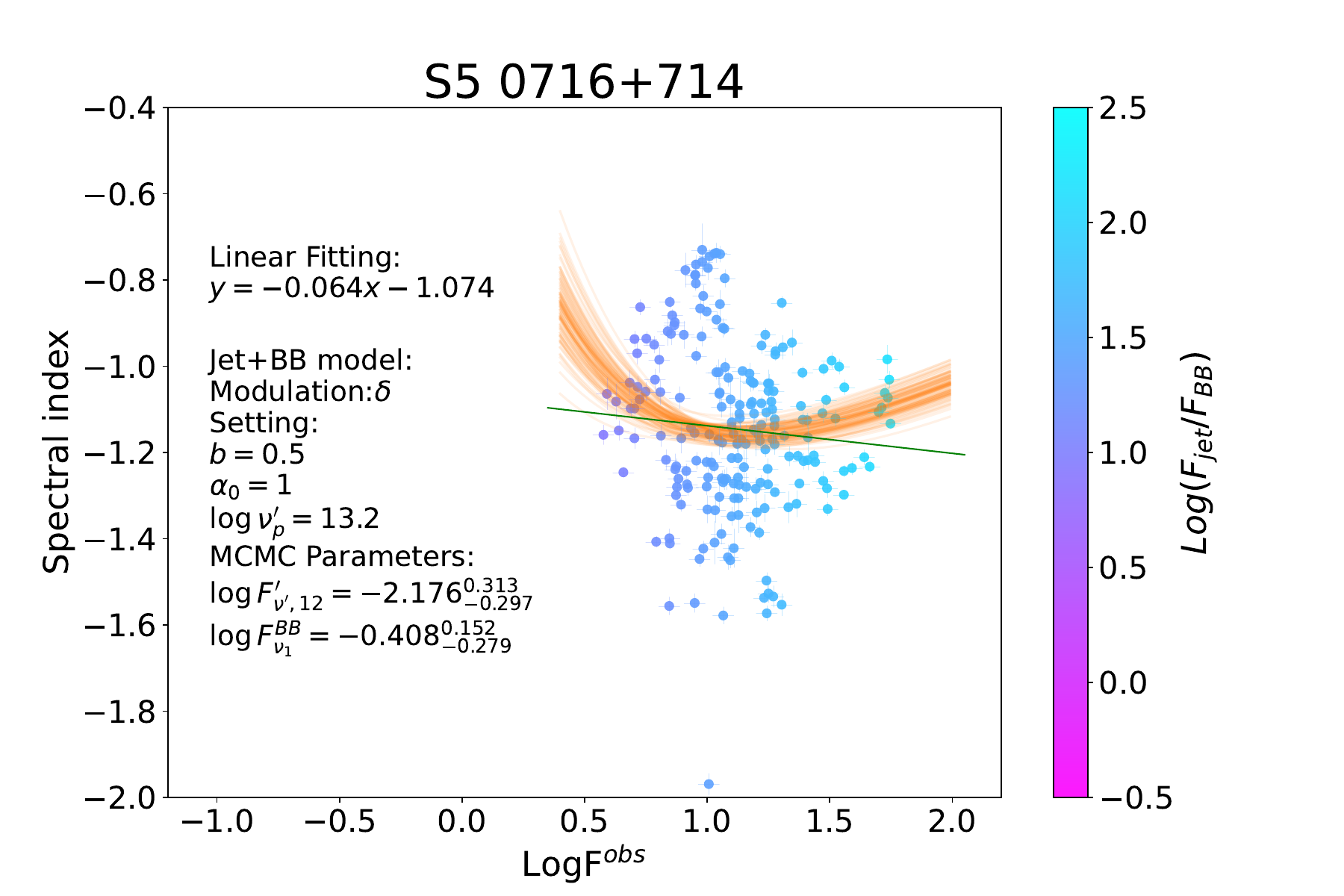}
\includegraphics[width=0.32\textwidth]{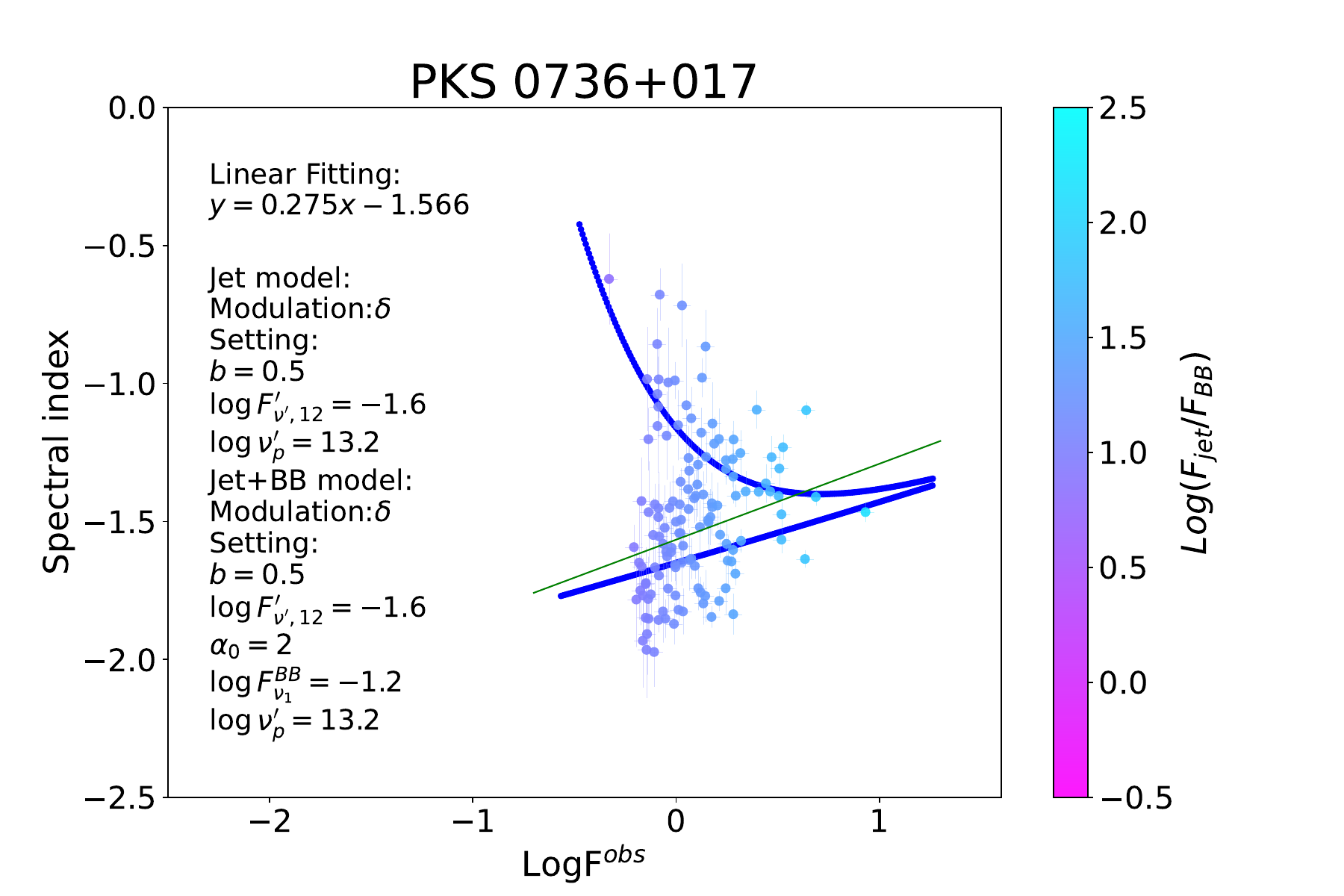}
\includegraphics[width=0.32\textwidth]{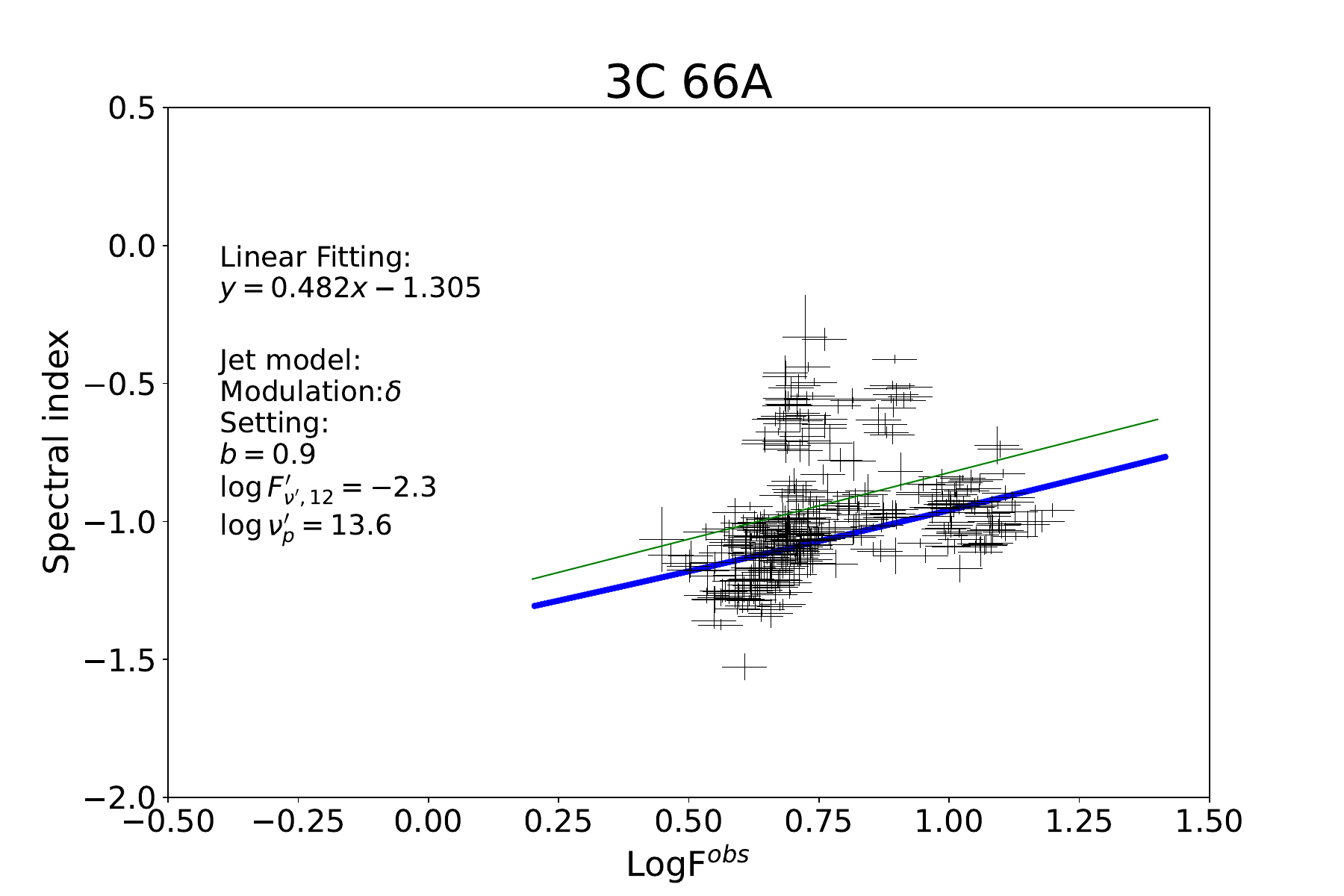}
\includegraphics[width=0.32\textwidth]{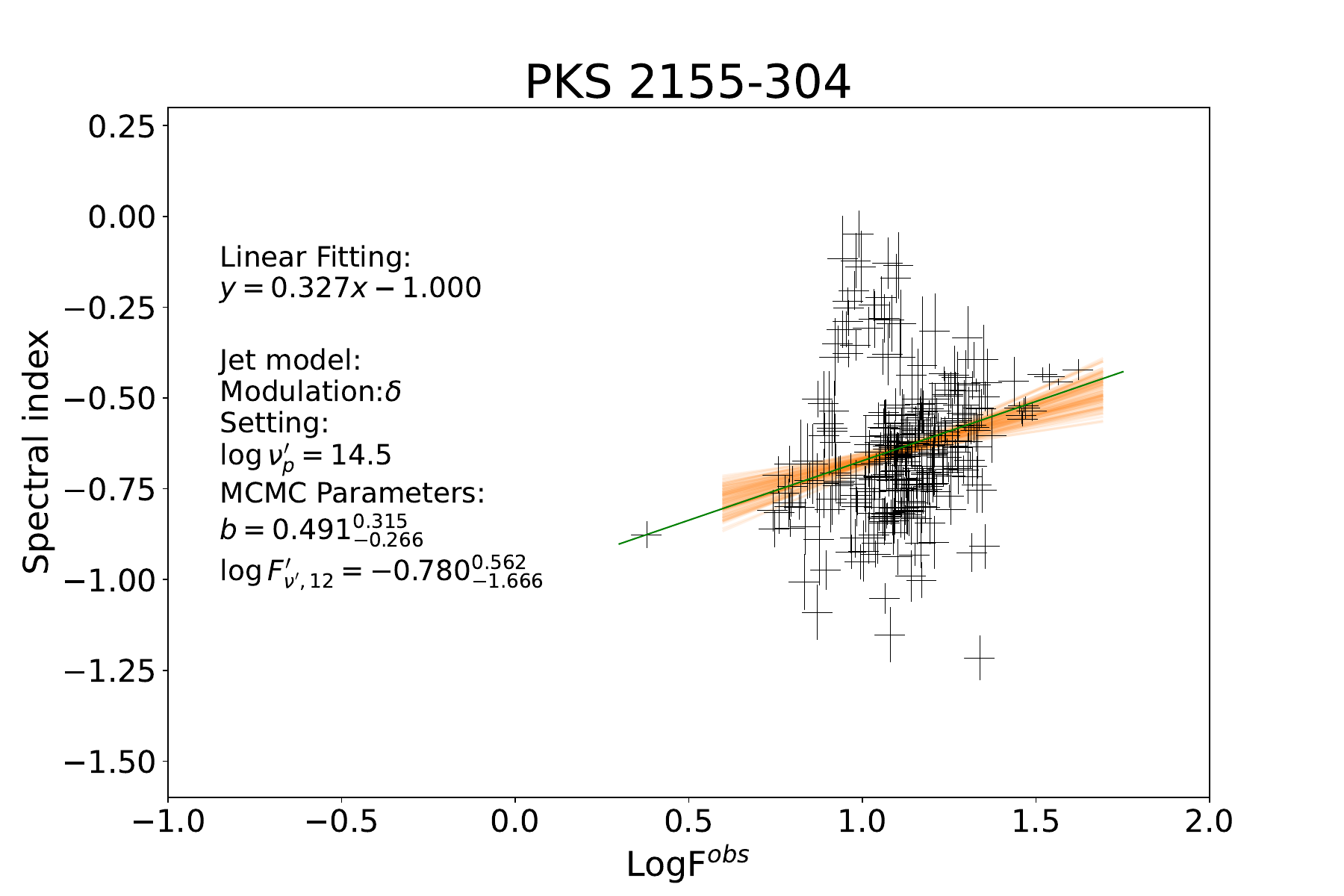} 
\caption{MCMC with the modulation of $\delta$.}
\label{Fig:alldp}
\end{figure}

We also perform the MCMC with model the $\delta$ modulation, and the results are plotted in Figure \ref{Fig:alldp}. The variation behavior of four HSP targets (1ES 2344+514, Mrk 501, 1ES 1959+650 and Mrk 421) could not be reproduced by the two-component model with $\delta$ modulation. Besides, spectral behaviors of two targets including BL Lac and W Com can be explained by the variation of $\delta$ only for $b>2$, which is not natural in observation \cite{2014ApJ...788..179C}. Also, two previous works also indicate that the variation mechanism of BL Lac and W Com could be better explained by the shock in jet model\cite{2025MNRAS.536.1251W,2024ApJ...966...65W}. 



\clearpage 

%

\nocite{2025ApJ...980..213K,Ackermann_2015}

\bibliography{science_template} 
\bibliographystyle{sciencemag}

%
%
%
%
%
%


\section*{Acknowledgments}
We thank Prof. X. B. Wu for helpful suggestions. The work of Y.G. Jiang  has been funded by the National Natural Science Foundation of China (12673023), and by the Shandong Provincial Natural Science Foundation (ZR2026MS0040).

\paragraph*{Author contributions:}
Y. G. Jiang proposed the research project,  constructed the theoretical frame, wrote the manuscript, and supervised the project.  X. Chen performed the data reductions of spectroscopic data. C. L. Ma completed the MCMC procedure, plotted Figures, and made Tables.
\paragraph*{Competing interests:}
The authors declare no competing interests.
\paragraph*{Data and code availability:}
The optical spectroscopic data are from Steward Observatory, publicly available at \url{https://james.as.arizona.edu/~psmith/Fermi/}. The PYTHON module {\it emcee} is available at the website \url{https://emcee.readthedocs.io}. The code in this work is available upon request the corresponding author.


\newpage
\begin{table}[htbp]  
  \centering
  \label{tab:Sample}
  \adjustbox{max width=\textwidth}{
  \begin{tabular}{cccccccc}
    \toprule
    Name & Redshift & Blazar & Peak Frequency & Line & Background & Variation & Linear \\
     &  & Type & $\log \nu_p$ & Features & Component & Mode & Slope \\
    (1) & (2) & (3) & (4) & (5) & (6) & (7) & (8)  \\
    \midrule
        3C 273 & 0.158 & Quasar & 13.46 & BL & BB &  & $1.772 \pm 0.107$ \\
    CTA 102 & 1.037 & FSRQ & 12.41 & BL & BB &  $\nu_p^{\prime}$/$\delta$ & $-0.179 \pm 0.002$ \\
    OJ 248 & 0.94 & FSRQ & 12.53 & BL & BB & $\nu_p^{\prime}$/$\delta$ & $-1.136 \pm 0.019$ \\
    B2 1633+382 & 1.814 & FSRQ & 12.76 & BL & BB & $\nu_p^{\prime}$/$\delta$ & $-0.958 \pm 0.013$ \\
    3C 279 & 0.536 & FSRQ & 12.92 & BL & BB & $\nu_p^{\prime}$/$\delta$ & $0.265 \pm 0.004$ \\
    AO 0235+164 & 0.94 & BL Lac & 13.03 & BL & BB & $\nu_p^{\prime}$/$\delta$ & $-0.073 \pm 0.014$ \\
    3C 454.3 & 0.859 & FSRQ & 13.08 & BL & BB & $\nu_p^{\prime}$/$\delta$ & $-0.616 \pm 0.006$ \\
    Ton 599 & 0.724 & FSRQ & 13.11 & BL & BB & $\nu_p^{\prime}$/$\delta$  & $-0.137 \pm 0.006$ \\
    PMN J2345-1555 & 0.621 & FSRQ & 13.31 & BL & BB &  $\nu_p^{\prime}$/$\delta$ & $0.118 \pm 0.009$ \\
    PKS 1510-08 & 0.361 & FSRQ & 13.57 & BL & BB & $\nu_p^{\prime}$/$\delta$  & $-1.424 \pm 0.019$ \\
    BL Lac & 0.069 & BL Lac & 13.58 & NL & N & $\nu_p^{\prime}$ & $0.500 \pm 0.006$ \\
    OJ 287 & 0.306 & BL Lac & 13.62 & NL & N & $\nu_p^{\prime}$/$\delta$  & $0.084 \pm 0.006$ \\
    PKS 1222+216 & 0.432 & FSRQ & 13.72 & BL & BB & $\nu_p^{\prime}$/$\delta$  & $-1.578 \pm 0.028$ \\
    S5 0716+714 & 0.3 & BL Lac & 13.94 & NL & BB & $\nu_p^{\prime}$/$\delta$  & $-0.064 \pm 0.005$ \\
    PKS 0736+017 & 0.189 & FSRQ & 14.05 & BL & BB+N & $\nu_p^{\prime}$/$\delta$  & $0.275 \pm 0.022$ \\
    W Com & 0.102 & BL Lac & 14.38 & NL & N & $\nu_p^{\prime}$ & $0.978 \pm 0.011$ \\
    3C 66A & 0.444 & BL Lac & 14.93 & NL & N &  $\nu_p^{\prime}$/$\delta$ & $0.482 \pm 0.007$ \\
    1ES 2344+514 & 0.044 & BL Lac & 15.85 & AbL & RB & $\nu_p^{\prime}$ & $1.308 \pm 0.565$ \\
    PKS 2155-304 & 0.116 & BL Lac & 15.92 & NL & N & $\nu_p^{\prime}$/$\delta$ & $0.327 \pm 0.012$ \\
    Mrk 501 & 0.034 & BL Lac & 16.11 & AbL & RB & $\nu_p^{\prime}$ & $1.340 \pm 0.162$ \\
    1ES 1959+650 & 0.047 & BL Lac & 16.84 & NL/AbL & N & $\nu_p^{\prime}$ & $0.913 \pm 0.019$ \\
    Mrk 421 & 0.03 & BL Lac & 17.06 & NL & N & $\nu_p^{\prime}$ & $1.141 \pm 0.006$ \\
    \bottomrule
  \end{tabular} 
  }
   \caption{The list of 21 blazars Plus 3C 273. Column (1) is the source name. The redshift (Column (2)), blazar type (Column (3)) \protect\cite{Ackermann_2015}, and peak frequency (Column (4)) refer to \protect\cite{Ackermann_2015}. In Column (5), BL is acronym of broad line, and NL is acronym of no lines. AbL denotes the absorption line. In Column (6), BB is acronym of blue background, RB is acronym of red background, N denotes no background. In Column (7), $\nu_p^{\prime}$/$\delta$  denotes that both the modulation of $\nu_p^{\prime}$ and $\delta$ are performed. The linear slope in Column (8) are collected from Extended Data Figure \ref{fig:allSV}.}
   \label{Tab:1}
\end{table} 


\newpage

\begin{figure}[htbp]
\centering
\includegraphics[width=0.32\textwidth]{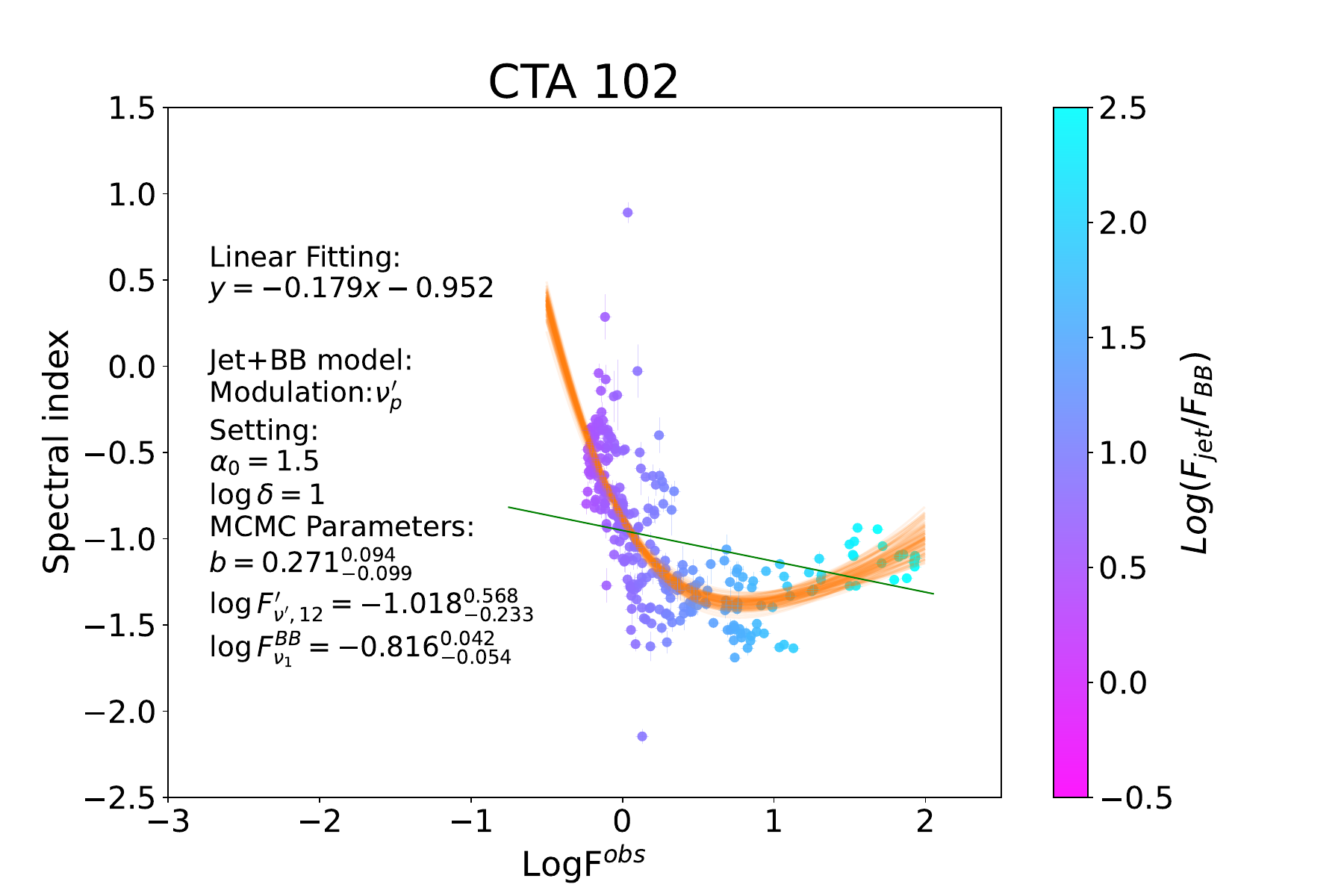}
\includegraphics[width=0.32\textwidth]{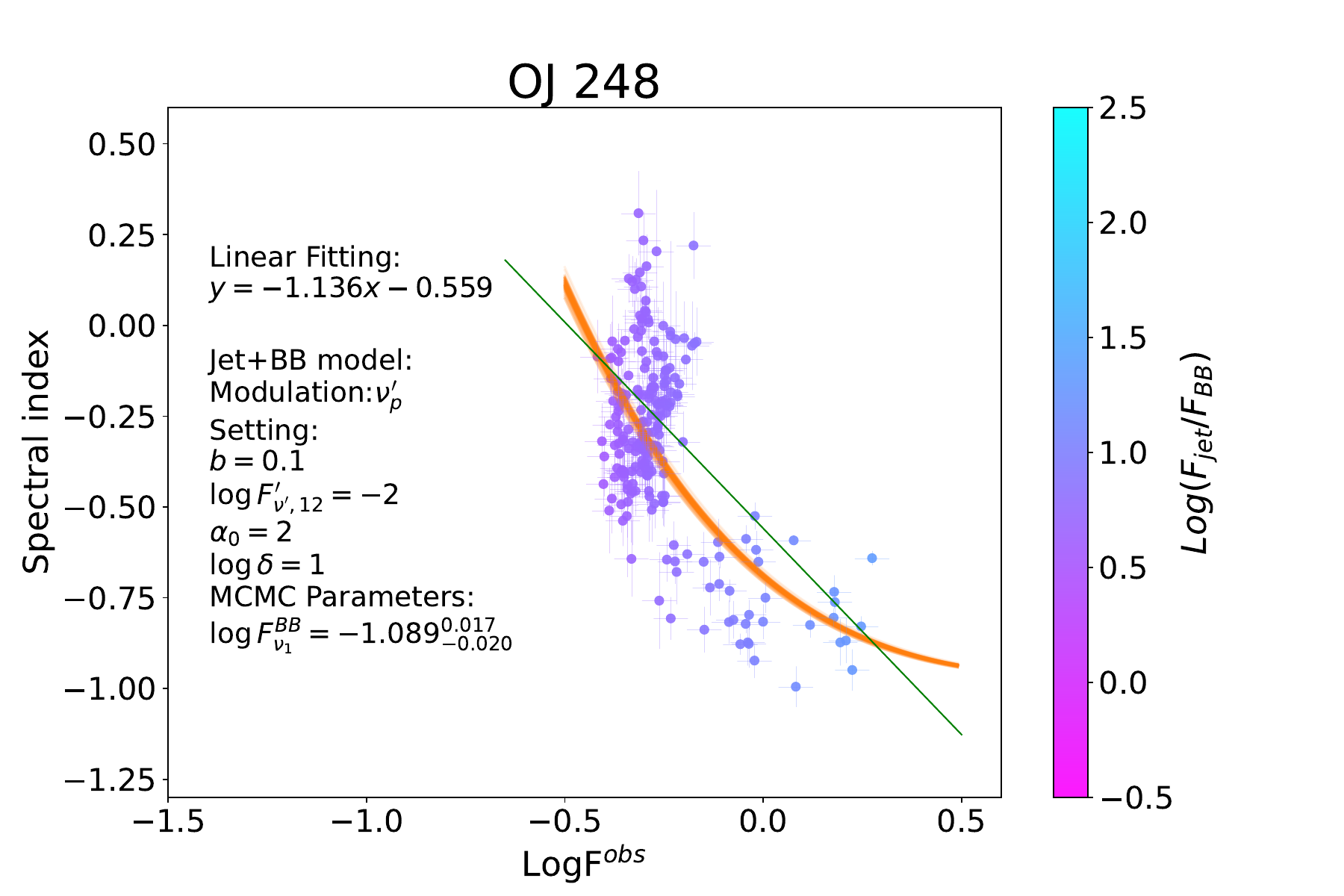}
\includegraphics[width=0.32\textwidth]{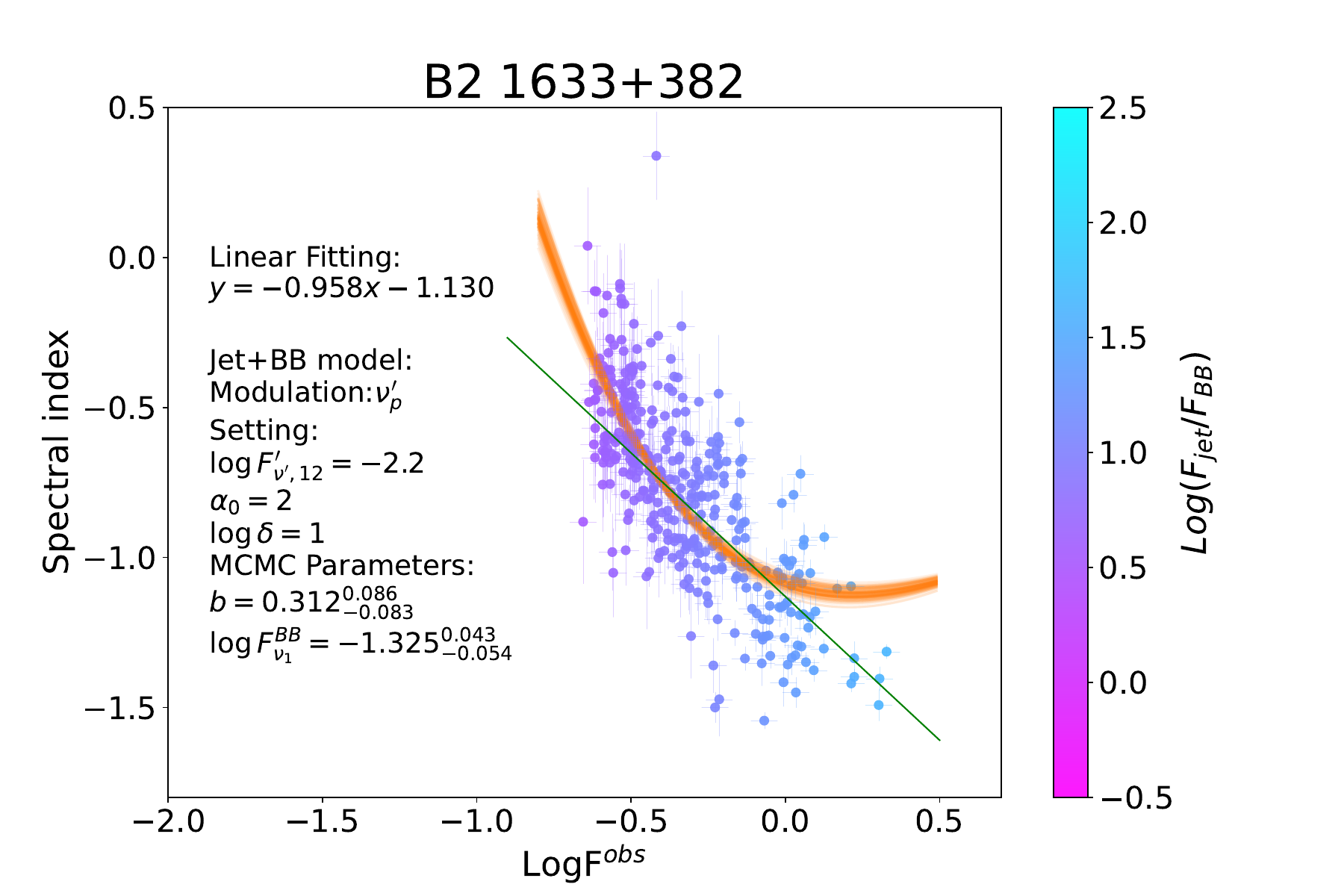}
\includegraphics[width=0.32\textwidth]{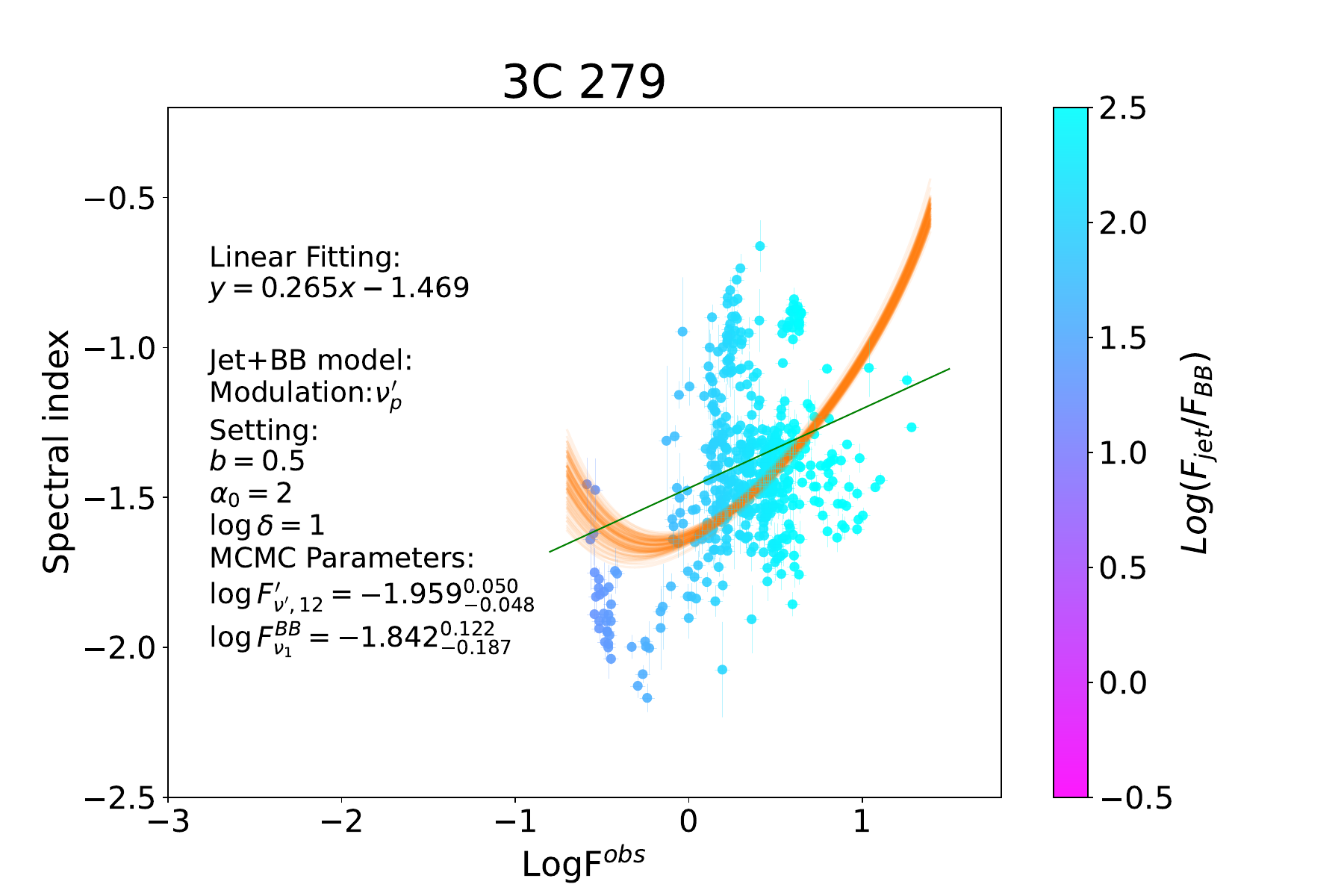}
\includegraphics[width=0.32\textwidth]{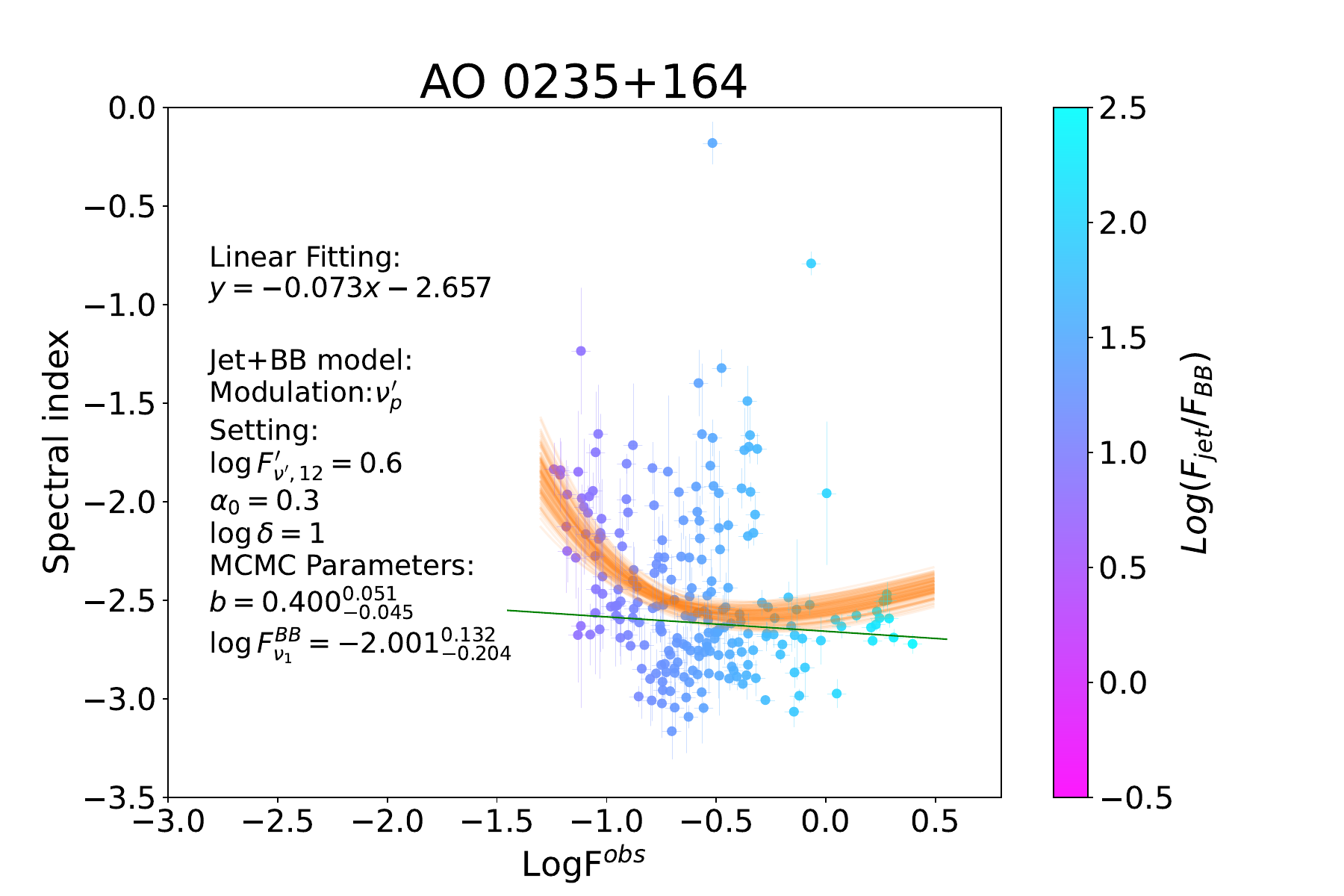}
\includegraphics[width=0.32\textwidth]{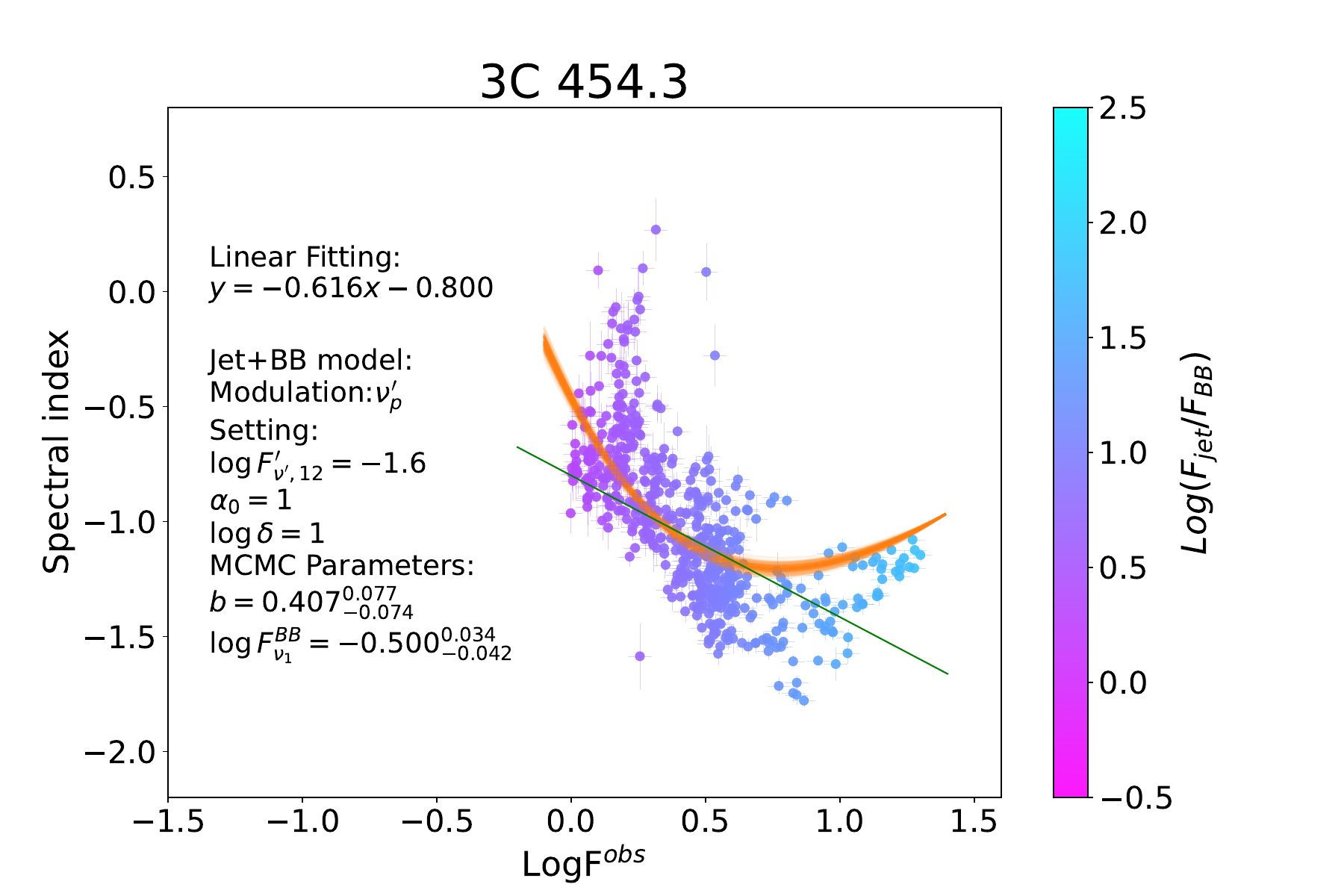}
\includegraphics[width=0.32\textwidth]{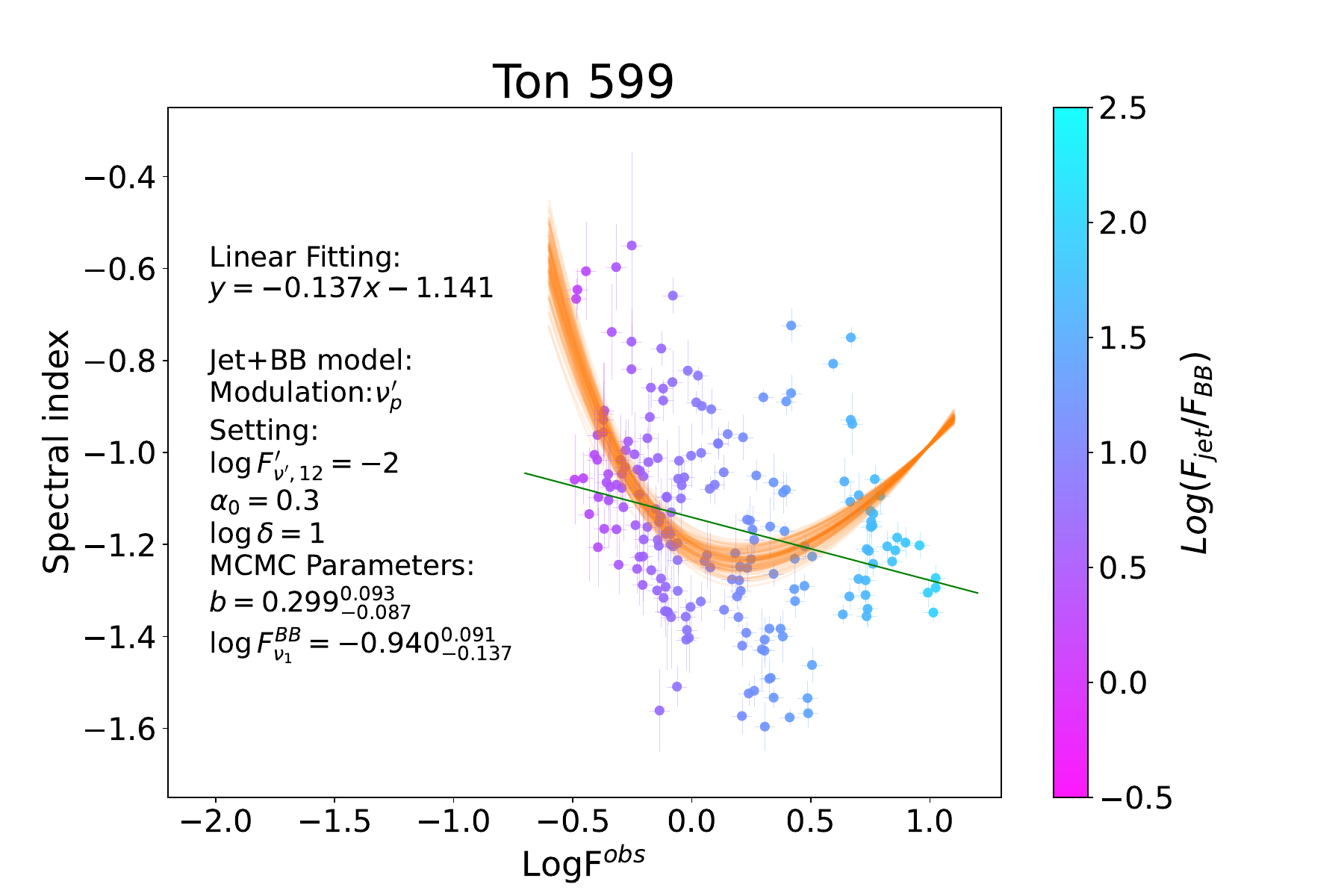}
\includegraphics[width=0.32\textwidth]{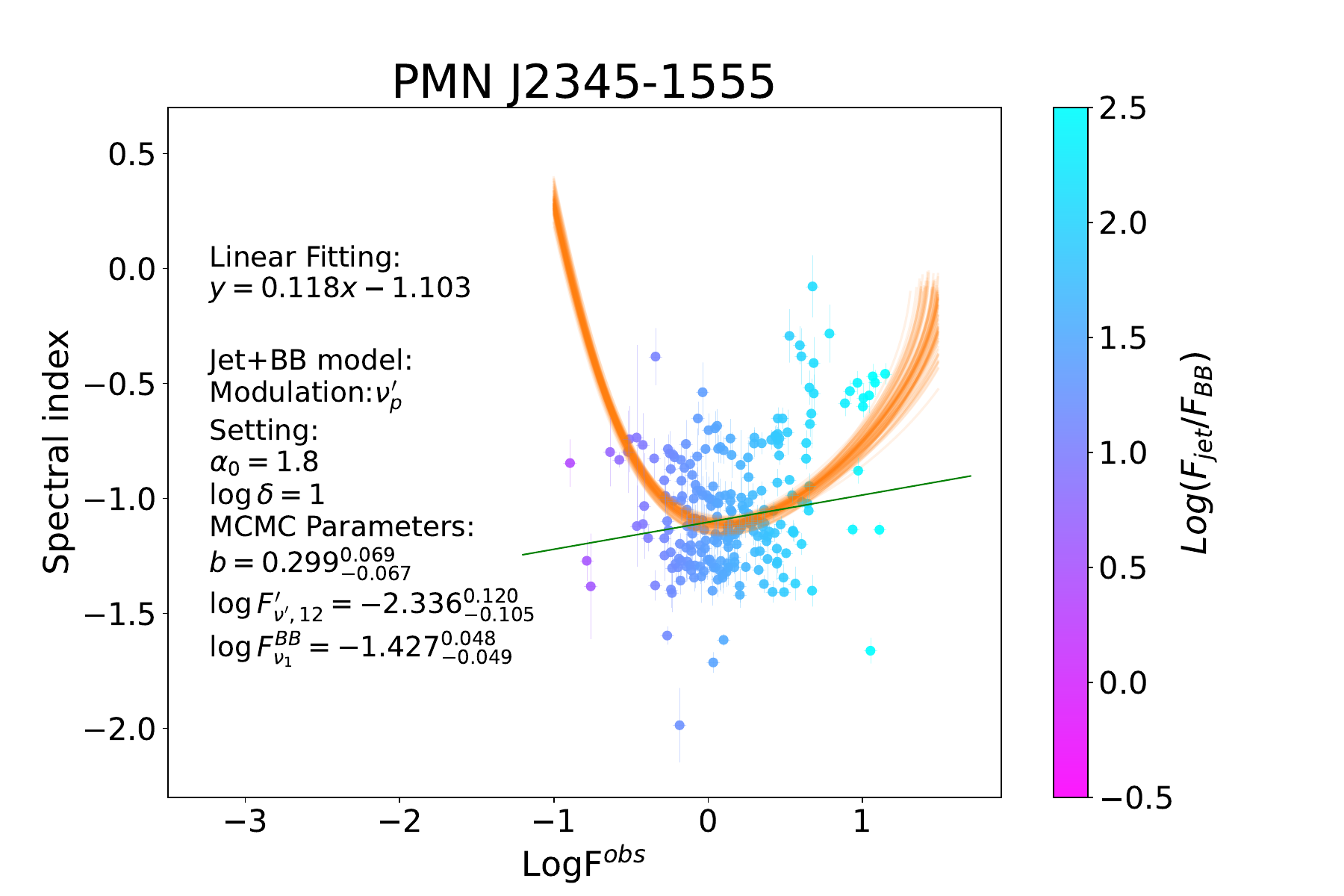}
\includegraphics[width=0.32\textwidth]{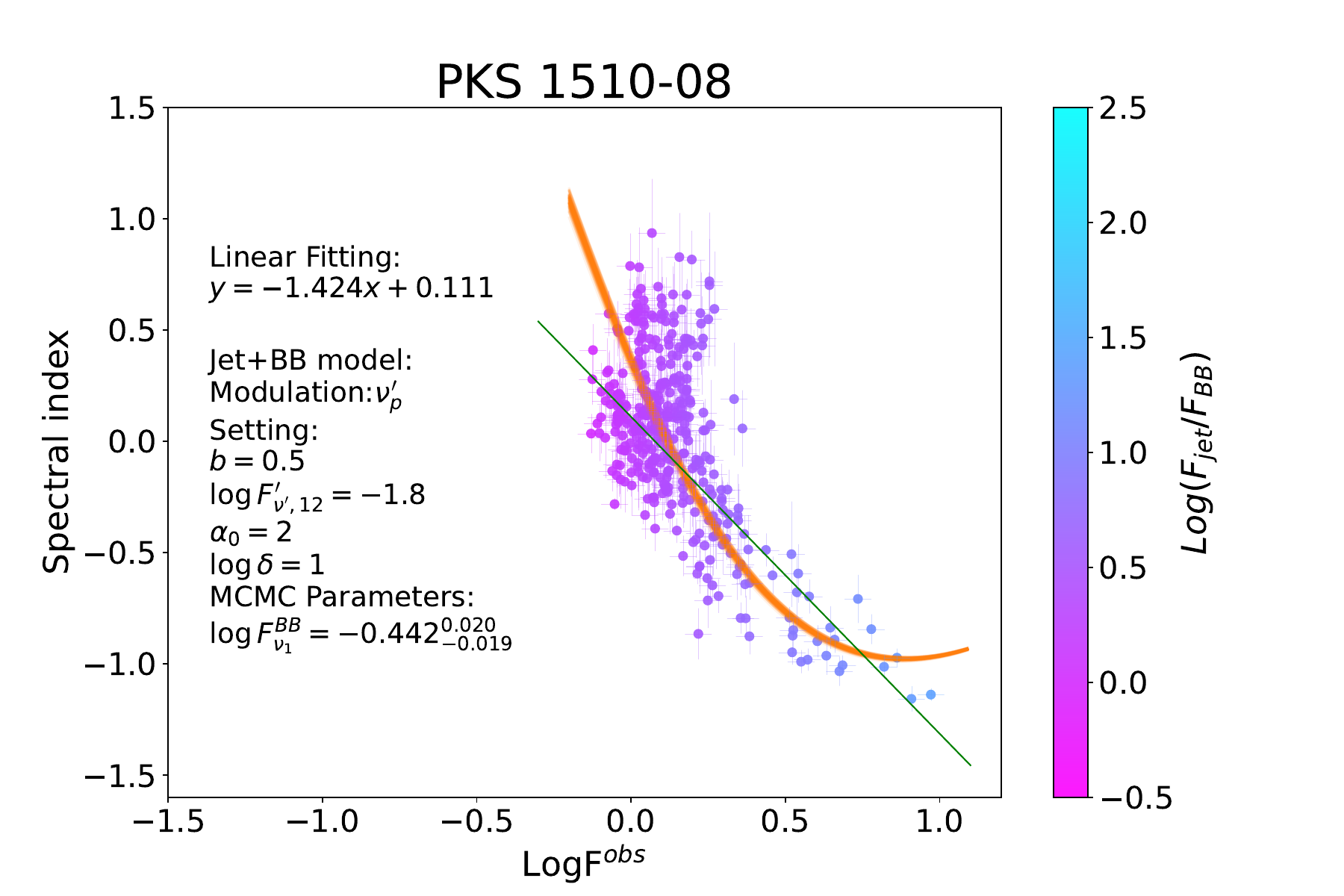}
\includegraphics[width=0.32\textwidth]{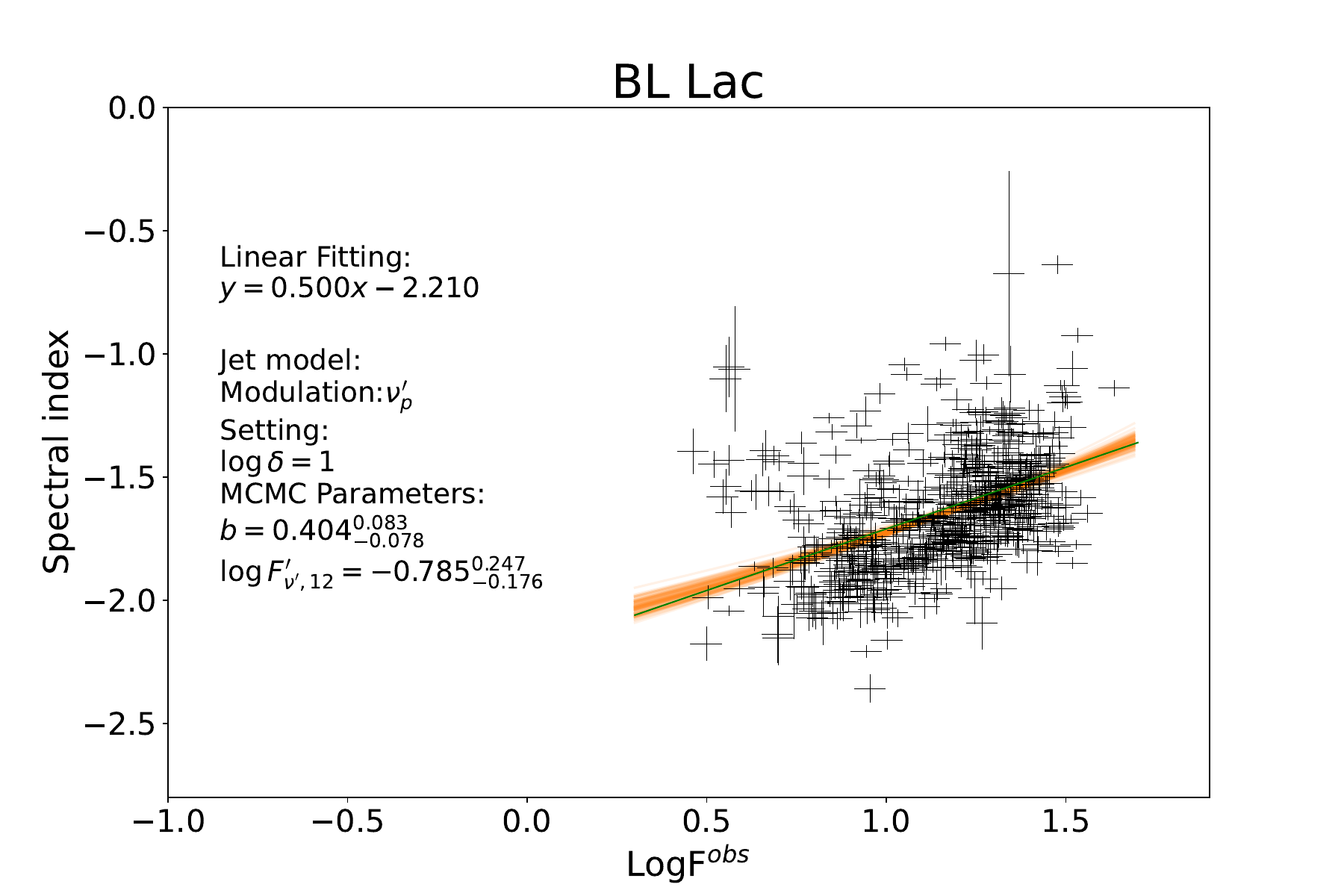}
\includegraphics[width=0.32\textwidth]{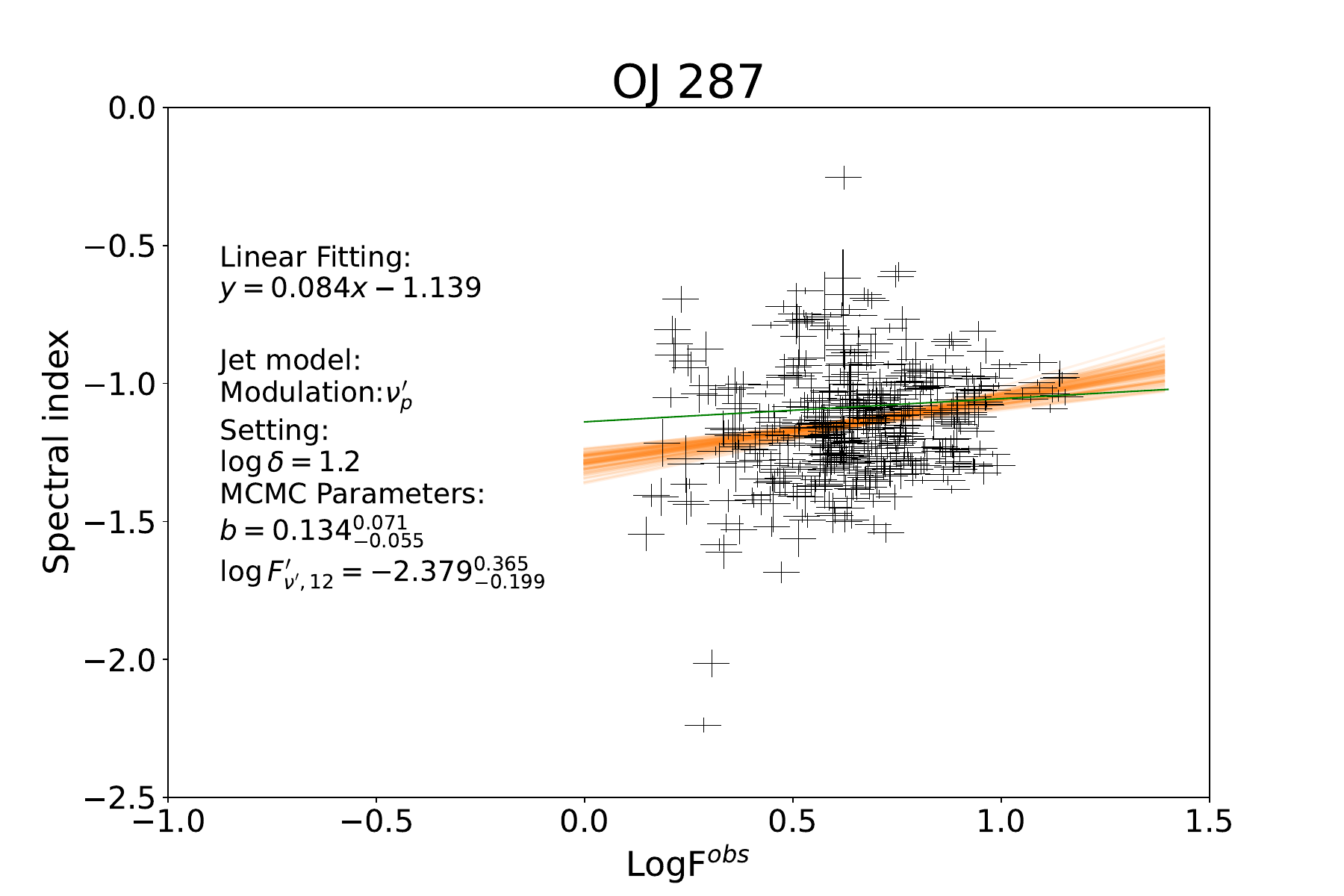}
\includegraphics[width=0.32\textwidth]{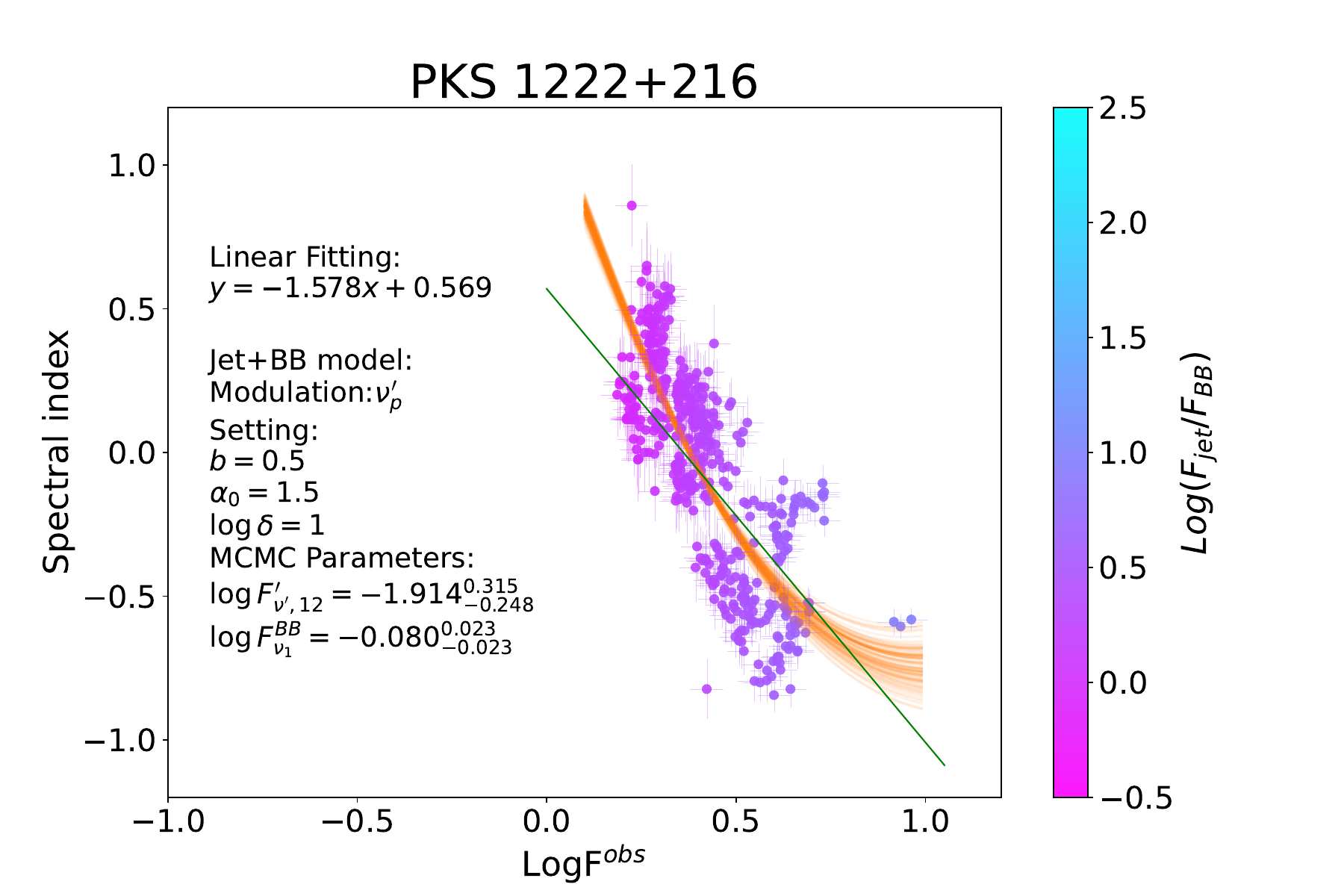}
\includegraphics[width=0.32\textwidth]{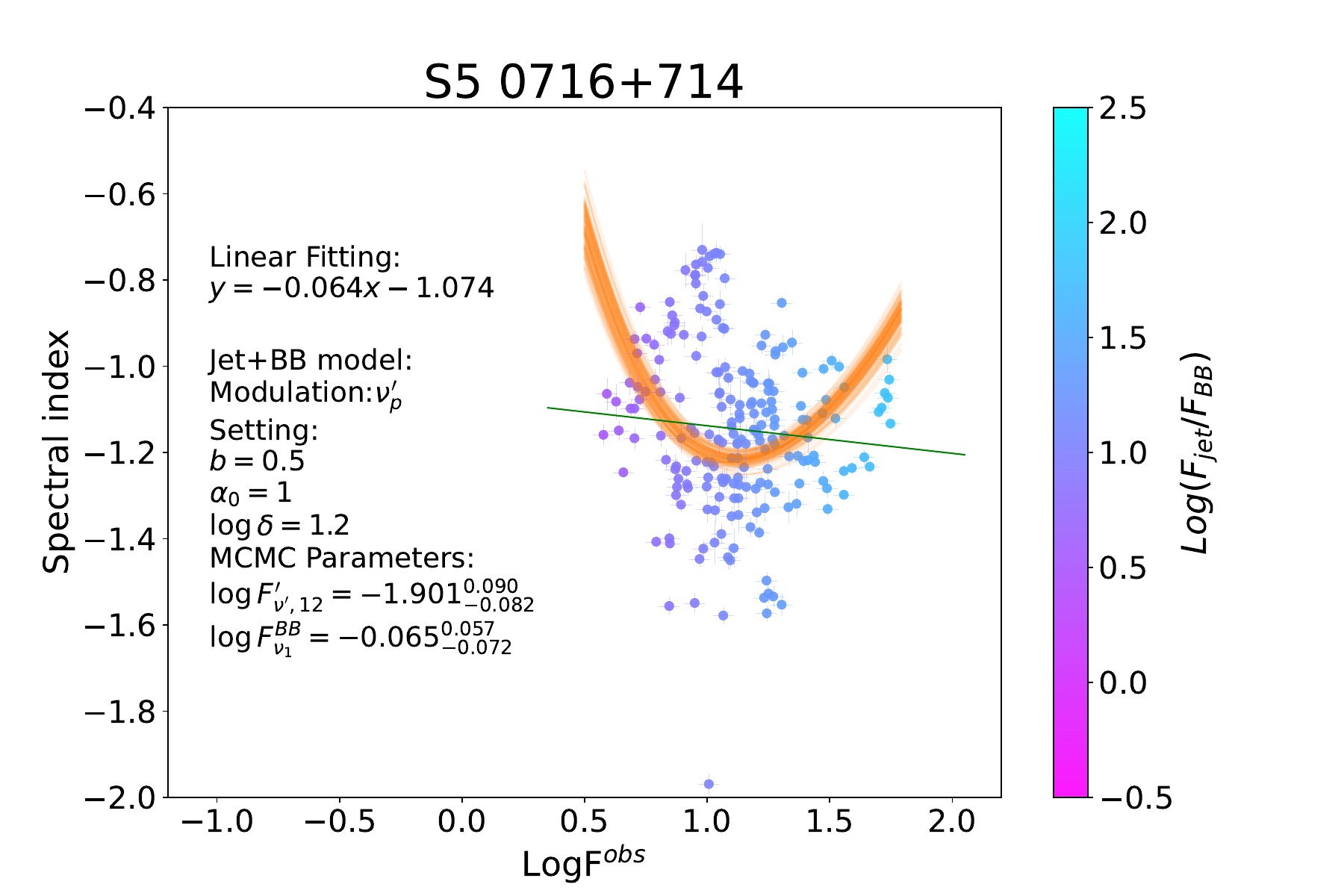}
\includegraphics[width=0.32\textwidth]{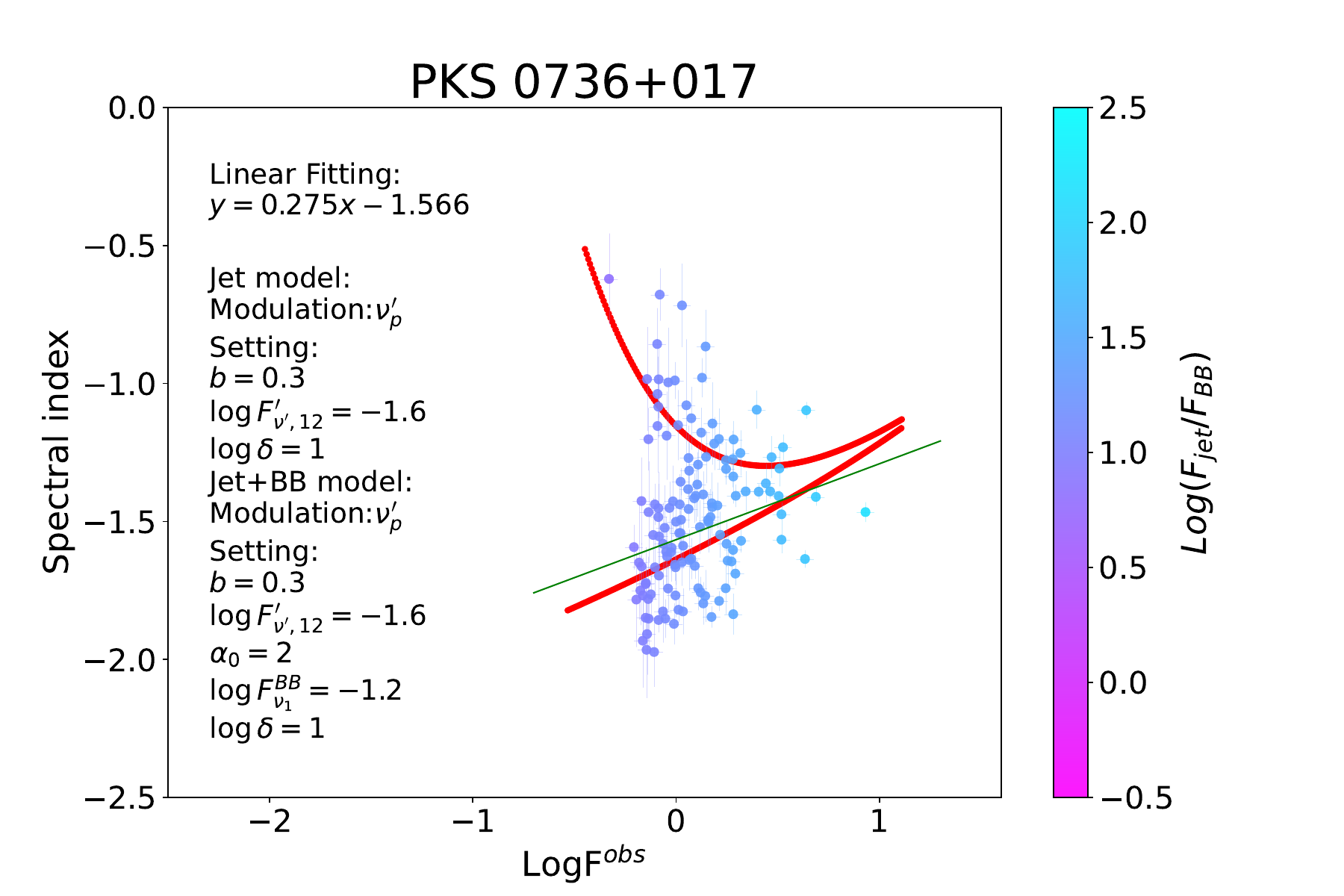}
\includegraphics[width=0.32\textwidth]{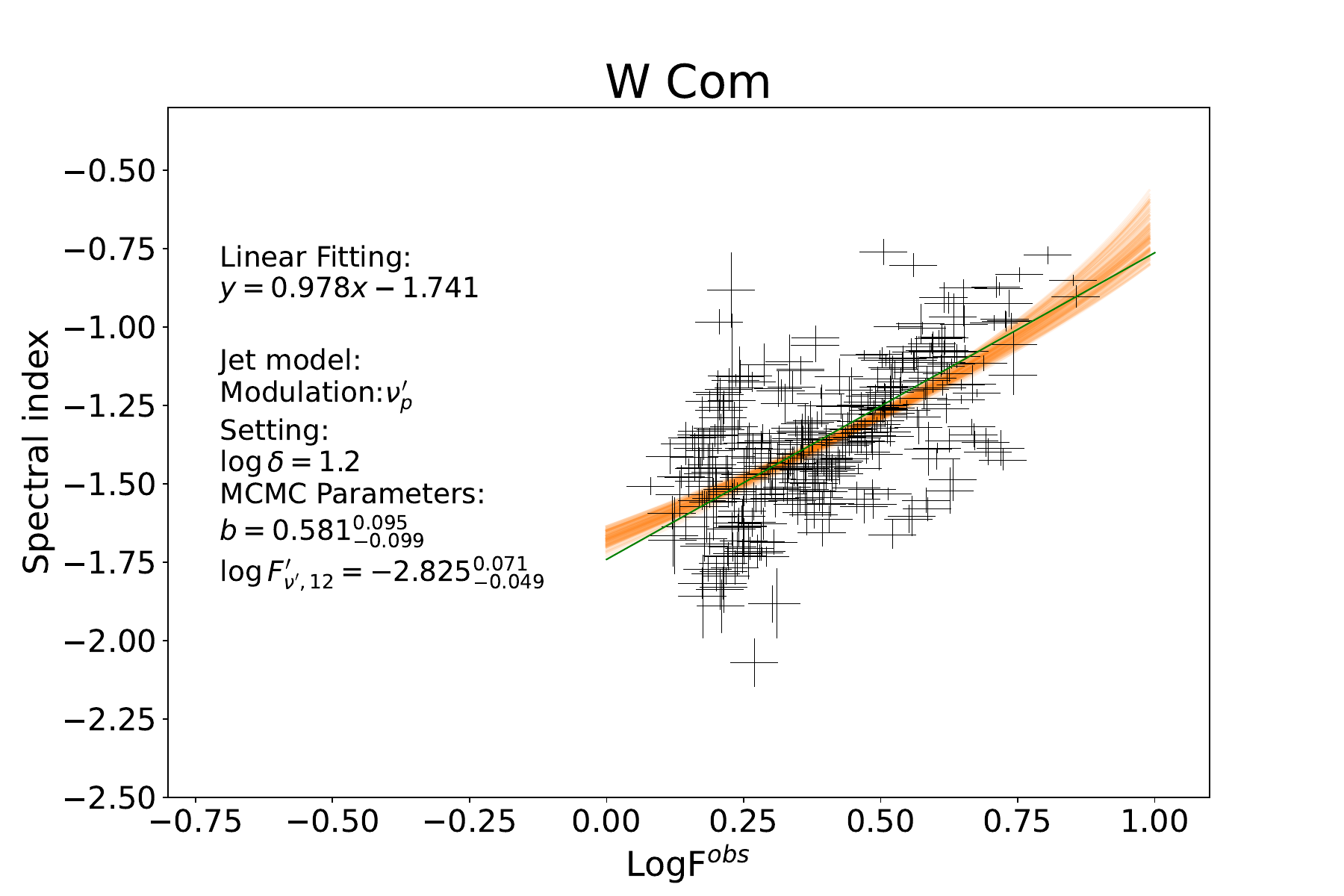}
\includegraphics[width=0.32\textwidth]{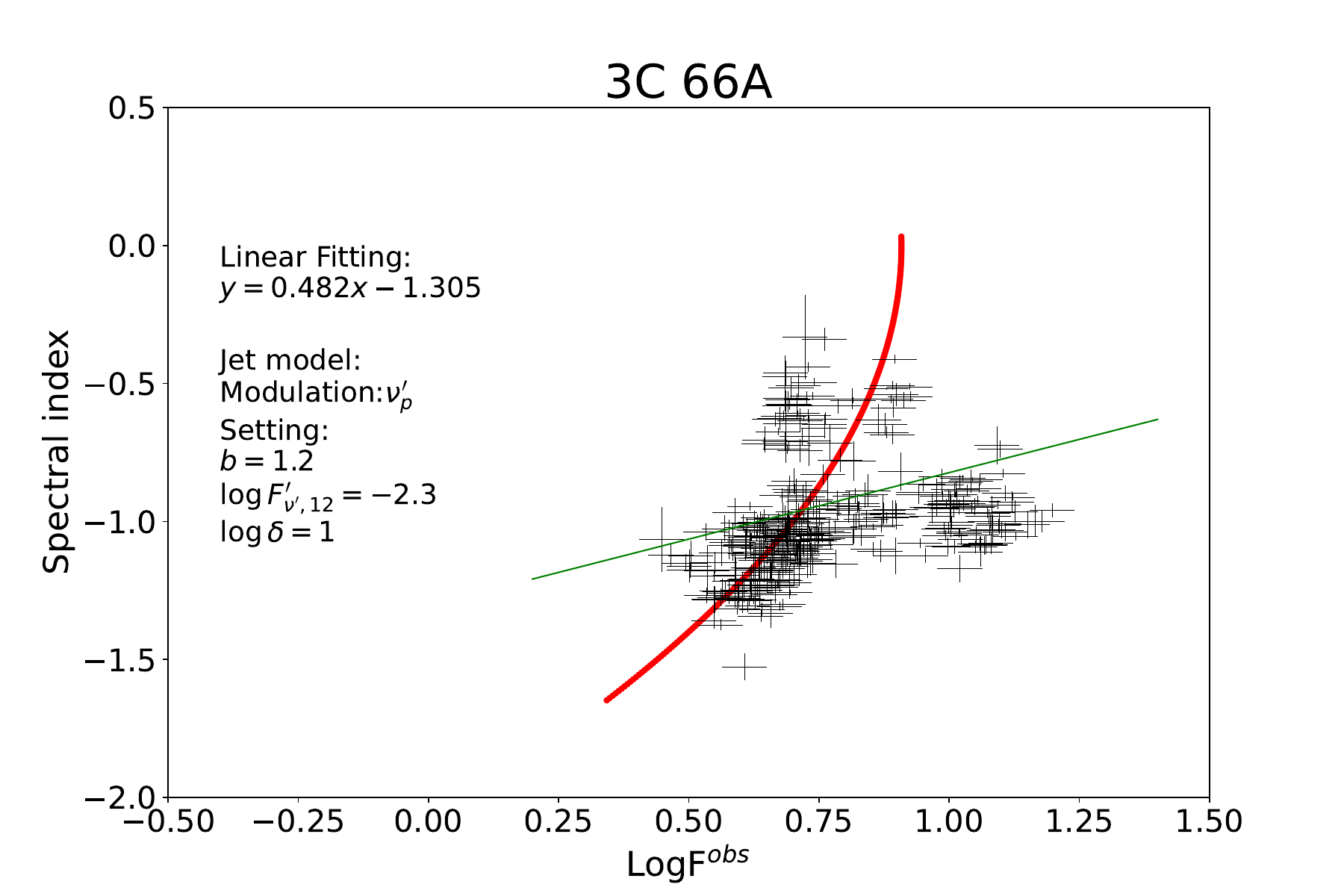}
\includegraphics[width=0.32\textwidth]{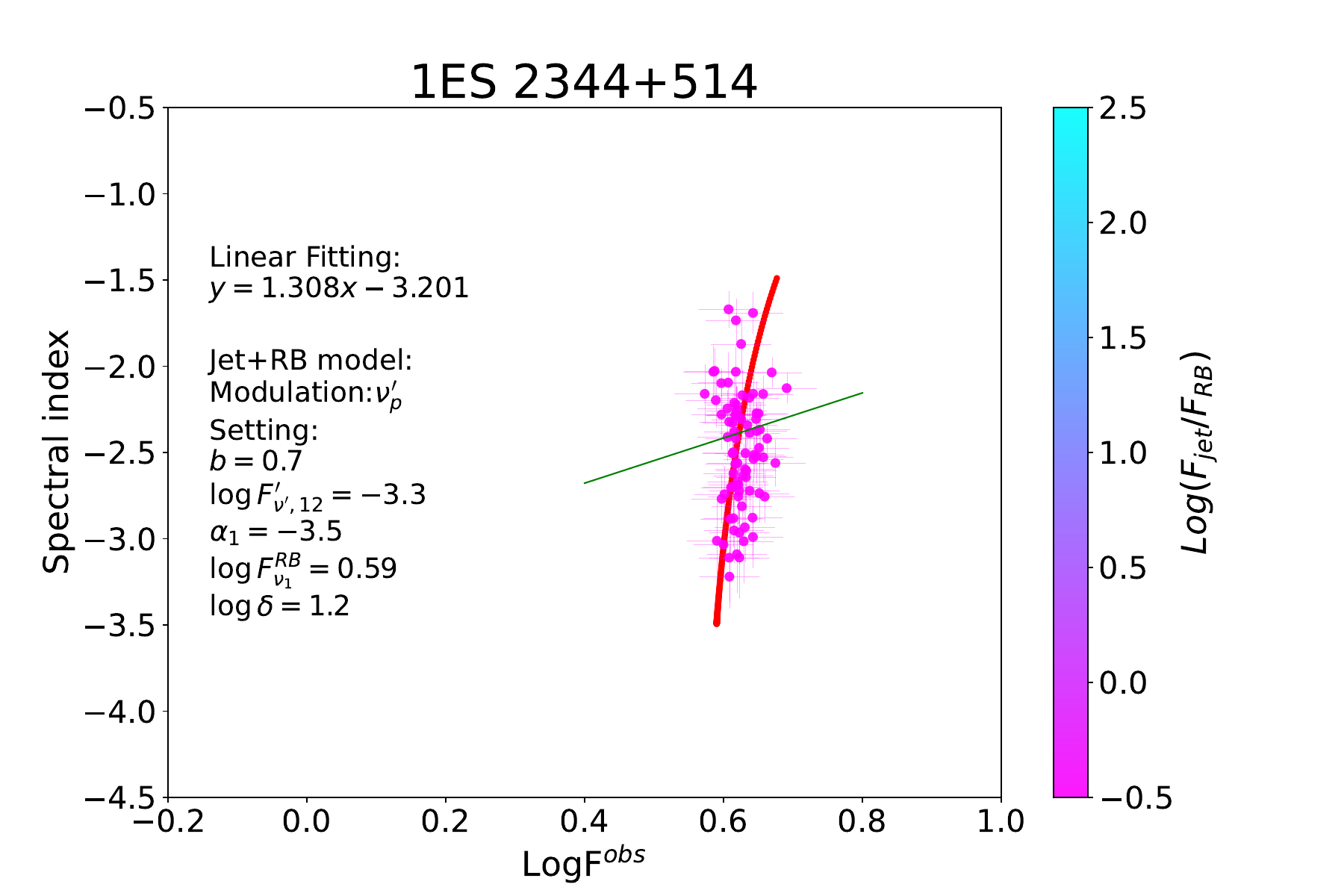}
\includegraphics[width=0.32\textwidth]{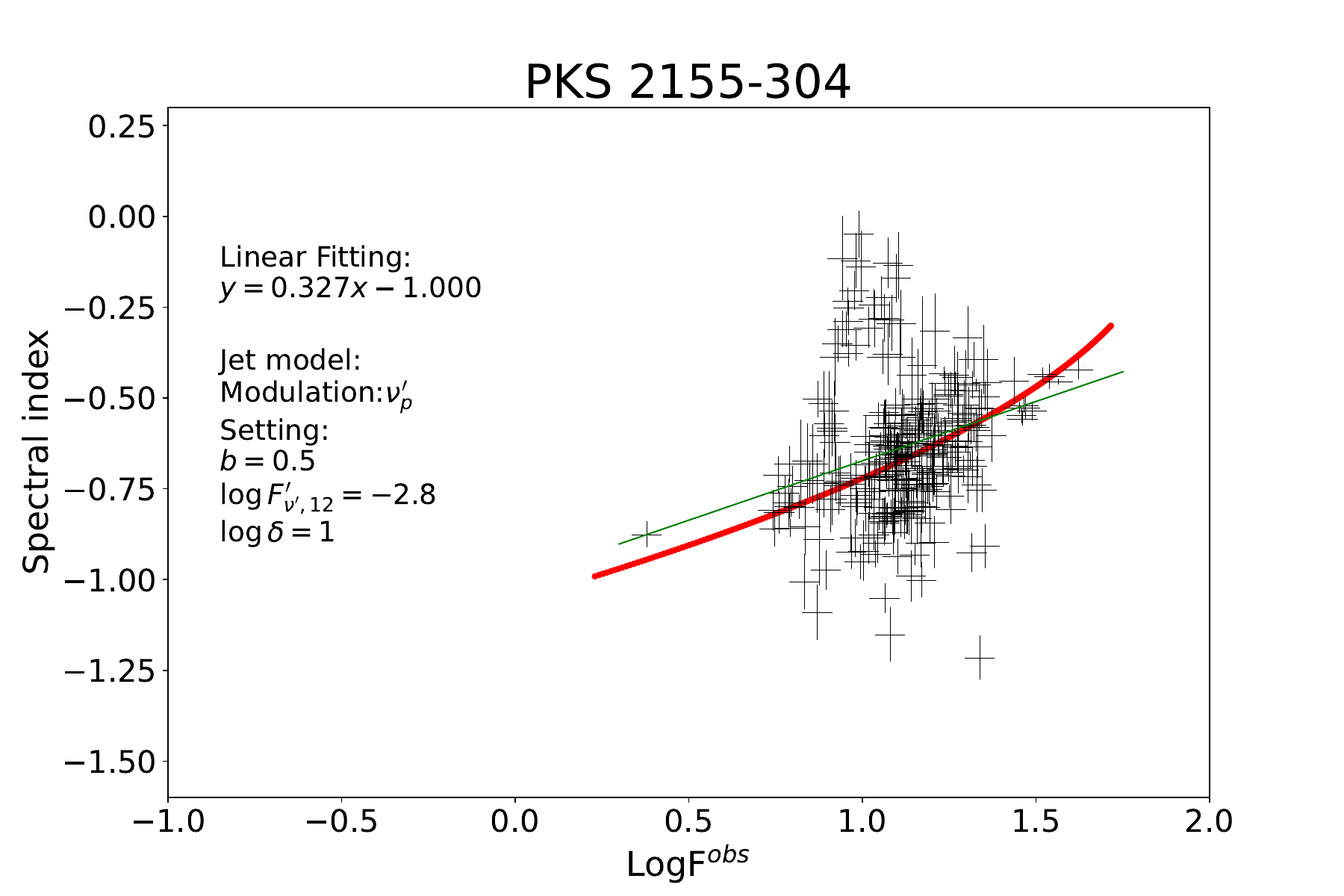}
\end{figure}

\clearpage

\newpage

\newpage
\begin{figure}[htbp]
\centering
\includegraphics[width=0.32\textwidth]{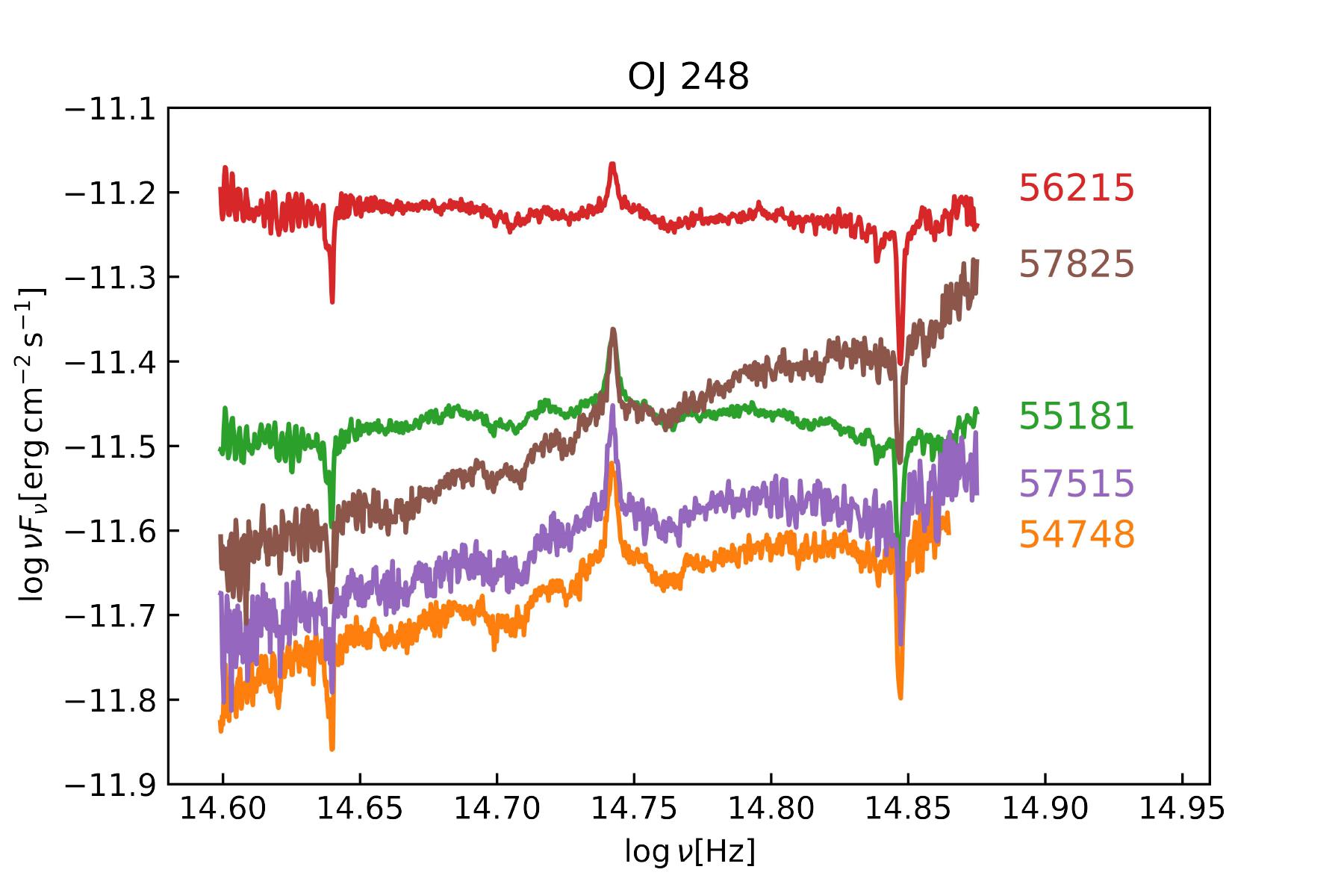}
\includegraphics[width=0.32\textwidth]{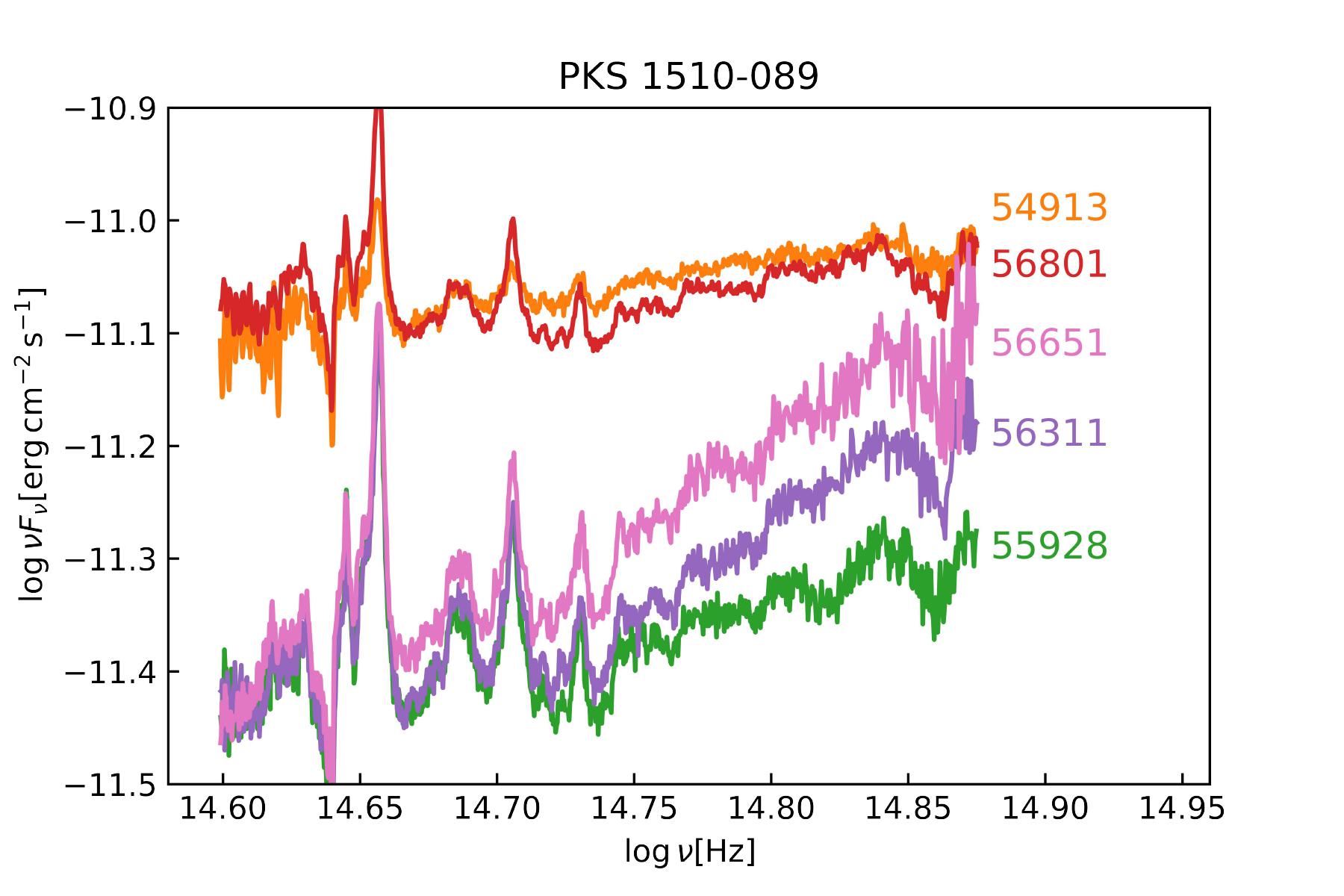}
\includegraphics[width=0.32\textwidth]{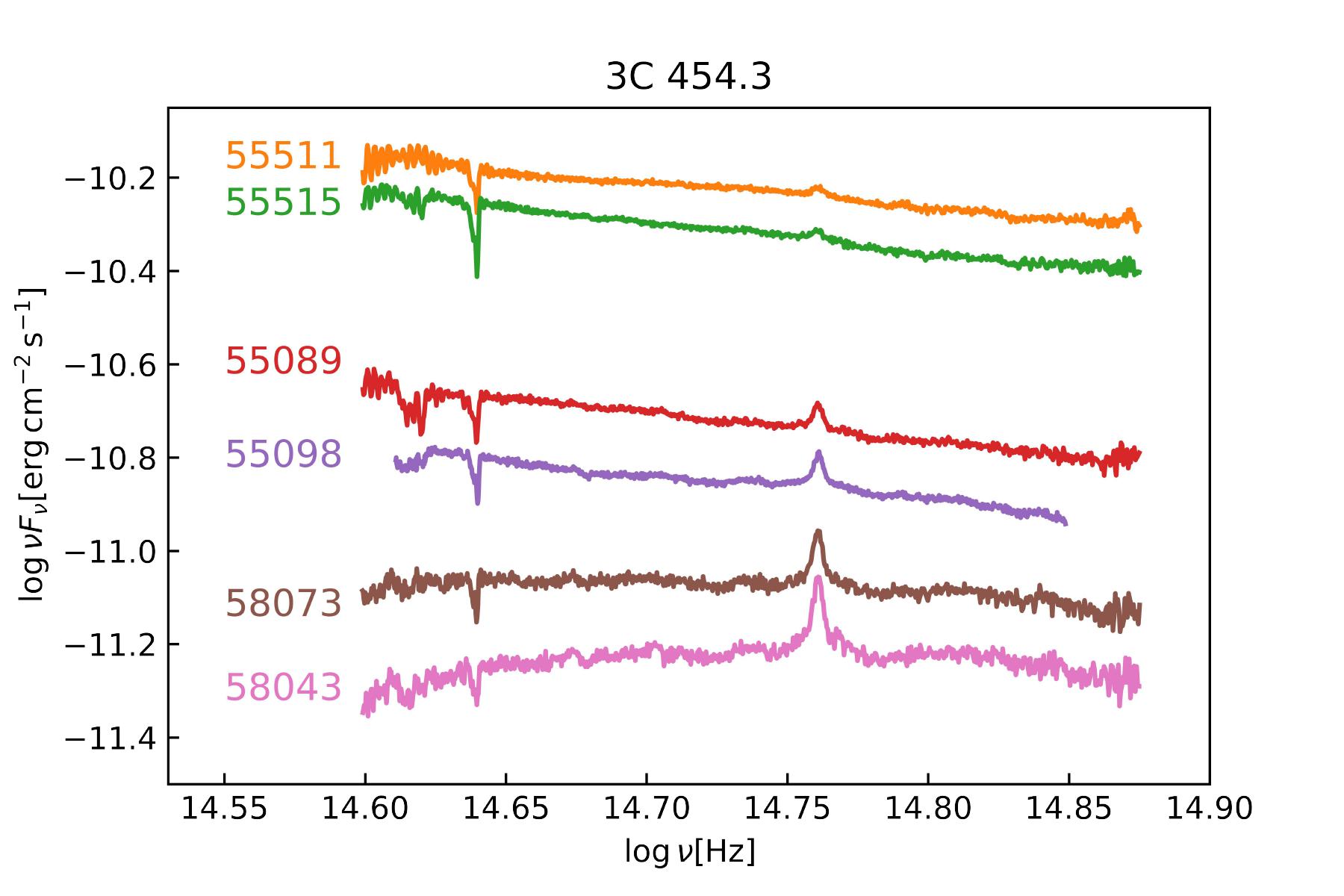}
\includegraphics[width=0.32\textwidth]{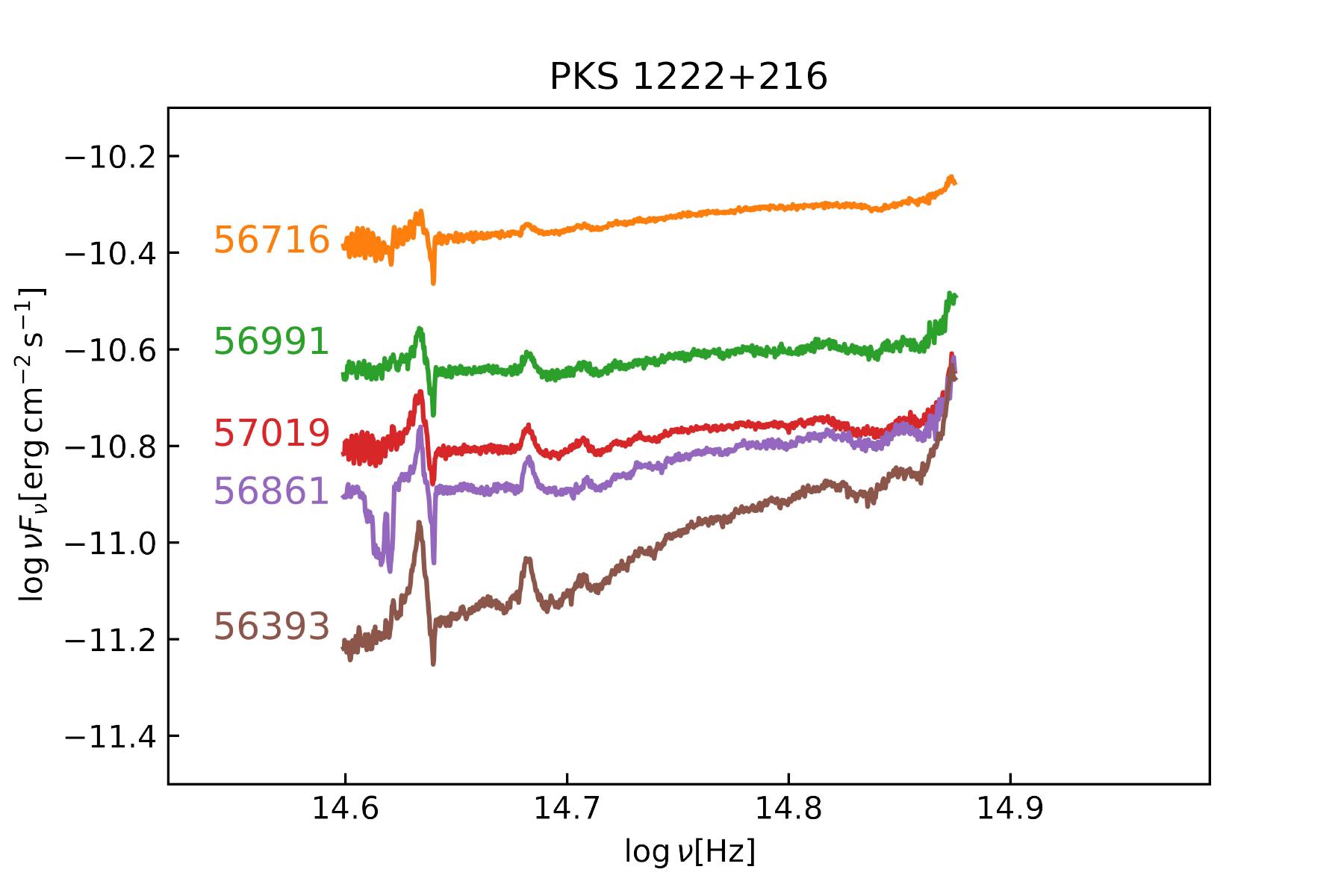}
\includegraphics[width=0.32\textwidth]{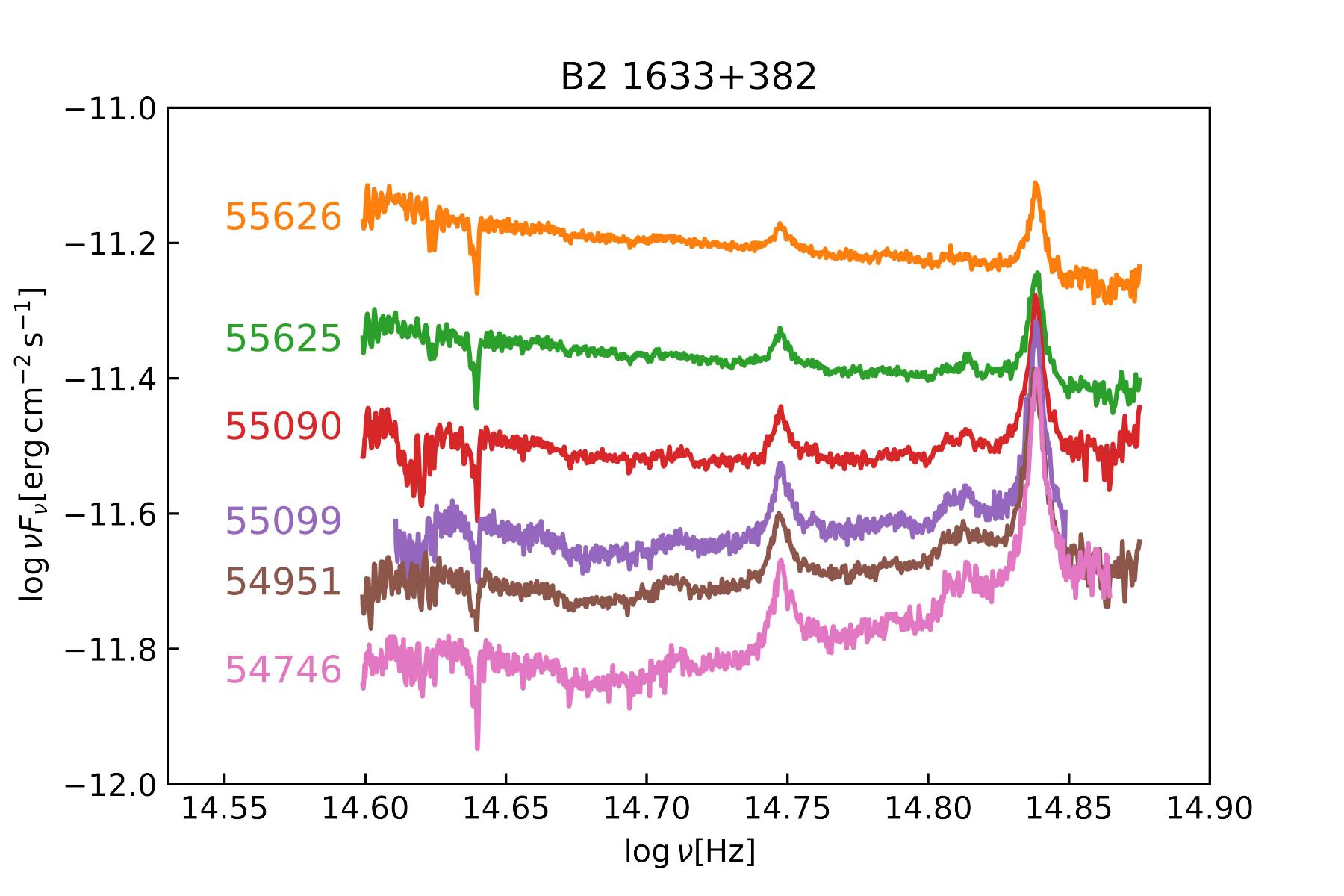}
\includegraphics[width=0.32\textwidth]{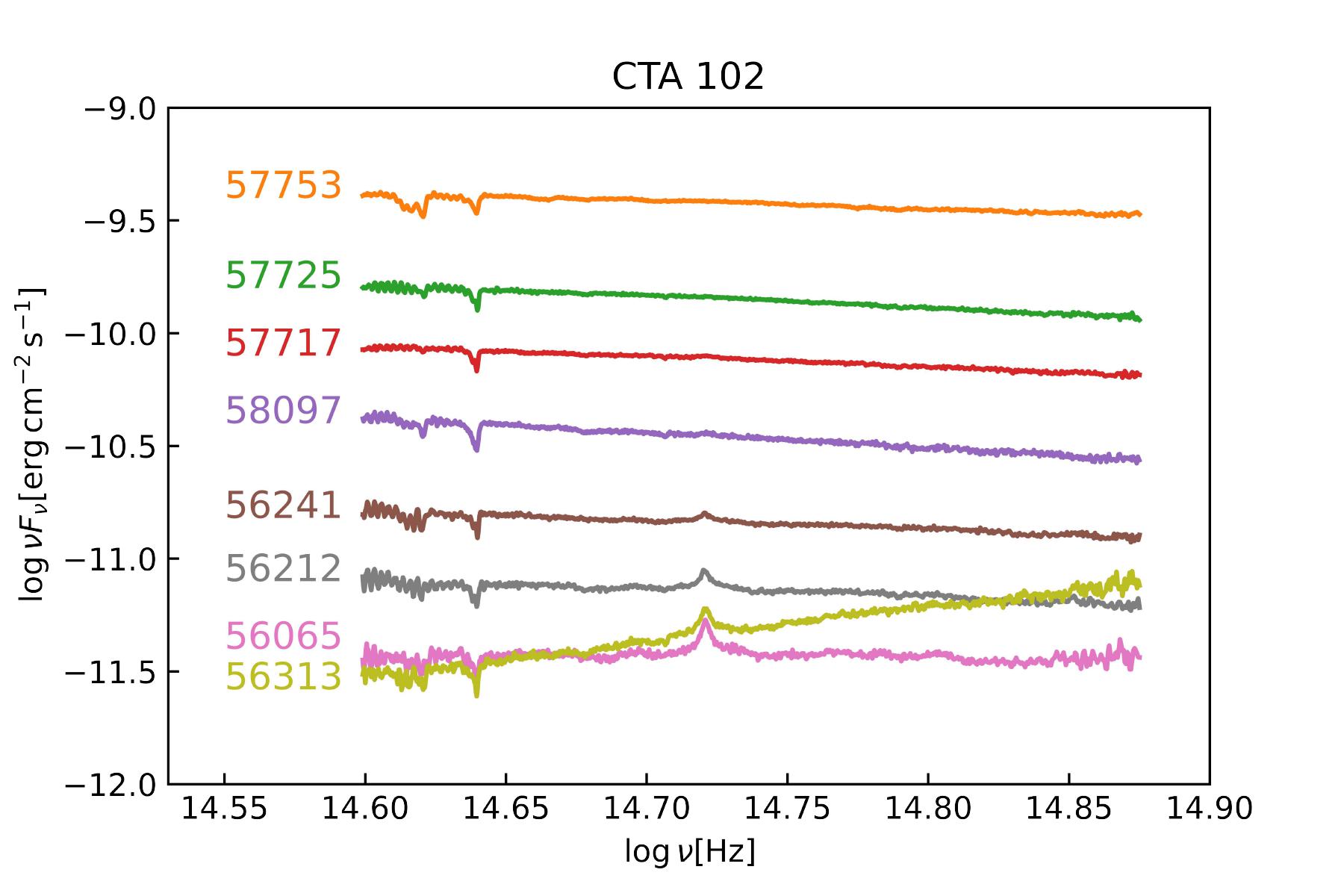}
\includegraphics[width=0.32\textwidth]{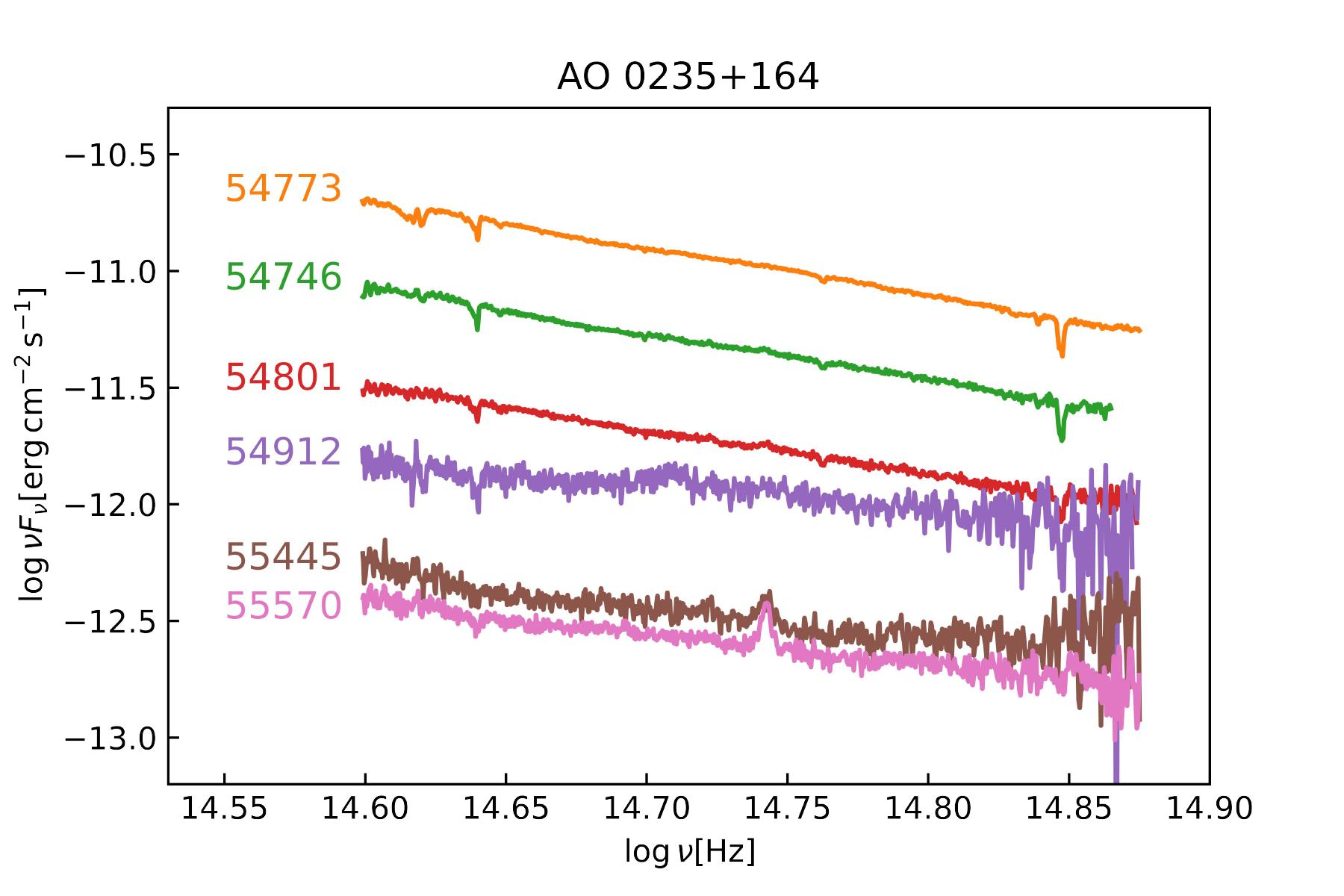}
\includegraphics[width=0.32\textwidth]{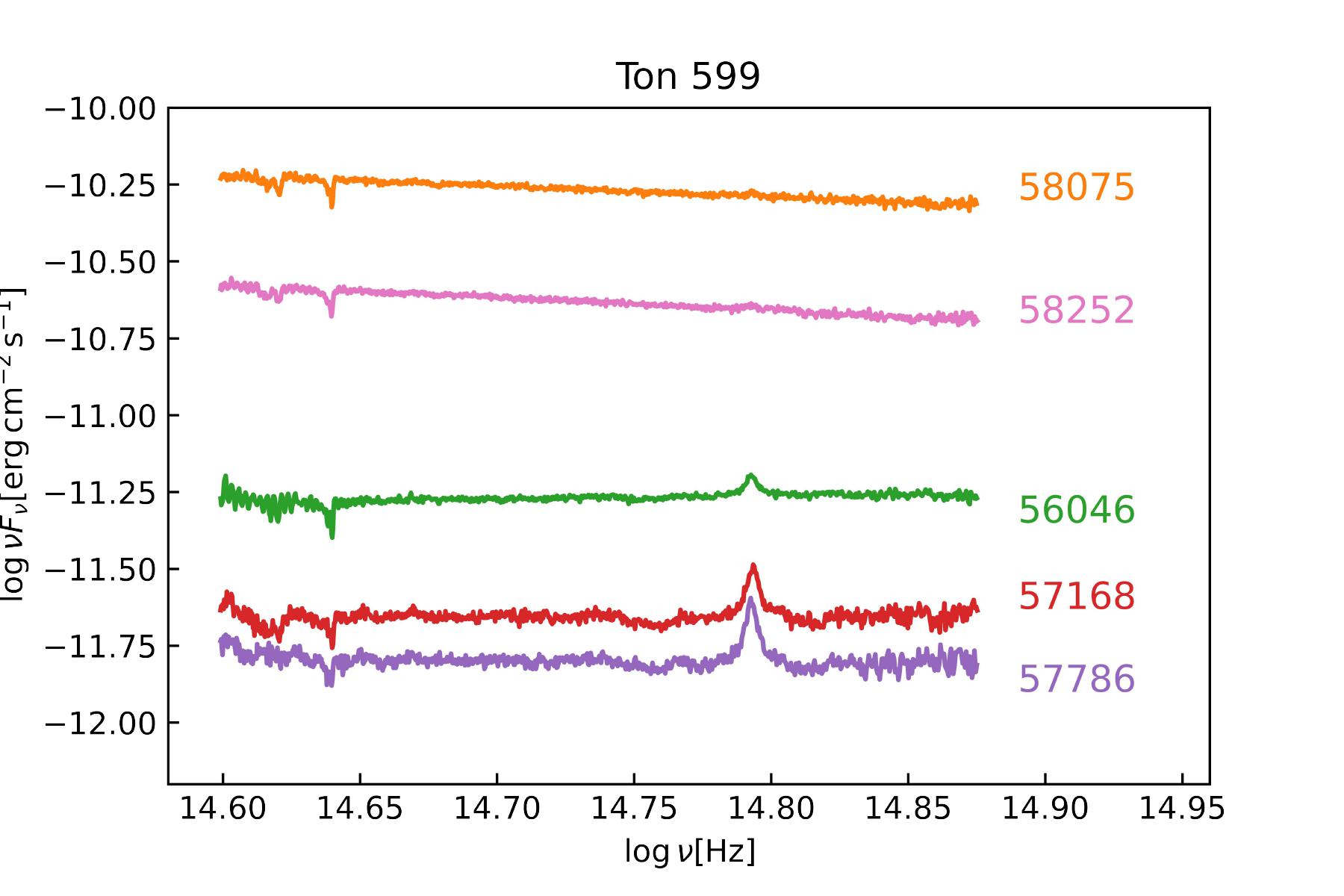}
\includegraphics[width=0.32\textwidth]{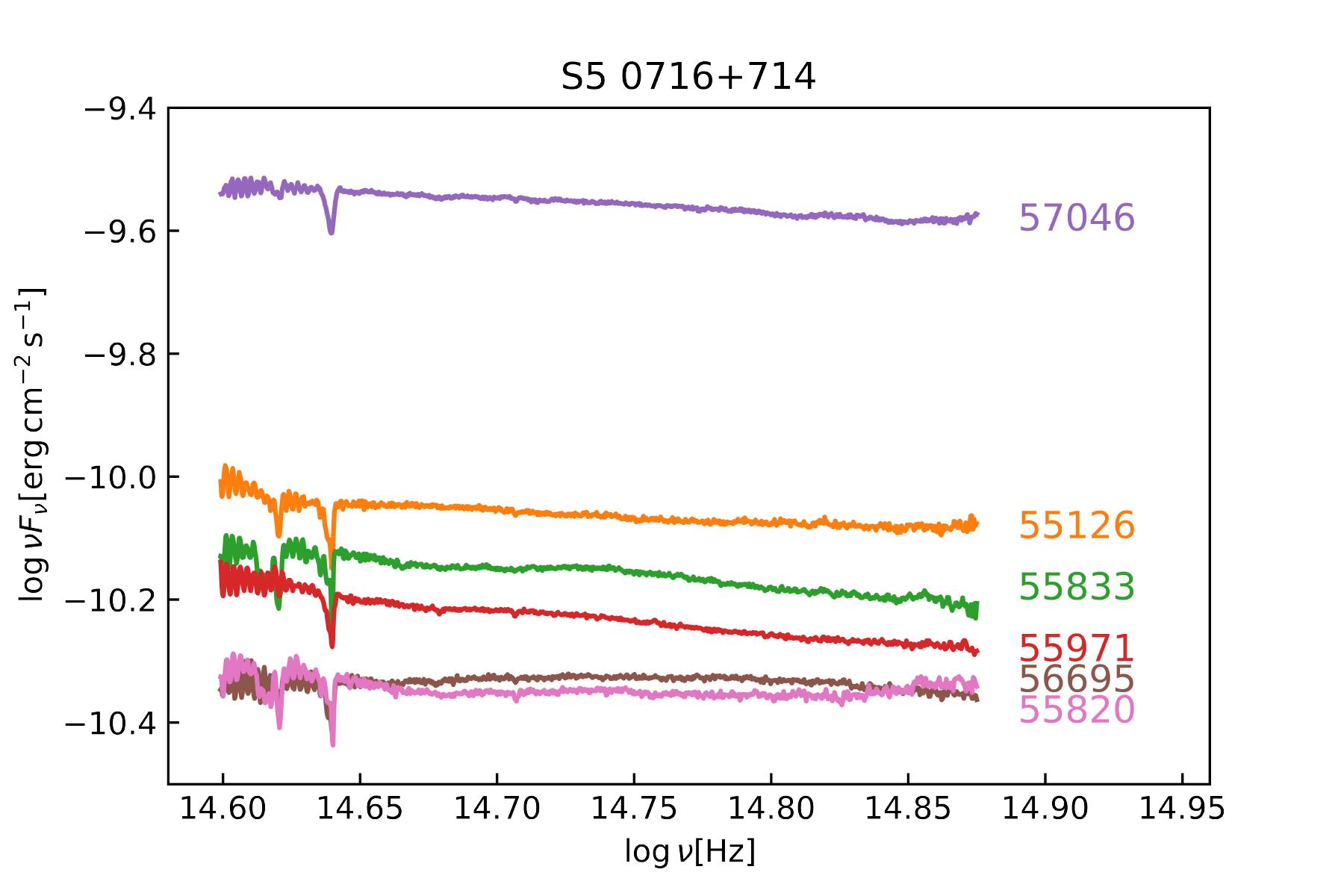}
\includegraphics[width=0.32\textwidth]{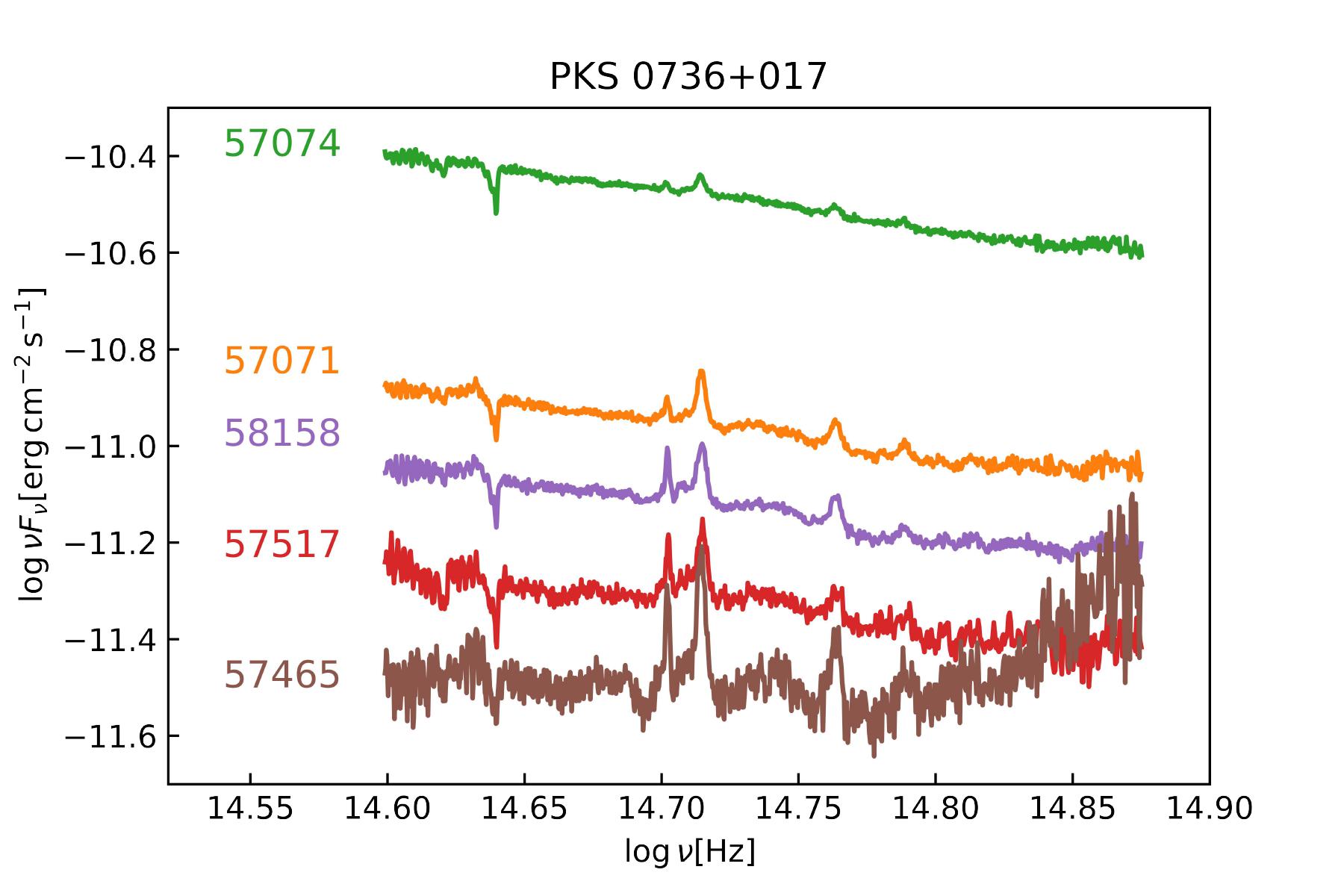}
\includegraphics[width=0.32\textwidth]{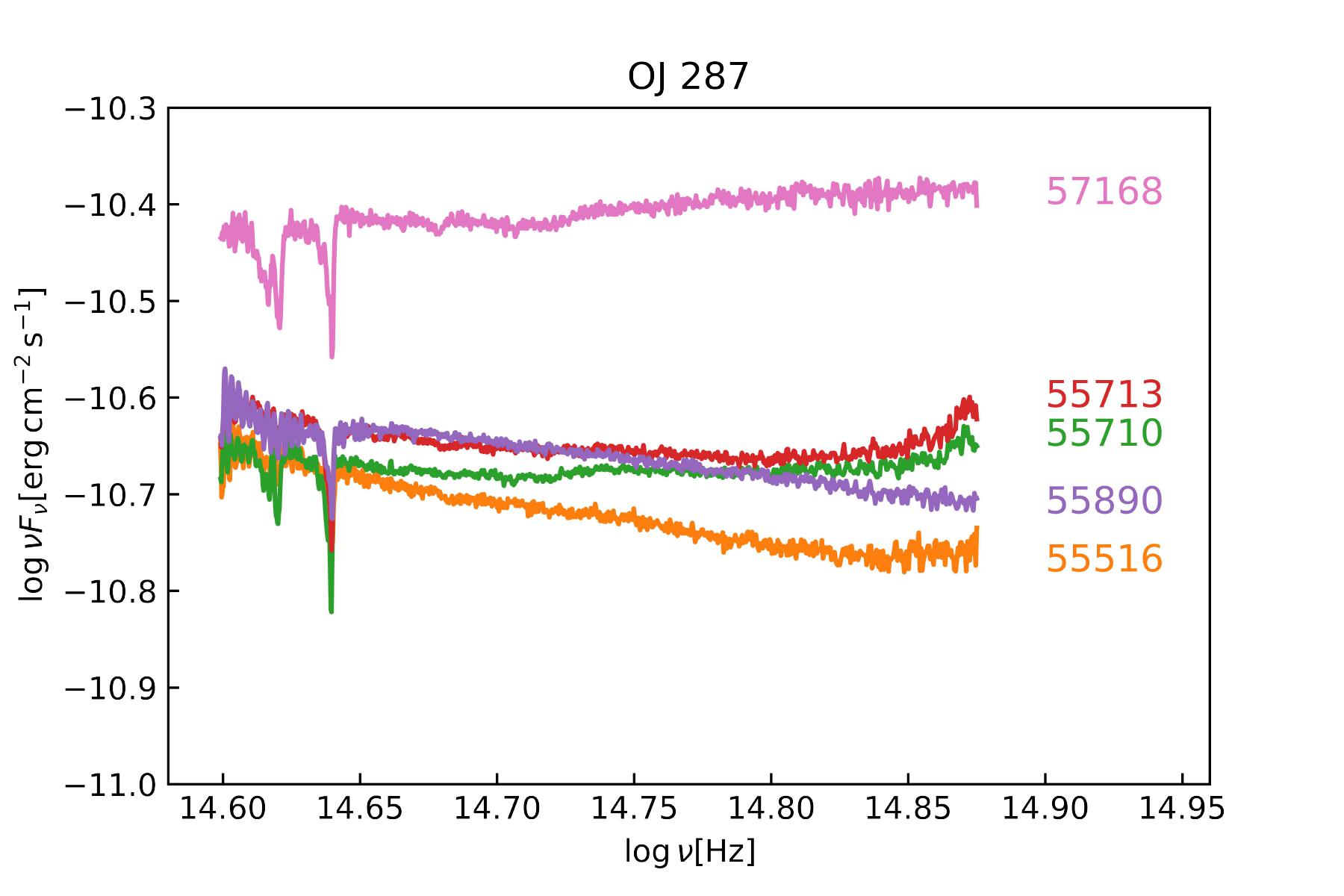}
\includegraphics[width=0.32\textwidth]{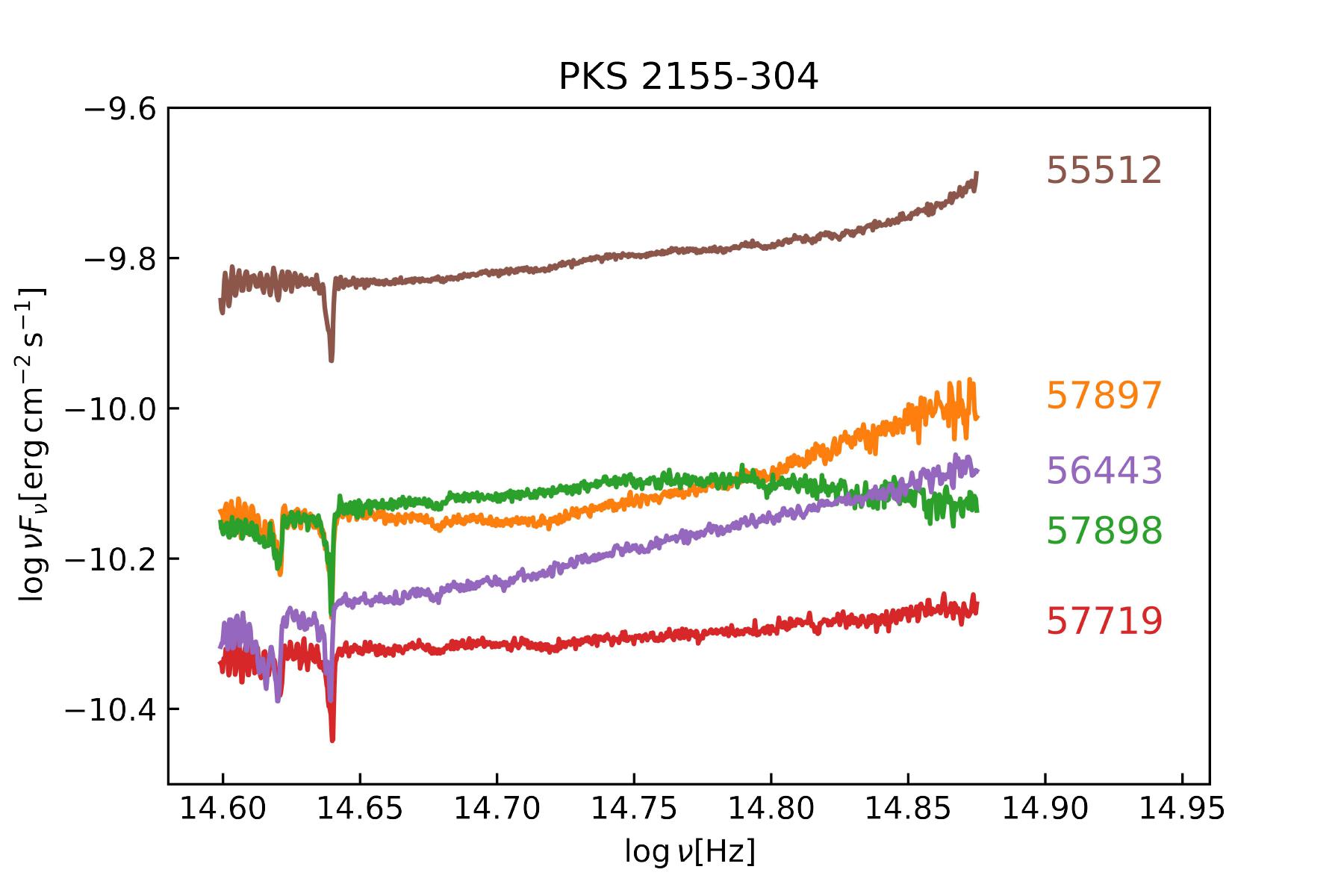}
\includegraphics[width=0.32\textwidth]{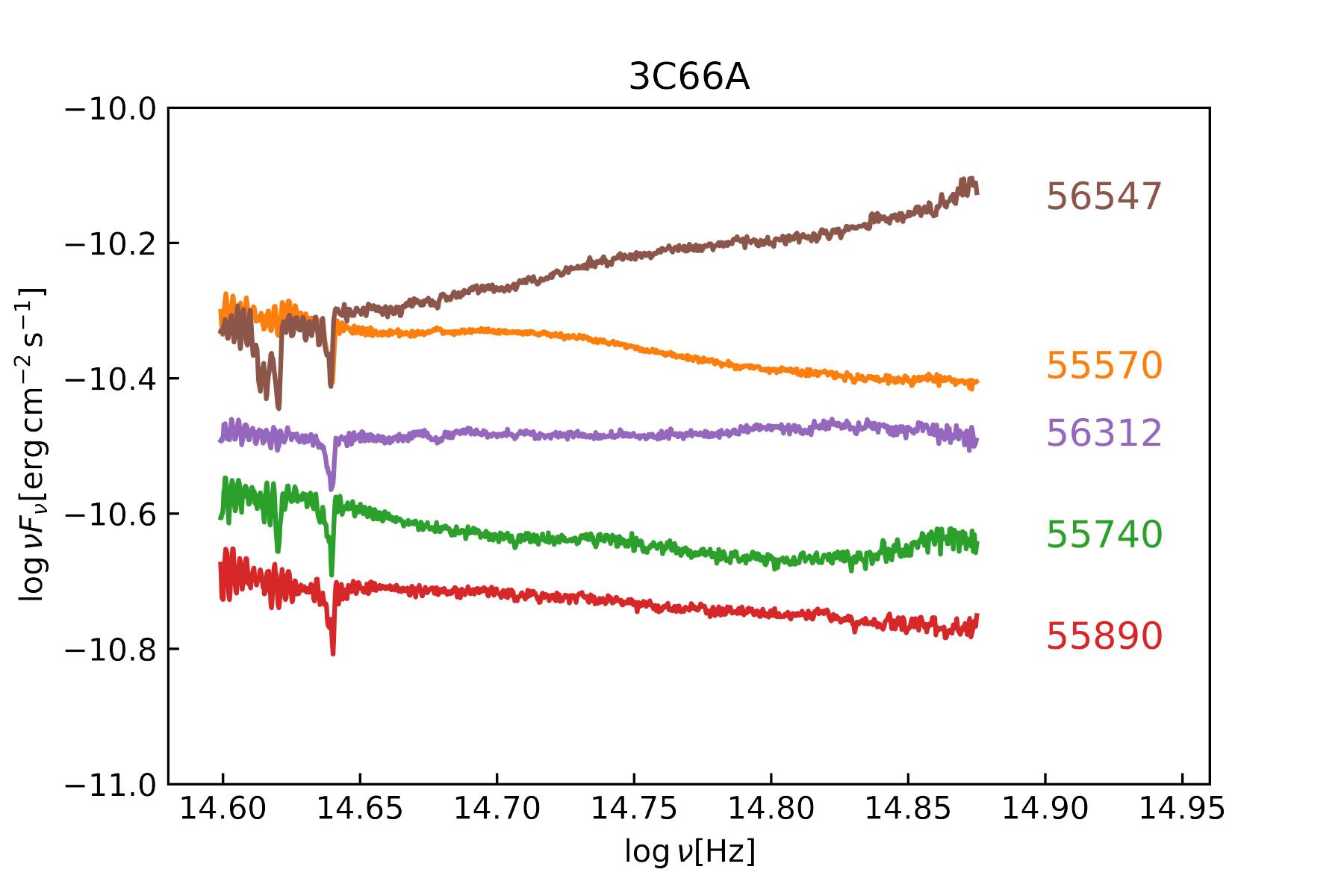}
\includegraphics[width=0.32\textwidth]{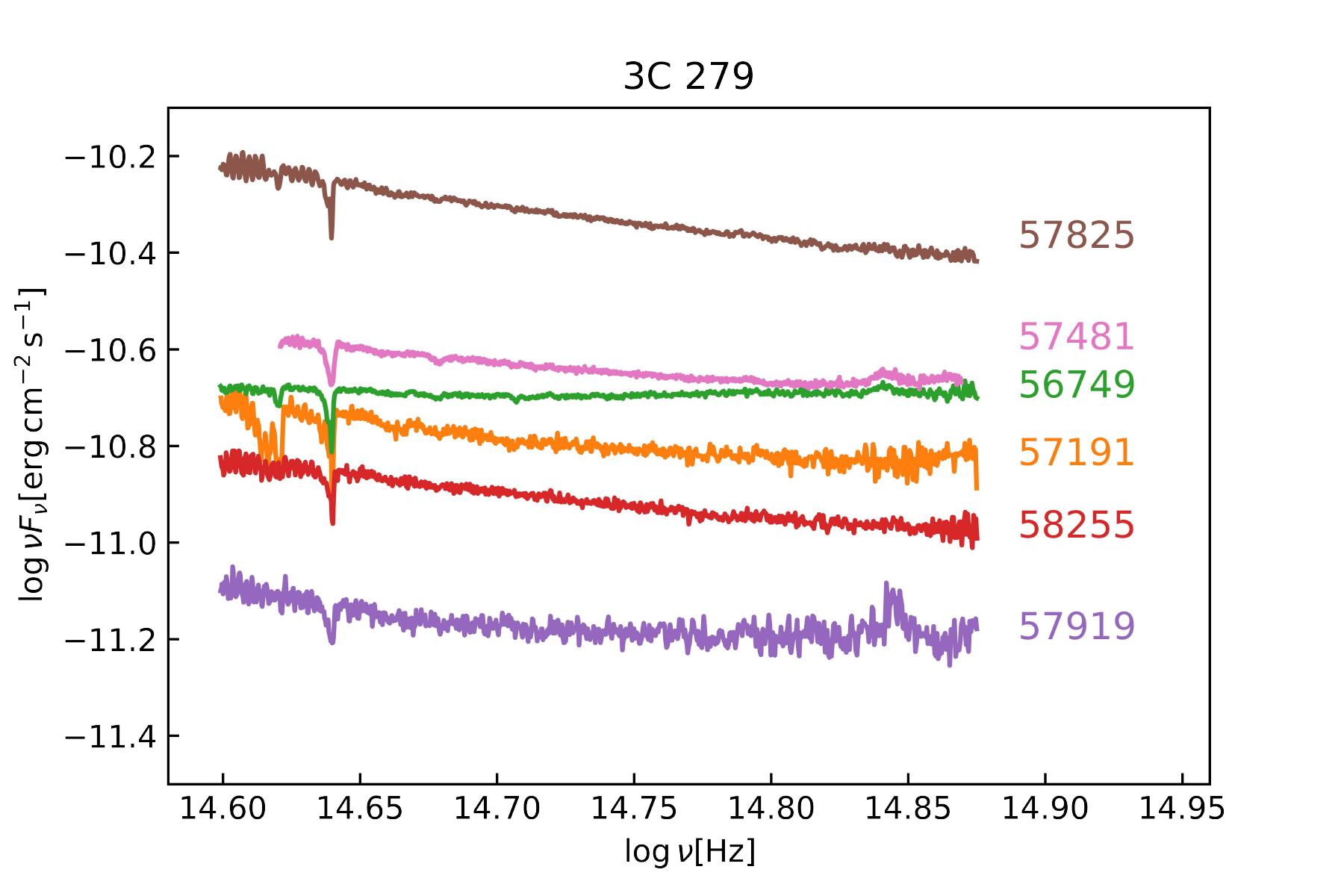}
\includegraphics[width=0.32\textwidth]{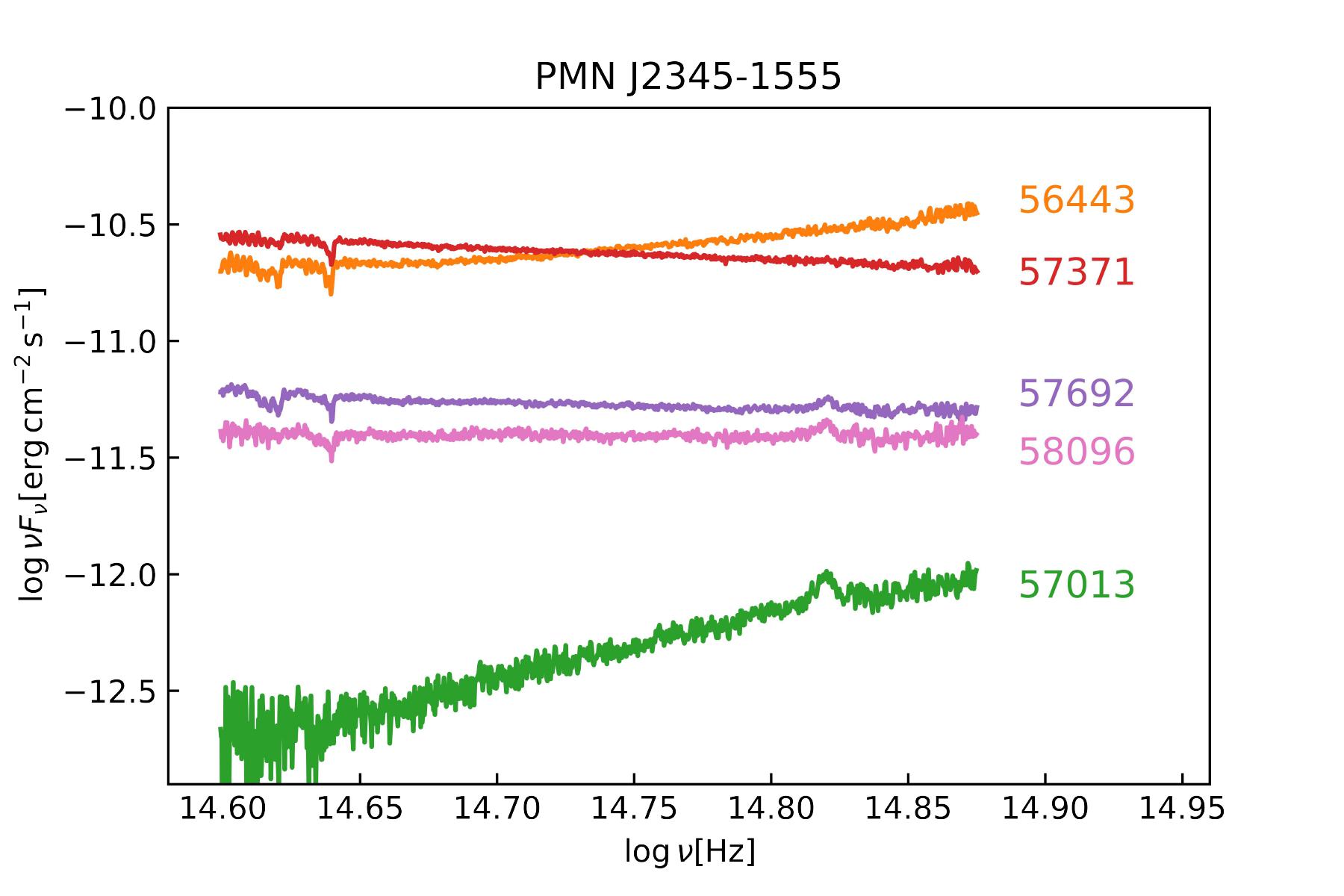}
\includegraphics[width=0.32\textwidth]{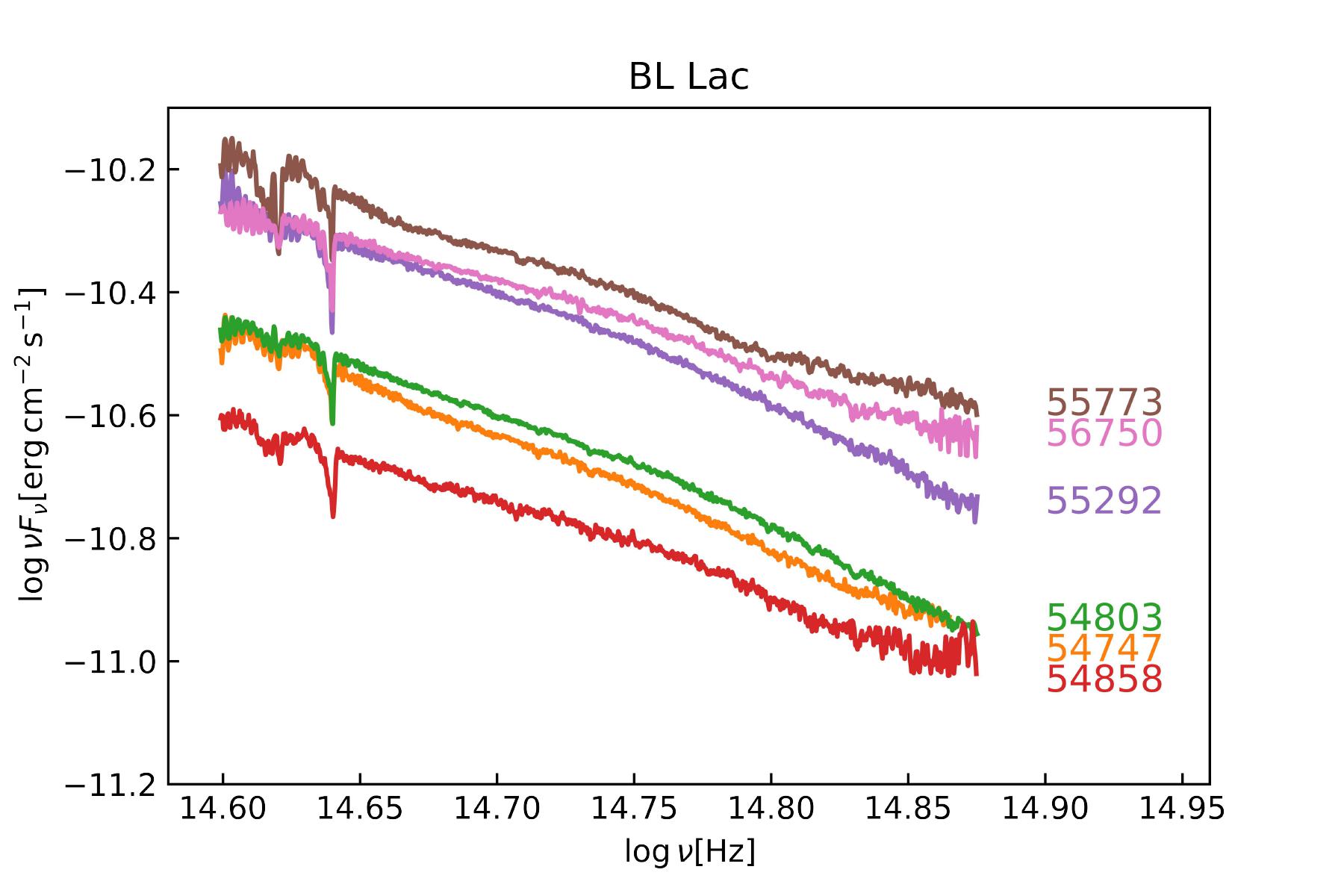}
\includegraphics[width=0.32\textwidth]{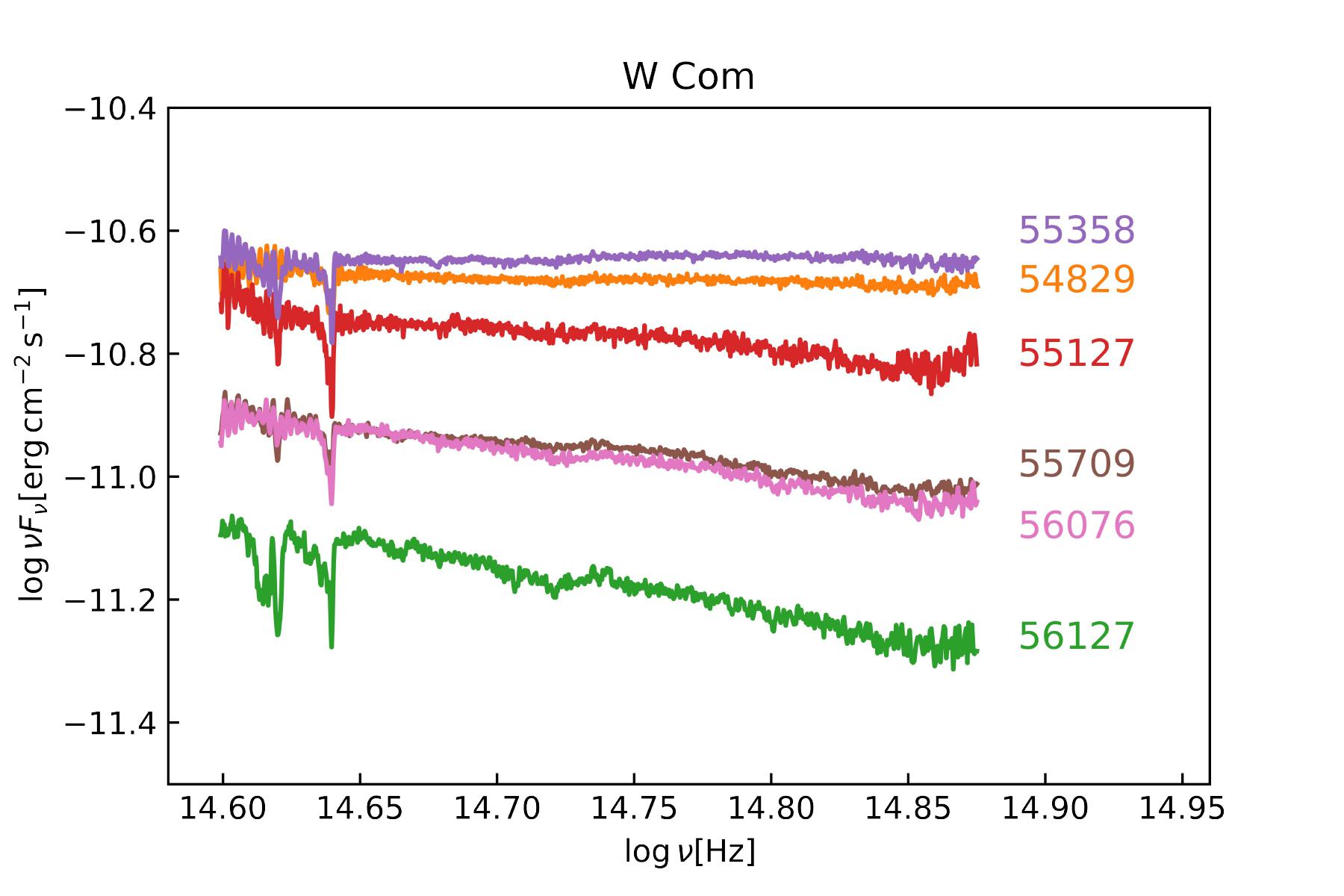}
\includegraphics[width=0.32\textwidth]{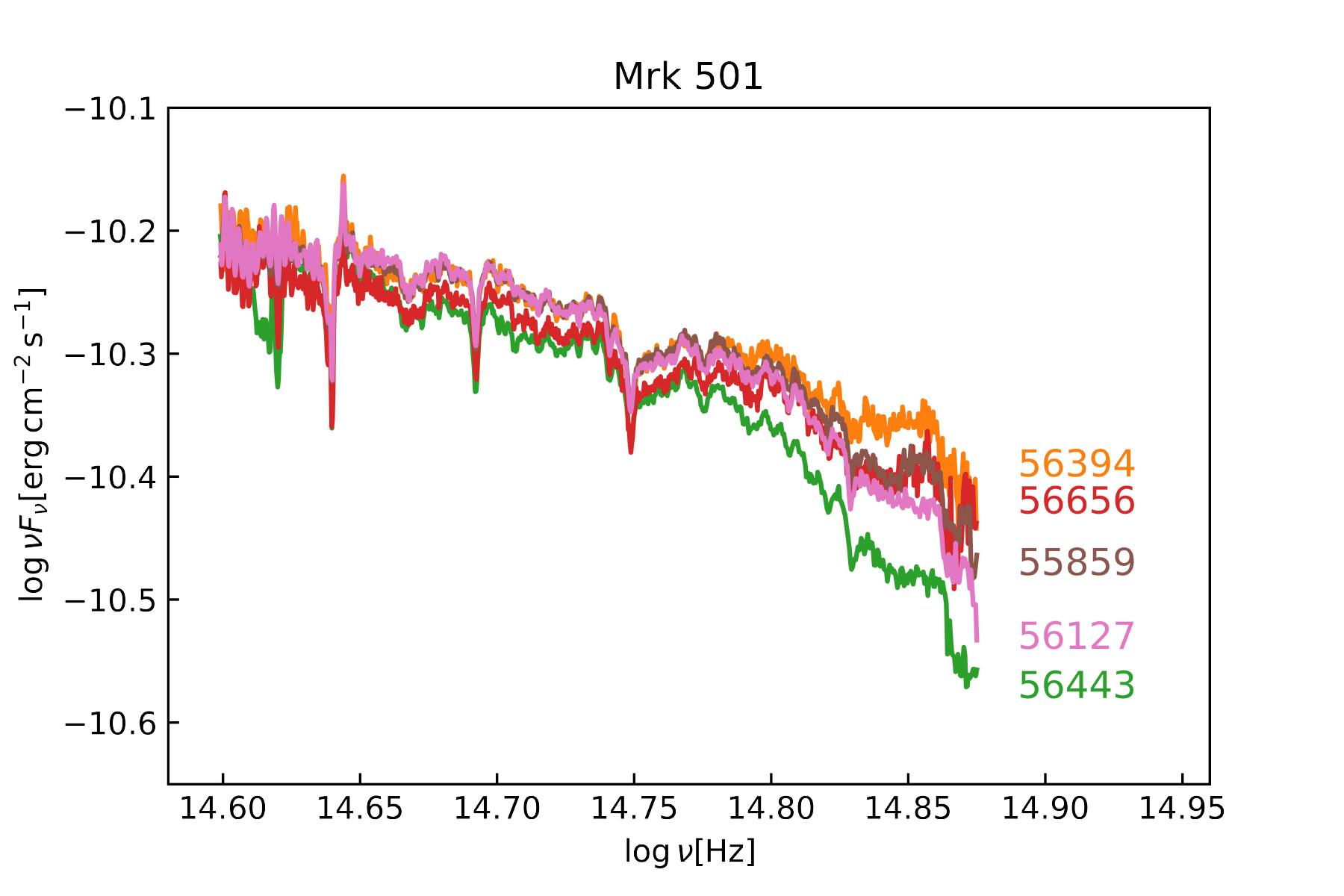} 
\end{figure}

\clearpage

\end{document}